\pdfoutput=1
\documentclass[aps,pra,reprint,amsmath,amssymb,superscriptaddress,longbibliography,nofootinbib,floatfix]{revtex4-2}
\usepackage[T1]{fontenc}
\usepackage{newtxtext}
\usepackage{newtxmath}
\usepackage{graphicx}
\usepackage{booktabs,array,dcolumn}
\usepackage{bm}
\usepackage{xcolor}
\definecolor{linkblue}{RGB}{15,70,122}
\usepackage[colorlinks=true,citecolor=linkblue,linkcolor=linkblue,urlcolor=linkblue,bookmarksnumbered=true]{hyperref}
\hypersetup{pdftitle={Fixed-angle guarantees and gains with depth in MaxCut QAOA on cubic graphs},
 pdfsubject={Quantum optimization, MaxCut, and certified depth selection},pdfauthor={Zhaoyang Song, Wei Zhang, Ji Cao, Xuexi Yi, Hong-Fu Wang}}
\newtheorem{theorem}{Theorem}
\newtheorem{lemma}{Lemma}
\newtheorem{proposition}{Proposition}

\newcommand{\ket}[1]{\lvert #1\rangle}
\newcommand{\bra}[1]{\langle #1\rvert}
\newcommand{\ind}{\mathbf{1}}
\newcommand{\ii}{\mathrm{i}}
\newcommand{\dist}{\operatorname{dist}}
\newcommand{\qedherep}{\unskip\nobreak\hfill\ensuremath{\square}}
\begin{document}
\title{Fixed-angle guarantees and gains with depth in MaxCut QAOA on cubic graphs}
\author{Zhaoyang Song}
\affiliation{Center for Quantum Sciences and School of Physics, Northeast Normal University, Changchun 130024, China}
\author{Wei Zhang}
\affiliation{School of Physics, Harbin Institute of Technology, Harbin, Heilongjiang 150001, China}
\author{Ji Cao}
\affiliation{Department of Physics, College of Science, Yanbian University, Yanji, Jilin 133002, China}
\affiliation{Institute of Quantum Science and Technology, Yanbian University, Yanji, Jilin 133002, China}
\author{Xuexi Yi}
\email{yixx@nenu.edu.cn}
\affiliation{Center for Quantum Sciences and School of Physics, Northeast Normal University, Changchun 130024, China}
\author{Hong-Fu Wang}
\email{hfwang@ybu.edu.cn}
\affiliation{Center for Quantum Sciences and School of Physics, Northeast Normal University, Changchun 130024, China}
\affiliation{Department of Physics, College of Science, Yanbian University, Yanji, Jilin 133002, China}
\affiliation{Institute of Quantum Science and Technology, Yanbian University, Yanji, Jilin 133002, China}
\affiliation{Institute for Interdisciplinary Quantum Information Technology, Jilin Engineering Normal University, Changchun, Jilin 130052, China}
\affiliation{Jilin Engineering Laboratory for Quantum Information Technology, Changchun, Jilin 130052, China}
\begin{abstract}
Choosing the circuit depth for the quantum approximate optimization algorithm (QAOA) involves a tradeoff between solution quality and resource requirements. We study how circuit depth and parameter choice affect QAOA performance for MaxCut on unweighted simple cubic graphs. By exploiting odd-cycle constraints on the maximum cut size and redistributing local contributions among adjacent edges, we prove the depth-three fixed-angle conjecture for cubic graphs of arbitrary girth. Any set of angles optimal on the cubic tree yields a worst-case approximation ratio of about $0.7924$, matching that obtained by optimizing the angles separately for each graph. For connected cubic graphs other than the complete graph on four vertices, we show that the minimum gain in optimal expected cut fraction from depth two to three is about $2.44$ percentage points. No single set of depth-three angles guarantees this gain across all such graphs. Yet we can achieve at least this gain over any depth-two circuit by using only its expected cut fraction to choose the depth-three angles. We also prove that no rule based on this value alone can guarantee both the approximation ratio and the gain. Each such graph admits a set of angles satisfying both bounds, but two graphs with the same expected cut fraction at depth two may have no such set in common. To assess the benefits of deeper variational quantum circuits, we should therefore ask how much performance improves under full optimization and what information shallower circuits provide for choosing parameters at greater depth.
\end{abstract}
\maketitle
\section{Introduction}

The quantum approximate optimization algorithm (QAOA) is a representative variational quantum algorithm for classical combinatorial optimization~\cite{Cerezo,Blekos,ShaydulinLABS,BoulebnaneSAT}, with MaxCut serving as its canonical benchmark~\cite{Farhi,Harrigan,HeIceberg}. Each circuit layer applies a cost evolution between qubits associated with adjacent vertices, followed by mixer rotations on individual qubits, with the cost and mixer angles tuned to maximize the expected number of cut edges. Increasing the circuit depth can improve solution quality, yet it typically incurs greater parameter optimization overhead~\cite{Landscape,Saavedra}. To reduce this overhead, common approaches share a single set of fixed angles across graphs~\cite{Streif,WurtzLykov,LykovCycles,Montanez} or retain existing angles when adding a layer on the same graph~\cite{Campos,LeeITLW,JangOrbit}. Accordingly, both the performance guaranteed by fixed angles across a graph class and the gain from adding a layer on a given graph are key considerations in choosing the circuit depth of QAOA.

At fixed circuit depth and angles, the locality of QAOA implies that the cut probability of each edge depends only on its neighborhood of finite radius~\cite{Farhi,Wang,Lightcone}. On regular graphs of sufficiently large girth, all edges share identical tree neighborhoods, so the expected cut fraction equals the cut probability of any single edge, is independent of graph size, and can be computed recursively on the regular tree~\cite{Marwaha,Basso,FarhiGirth}. Motivated by this property, Wurtz and Love proposed the fixed-angle conjecture that optimal angles on the regular tree guarantee an approximation ratio relative to the maximum cut at least as large as the optimal tree value on every regular graph of the same degree~\cite{WurtzLove}. Wurtz and Lykov subsequently provided numerical support~\cite{WurtzLykov}, whereas Binkowski refuted the conjecture in its general form with a depth-two counterexample on nine-regular graphs~\cite{Binkowski}. Among regular graphs, cubic graphs represent the smallest degree at which MaxCut is NP-hard~\cite{Yannakakis,Berman1999}. For cubic graphs, unconditional fixed-angle approximation bounds were previously established at depths one and two~\cite{Farhi,WurtzLove}, whereas the depth-three bound of about $0.7924$ obtained by Wurtz and Love still relied on the assumption that graphs of large girth attain the worst case~\cite{WurtzLove}. Short cycles, however, alter the neighborhood structure~\cite{LykovCycles,Li} and can reduce individual edge cut probabilities below the tree value even at optimal tree angles, making it difficult to establish the depth-three approximation guarantee for graphs of arbitrary girth using individual edge estimates alone.

The difference between approximation ratio lower bounds at adjacent depths does not yield a lower bound on the gain in optimal expected cut fraction on the same graph. To quantify the benefit of adding a layer, Sack \emph{et al.} constructed deeper transition states from shallow local energy minima and lowered the energy further along directions of negative curvature~\cite{Sack}. Medina and Serbyn subsequently expanded the objective around these transition states to derive a lower bound on the resulting energy improvement~\cite{Medina}. Such local analyses, however, have not established the minimum gain across a graph class under full parameter optimization. To avoid the overhead of full parameter optimization on every graph, previous studies have explored angle interpolation for initialization~\cite{Zhou,NiMLI,ApteII}, layerwise training with earlier layers held fixed~\cite{Campos}, parameter transfer across instances~\cite{ShaydulinWeighted,Pelofske,LyngfeltTransfer,Transfer}, and selective retuning of individual layers~\cite{LayerTransfer}. When changing circuit depth, both how retaining existing angles constrains solution quality and what performance guarantees can be secured by reselecting angles solely from shallow expectation values remain to be clarified.

Here we study MaxCut on unweighted simple cubic graphs. By exploiting odd-cycle constraints on the maximum cut size and redistributing local contributions among adjacent edges, we bypass the difficulty of estimating individual edges independently in the presence of short cycles and prove the depth-three fixed-angle conjecture unconditionally. That conjecture, however, guarantees only the approximation ratio relative to the classical maximum cut, and on some graphs with short cycles, a depth-three circuit using optimal angles on the regular tree yields an expected cut fraction even lower than the depth-two optimum of the same graph. To determine the minimum gain from depth two to depth three under full optimization, we combine neighborhood overlaps among adjacent edges with the shared-angle constraint across edges and apply trigonometric polynomial bounds over continuous angle domains to bound local configurations jointly, establishing a sharp lower bound on the cross-depth gain across all connected cubic graphs other than the complete graph on four vertices.

Building on this framework, we construct a piecewise selection rule that uses only the expected cut fraction of any depth-two circuit to reselect all depth-three angles. This rule achieves the same worst-case gain guarantee as optimizing each graph separately. We further examine whether the approximation ratio and cross-depth gain guarantees are compatible under different parameter selection strategies. When existing angles are retained across changes in circuit depth, we use spin-correlation analysis to characterize the third-layer response with the first two layers held fixed and investigate both the performance loss and parameter retuning after removal of the final layer. Taken together, these results illustrate the interplay among circuit depth, shallow observations, and parameter reuse, providing a theoretical reference for understanding cross-depth performance limits and depth selection in variational quantum algorithms.
\section{QAOA model and local analysis}
\label{sec:model}

Let $G=(V,E)$ be a nonempty finite simple cubic graph with unit edge weights. With $n=|V|\geq4$ vertices and $m=|E|$ edges, we have $2m=3n$. The MaxCut cost and mixer Hamiltonians are
\begin{equation}
 C=\sum_{uv\in E}\frac{1-Z_u Z_v}{2},\qquad B=\sum_{v\in V}X_v ,
\end{equation}
where $X_v$ and $Z_v$ denote the Pauli $X$ and $Z$ operators acting on the qubit associated with vertex $v$, respectively~\cite{Farhi,Abbas}. For a depth-$p$ angle vector $\bm{\theta}_p=(\gamma_1,\beta_1,\ldots,\gamma_p,\beta_p)$, the standard QAOA state is
\begin{equation}
 \ket{\psi_p(\bm{\theta}_p)}=e^{-\ii\beta_p B}e^{-\ii\gamma_p C}\cdots e^{-\ii\beta_1 B}e^{-\ii\gamma_1 C}\ket{+}^{\otimes n}.
 \label{eq:circuit}
\end{equation}
In layer $j$, the cost evolution with angle $\gamma_j$ acts on all edges, followed by a mixer rotation with angle $\beta_j$ on all vertices. Let $C_{\max}(G)$ denote the maximum number of cut edges in $G$. For an ideal circuit, we define
\begin{align}
 F_p(G,\bm{\theta}_p)&=\frac{\bra{\psi_p(\bm{\theta}_p)} C\ket{\psi_p(\bm{\theta}_p)}}{m},\notag\\
 F_p^\star(G)&=\max_{\bm{\theta}_p} F_p(G,\bm{\theta}_p),\qquad
 c_{\max}(G)=\frac{C_{\max}(G)}{m}.
 \label{eq:normal}
\end{align}
Here $F_p$ is the expected cut fraction, $F_p^\star$ is its maximum at depth $p$, and $c_{\max}(G)$ is the maximum cut fraction. The approximation ratio is $F_p/c_{\max}(G)$.

For any edge $e=uv\in E$, let $\dist(w,e)$ denote the smaller of the graph distances from vertex $w$ to $u$ and to $v$. The depth-$p$ local neighborhood $N_p(e)$ is rooted at the unordered edge $uv$ and has edge set
\begin{equation}
 \{ab\in E:\min\{\dist(a,e),\dist(b,e)\}<p\}.
 \label{eq:cone}
\end{equation}
When $Z_u Z_v$ is propagated backward through the circuit in the Heisenberg picture, each mixer rotation preserves the operator support, whereas the commuting gates within each cost layer extend the support by at most one edge. At the first cost evolution, gates between vertices in the outermost shell cancel. Consequently, the cut probability of edge $e$ depends only on the circuit angles and the rooted isomorphism type of $N_p(e)$~\cite{Farhi,Lightcone}.

Let $i(e)$ and $j(e)$ denote the rooted isomorphism types of $N_2(e)$ and $N_3(e)$, with $p_i(\bm{\theta}_2)$ and $q_j(\bm{\theta}_3)$ the corresponding single-edge cut probabilities. The expected cut fractions at depths two and three take the form
\begin{align}
 F_2(G,\bm{\theta}_2)&=\frac1m\sum_{e\in E} p_{i(e)}(\bm{\theta}_2), \notag\\
 F_3(G,\bm{\theta}_3)&=\frac1m\sum_{e\in E} q_{j(e)}(\bm{\theta}_3).
 \label{eq:local}
\end{align}
Because $G$ is a simple cubic graph with unit edge weights, the number of rooted neighborhood types at fixed depth is independent of graph size, with 123 types at depth two and $930\,449$ at depth three. The latter count agrees with Braida \emph{et al.}~\cite{Braida}, and Appendix~\ref{app:local} uses Burnside's lemma to verify the number of depth-three extensions for each depth-two neighborhood type. In the sum of Eq.~\eqref{eq:local}, the edge contributions are subject to two constraints. Overlapping neighborhoods restrict which configurations can appear on adjacent edges, and sharing a single angle vector across the graph prevents choosing angles independently for different neighborhood types.

For any depth $p\geq1$, every edge of a cubic graph has a tree as its depth-$p$ neighborhood if and only if the graph has girth at least $2p+2$. Indeed, expanding outward from the edge $e$ layer by layer in distance to $e$ constructs a spanning tree of $N_p(e)$. If $N_p(e)$ contains a cycle, it contains an edge outside this spanning tree whose endpoints lie at distances at most $p-1$ and $p$ from $e$. The unique path between these endpoints in the spanning tree has length at most $(p-1)+1+p=2p$, so the edge closes a cycle of length at most $2p+1$. Conversely, any cycle of length at most $2p+1$ lies entirely within the depth-$p$ neighborhood of each of its edges. Whenever a cubic graph has girth at least $2p+2$, all depth-$p$ edge neighborhoods are isomorphic trees, and at fixed angles $F_p(G,\bm{\theta}_p)$ takes the same value across all such graphs. The resulting girth thresholds at depths two and three are 6 and 8, respectively.
\section{Fixed-angle approximation guarantee at depth three}
\label{sec:fixed}

\begin{figure*}[t]
 \centering
 \includegraphics[width=.98\textwidth]{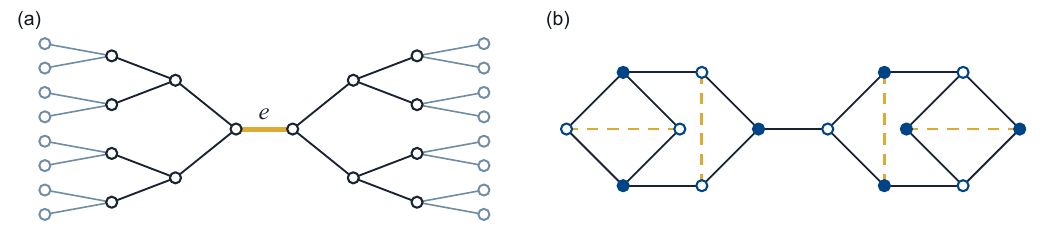}
 \caption{\label{fig:L}Depth-three tree neighborhood and extremal graph $L_{14}$. (a) The depth-three neighborhood $N_3(e)$ of an edge $e$ in a cubic graph of girth at least 8. The thick root edge $e$ and the dark edges form $N_2(e)$. The lighter edges are added at depth three. (b) The 14-vertex extremal graph $L_{14}$. Filled and open vertices define a maximum cut that leaves the four dashed edges uncut, giving $c_{\max}(L_{14})=17/21$.}
\end{figure*}

Whenever a cubic graph has girth at least 8, every edge shares the depth-three tree neighborhood shown in Fig.~\ref{fig:L}(a). Let $t(\bm{\theta}_3)$ denote the cut probability of an edge with this neighborhood, so that $F_3(G,\bm{\theta}_3)=t(\bm{\theta}_3)$ on every such graph. We set $\tau=\max_{\bm{\theta}_3} t(\bm{\theta}_3)$ and call any angle vector $\bm{\theta}_3^{\rm tree}$ satisfying $t(\bm{\theta}_3^{\rm tree})=\tau$ a tree maximizer.

\begin{theorem}[Fixed-angle bound and equality]\label{thm:tree}
For every tree maximizer $\bm{\theta}_3^{\rm tree}$ and every nonempty finite simple cubic graph $G$,
\begin{equation}
 \frac{F_3^\star(G)}{c_{\max}(G)}\geq
 \frac{F_3(G,\bm{\theta}_3^{\rm tree})}{c_{\max}(G)}\geq\tau ,
 \label{eq:mainratio}
\end{equation}
where $0.792398<\tau<0.792399$. For each of the two approximation ratios, attaining the bound $\tau$ is equivalent to $G$ being bipartite with girth at least 8.
\end{theorem}

Short cycles can push individual edge cut probabilities at $\bm{\theta}_3^{\rm tree}$ below $\tau$ and even lower the global expected cut fraction below $\tau$, yet odd cycles among them also reduce the classical maximum cut fraction $c_{\max}(G)$. The approximation bound in Theorem~\ref{thm:tree} is equivalent to
\[
 \tau-F_3(G,\bm{\theta}_3^{\rm tree})\leq\tau\bigl[1-c_{\max}(G)\bigr].
\]
Below we first use odd cycles to derive a local lower bound on the uncut edge fraction $1-c_{\max}(G)$ on the right-hand side. We then redistribute contributions across adjacent edges to offset individual edge deficits and control the drop of the global expected cut fraction below $\tau$ on the left-hand side.

\subsection{Local constraints on maximum cuts from odd cycles}

On the four-vertex complete graph $K_4$, for example, any cut severs at most four of the six edges, giving $F_3^\star(K_4)\leq c_{\max}(K_4)=2/3<\tau$. More generally, every cut leaves at least one edge uncut on each odd cycle, so $c_{\max}(G)<1$ whenever $G$ contains an odd cycle. Because a single uncut edge can belong to multiple odd cycles, summing contributions over odd cycles directly can overcount uncut edges. We instead weight edges within each neighborhood using non-backtracking walks so that every edge receives the same total weight in the global sum.

Let $W_k(e)$ denote the multiset of terminal edges of non-backtracking walks starting with $e$ and traversing $k$ additional edges, counting both starting orientations of $e$ for $k>0$ and counting $e$ once for $k=0$. The cardinalities of $W_k(e)$ for $k=0,1,2,3$ are $1,4,8,16$, respectively. Each terminal edge has an endpoint at distance at most $2$ from $e$ and therefore belongs to $N_3(e)$. Conversely, for any edge $ab$ of $N_3(e)$ other than $e$ with $\dist(a,e)\leq\dist(b,e)$, we have $\dist(a,e)\leq2$. Starting with $e$, following a shortest path to $a$, and appending $ab$ yields a non-backtracking walk terminating at $ab$, so the terminal edges of $W_0(e)$ through $W_3(e)$ cover all edges of $N_3(e)$. For a binary vertex assignment $z\in\{0,1\}^{V(N_3(e))}$, let $u_h(z)=1$ if the two endpoints of $h$ take the same value under $z$ and $u_h(z)=0$ otherwise, and define
\begin{align}
 d_e &=\min_z \sum_{k=0}^3 \omega_k \sum_{h\in W_k(e)}u_h(z),\notag\\
 (\omega_0,\omega_1,\omega_2,\omega_3)&=(16,8,4,1).
 \label{eq:defect}
\end{align}
Thus $d_e$ depends only on the rooted isomorphism type of $N_3(e)$. Because all weights are positive and the terminal edges cover all edges of $N_3(e)$, we have $d_e>0$ if and only if $N_3(e)$ contains an odd cycle. Reversing each non-backtracking walk exchanges its initial and terminal edges, so summing over all initial edges $e$ gives every edge the exact total weight $16+32+32+16=96$. Restricting a single maximum cut of $G$ to each neighborhood yields
\begin{equation}
 \sum_{e\in E} d_e\leq 96m\bigl(1-c_{\max}(G)\bigr).
 \label{eq:defectsum}
\end{equation}

\subsection{Contribution redistribution across adjacent edges}
\label{sec:redist}

On a bipartite graph, every edge satisfies $d_e=0$, yet short even cycles can still push individual edge cut probabilities below $\tau$. Removing one edge from each of two copies of $K_{3,3}$ and pairing the exposed vertices across the copies yields a 12-vertex bipartite cubic graph $J$. To bound edge cut probabilities across neighborhood types rigorously, we first choose a reference angle vector $\bm{\theta}_3^{(0)}$ close to the tree maximizers, with rational tangent coordinates given in Appendix~\ref{app:local}, and set $\tau_0=t(\bm{\theta}_3^{(0)})$ and $q_e=q_{j(e)}(\bm{\theta}_3^{(0)})$. At $\bm{\theta}_3^{(0)}$, each new edge of $J$ has cut probability about $0.627$, below $\tau_0$, whereas each of its four neighboring edges has cut probability about $0.858$. The average cut probability over these five edges is about $0.812$, already exceeding $\tau_0$.

This example shows that contributions from neighboring edges can offset the deficit of an individual edge relative to the tree value. To test this compensation across the finite set of local configurations, we adjust each edge contribution from $q_e$ to $q_e-P_e$. Each transfer term $P_e$ must be determined solely by $N_3(e)$, and all transfer terms must cancel in the global sum. Let $n_6(e)$ count the unoriented simple six-cycles passing through edge $e$, and write $h\sim e$ when two distinct edges $h$ and $e$ share an endpoint. For integers $a_0,\ldots,a_{122}$, define
\begin{align}
 A_e&=a_{i(e)}+165n_6(e),\notag\\
 P_e&=10^{-5}\sum_{h\sim e}(A_e-A_h).
 \label{eq:transfer}
\end{align}
The line graph of a simple cubic graph is four-regular, and $P_e$ is $10^{-5}$ times the $e$th component of its Laplacian applied to $A$. In the global sum, the terms $A_e-A_h$ and $A_h-A_e$ from each pair of neighboring edges cancel, giving $\sum_{e\in E} P_e=0$. Moreover, every $h\sim e$ satisfies $N_2(h)\subseteq N_3(e)$. Any simple six-cycle through $h$ contains the shared endpoint of $e$ and $h$, and traversing three edges in each direction from this endpoint covers the entire cycle. Therefore, $N_3(e)$ contains every six-cycle through $h$ and determines $P_e$ on its own.

By Eq.~\eqref{eq:defectsum}, the global average of $d_e/200$ is at most $(96/200)\bigl[1-c_{\max}(G)\bigr]$. Since $96/200=0.48<\tau$, the average of this correction stays within the drop $\tau\bigl[1-c_{\max}(G)\bigr]$ permitted by Theorem~\ref{thm:tree}. Among all $930\,449$ depth-three rooted neighborhood types of simple cubic graphs, excluding the tree neighborhood and the neighborhood of $K_4$ leaves $930\,447$ types, which we call \emph{ordinary} types. A single choice of 123 integers $a_0,\ldots,a_{122}$ ensures that $P_e$ in Eq.~\eqref{eq:transfer} satisfies, simultaneously for every ordinary type,
\begin{equation}
 q_e+\frac{d_e}{200}-P_e\ \geq\ 0.79377 .
 \label{eq:fixedlocal}
\end{equation}
This inequality is verified using lower bounds on the edge cut probabilities that account for rounding errors (Appendix~\ref{app:local}), and the verification data provide the 123 integer coefficients. When $N_3(e)$ is a tree, all edges can be cut simultaneously, so $d_e=0$. Because edge $e$ and its four neighboring edges share the same depth-two neighborhood type and belong to no six-cycles, we also have $P_e=0$.

\subsection{Global approximation bound and equality conditions}
\label{sec:all}

Equation~\eqref{eq:fixedlocal} establishes the local bound at the reference vector $\bm{\theta}_3^{(0)}$. Because circuit angle symmetries preserve every edge cut probability on a cubic graph (Appendix~\ref{app:angles}), any tree maximizer $\bm{\theta}_3^{\rm tree}$ can be compared with $\bm{\theta}_3^{(0)}$ up to symmetry. Combining the distance bound and the bounds on the tree optimum from Appendix~\ref{app:opt} with the Lipschitz bound on single-edge cut probabilities from Appendix~\ref{app:local} yields, for every depth-three rooted neighborhood,
\begin{align}
 0.792398<\tau_0\leq\tau&<0.792399,\notag\\
 |q_{j(e)}(\bm{\theta}_3^{\rm tree})-q_e|&<6\times10^{-6}.
 \label{eq:treeaccuracy}
\end{align}
On the tree neighborhood, $d_e=P_e=0$ and $q_{j(e)}(\bm{\theta}_3^{\rm tree})=\tau$. On every ordinary type, combining Eqs.~\eqref{eq:fixedlocal} and~\eqref{eq:treeaccuracy} gives $q_{j(e)}(\bm{\theta}_3^{\rm tree})+d_e/200-P_e>0.79376>\tau+0.00136$.

Let $r_G$ denote the fraction of edges of ordinary type in $G$. On any finite simple cubic graph $G$ with no $K_4$ connected component, averaging over all edges and using $\sum_{e\in E} P_e=0$ together with Eq.~\eqref{eq:defectsum} gives
\begin{equation}
 F_3(G,\bm{\theta}_3^{\rm tree})\geq\tau-0.48\bigl(1-c_{\max}(G)\bigr)+0.00136r_G .
 \label{eq:strong}
\end{equation}
On $K_4$, we have $c_{\max}(K_4)=2/3$ and $r_{K_4}=0$. Direct evaluation gives $F_3(K_4,\bm{\theta}_3^{(0)})>0.62090$, and Eq.~\eqref{eq:treeaccuracy} yields $F_3(K_4,\bm{\theta}_3^{\rm tree})>0.620894>\tau-0.515/3$. Relaxing $0.48$ to $0.515$ in Eq.~\eqref{eq:strong} therefore covers every connected component. Weighting components by their edge counts and subtracting $\tau c_{\max}(G)$ yields, for every nonempty finite simple cubic graph $G$,
\begin{align}
 F_3(G,\bm{\theta}_3^{\rm tree})-\tau c_{\max}(G)
 &\geq(\tau-0.515)\bigl(1-c_{\max}(G)\bigr)\notag\\
 &\quad+0.00136r_G .
 \label{eq:eqcase}
\end{align}

Since $\tau-0.515>0$, Eq.~\eqref{eq:eqcase} establishes the approximation guarantee in Theorem~\ref{thm:tree}. Equality in either ratio requires $c_{\max}(G)=1$ and $r_G=0$. The first condition implies that $G$ is bipartite and hence has no $K_4$ component, while the second excludes all ordinary types. Every edge therefore has a tree neighborhood at depth three, and the girth criterion in Sec.~\ref{sec:model} implies that $G$ has girth at least 8.

Conversely, if $G$ is bipartite and has girth at least 8, every edge has a tree neighborhood at depth three and $c_{\max}(G)=1$. Then $F_3(G,\bm{\theta}_3)=t(\bm{\theta}_3)$ for every $\bm{\theta}_3$, so both approximation ratios in Eq.~\eqref{eq:mainratio} equal $\tau$. Sharing a tree maximizer across all cubic graphs therefore achieves the same worst-case approximation ratio as optimizing the angles separately for each graph.
\section{Worst-case gain from depth two to depth three}
\label{sec:gain}

\subsection{Worst-case gain and extremal graph}

Theorem~\ref{thm:tree} establishes an approximation guarantee for depth-three QAOA relative to the classical maximum cut. Yet a depth-three circuit at a tree maximizer $\bm{\theta}_3^{\rm tree}$ can yield an expected cut fraction below the depth-two optimum on the same graph.

The 14-vertex graph $L_{14}$ in Fig.~\ref{fig:L}(b) consists of two isomorphic seven-vertex subgraphs joined by a bridge. Each subgraph contains a triangle and a copy of $K_4$ with one edge removed. The two vertices of degree two in this copy connect to distinct vertices of the triangle. The remaining vertex of the triangle is an endpoint of the bridge.

Direct evaluation at the tree reference vector $\bm{\theta}_3^{(0)}$ gives $F_3(L_{14},\bm{\theta}_3^{(0)})<0.704620$, whereas the depth-two reference angle vector for $L_{14}$ in Table~\ref{tab:reference} of Appendix~\ref{app:local} already achieves an expected cut fraction above $0.705829$. Combining these bounds with Eq.~\eqref{eq:treeaccuracy} shows that every tree maximizer $\bm{\theta}_3^{\rm tree}$ satisfies
\begin{equation}
 F_3(L_{14},\bm{\theta}_3^{\rm tree})<0.704626<0.705829<F_2^\star(L_{14}).
 \label{eq:incompatible}
\end{equation}
Thus the expected cut fraction falls short of the depth-two optimum by more than $0.12$ percentage points.

Depth-two QAOA already attains the maximum cut on $K_4$, the only simple cubic graph on four vertices (Appendix~\ref{app:k4}). The optimal gain is therefore zero on this graph and on any disjoint union of copies of $K_4$. To obtain a positive uniform lower bound, we consider the class $\mathcal G$ of connected simple cubic graphs with at least six vertices. We define the gain on a graph and its infimum over $\mathcal G$ by
\begin{equation}
 \Delta_G=F_3^\star(G)-F_2^\star(G),\quad
 \Delta_{23}=\inf_{G\in\mathcal G}\Delta_G .
 \label{eq:delta}
\end{equation}

For any depth-two angle vector $\bm{\theta}_2$, a deterministic selection rule $S$ chooses all six depth-three angles $S(f)$ solely from the expected cut fraction $f=F_2(G,\bm{\theta}_2)$. The gain is measured relative to the value $f$ attained by the depth-two circuit. The worst-case gain of $S$ and its supremum over all such rules are defined by
\begin{align}
 A(S)&=\inf_{\substack{G\in\mathcal G\\\bm{\theta}_2}}
 \bigl[F_3\bigl(G,S(F_2(G,\bm{\theta}_2))\bigr)-F_2(G,\bm{\theta}_2)\bigr],
 \notag\\
 \Delta_{\rm sel}&=\sup_S A(S).
 \label{eq:minimax}
\end{align}
For each graph, consider a depth-two optimum in Eq.~\eqref{eq:minimax}. The depth-three circuit chosen by $S$ yields at most $F_3^\star(G)$. Since $L_{14}\in\mathcal G$, we obtain $\Delta_{\rm sel}\leq\Delta_{23}\leq\Delta_{L_{14}}$.

\begin{theorem}[Worst-case gain and piecewise selection]\label{thm:gain}
On the graph class $\mathcal G$,
\begin{equation}
 \Delta_{\rm sel}=\Delta_{23}=\Delta_{L_{14}}.
 \label{eq:main}
\end{equation}
Up to isomorphism, $L_{14}$ is the unique graph in $\mathcal G$ minimizing $\Delta_G$. The minimum satisfies
\begin{equation}
 0.024370<\Delta_{23}<0.024371,
 \label{eq:interval}
\end{equation}
whereas every graph in $\mathcal G$ not isomorphic to $L_{14}$ satisfies $\Delta_G\geq0.02438$. A deterministic selection rule $S$, constant on each of finitely many intervals of $f$, attains $A(S)=\Delta_{23}$.
\end{theorem}

To prove both equalities in Eq.~\eqref{eq:main}, it suffices to construct a rule $S$ with $A(S)\geq\Delta_{L_{14}}$. At $f=F_2^\star(L_{14})$, the rule must return a depth-three maximizer of $L_{14}$.

Graphs with very different structures can yield the same input. For any $G\in\mathcal G$ of girth at least 6, setting all depth-two angles to zero gives $f=1/2$, while Table~\ref{tab:reference} gives $f>0.7559$ at the depth-two tree reference angles together with $1/2<F_2^\star(L_{14})<0.7559$. Along the line segment joining these two angle vectors, continuity of $F_2$ ensures that the same input is attainable on $G$. At this common input, the rule must return the same angles and achieve an expected cut fraction of at least $F_3^\star(L_{14})$ on all these graphs.

We partition the range of $f$ into 18 intervals, each with a single set of depth-three angles whose rational tangent coordinates are given in Table~\ref{tab:angles}. For a given $f$, we choose the smallest upper endpoint $h\geq f$ among these 18 intervals and denote the corresponding depth-three angles by $S_{\rm rat}(f)$. We use the shared angles and overlapping neighborhoods of Sec.~\ref{sec:model} to bound the gain on each interval. The margin on the other graphs then allows us to adjust the preset angles on the first interval to attain equality on $L_{14}$.

\subsection{From local inequalities to global gain bounds}
\label{sec:dual}

Fix the depth-three angles $\bm{\theta}_3$ associated with an interval $[\ell,h]$, and verify the gain bound $F_3(G,\bm{\theta}_3)-f\geq a$ on that interval. Maximizing the cut probability separately for each depth-two neighborhood type would allow different edges to use incompatible angles. To preserve the constraint that all edges share the same angles, we partition the depth-two angle space into finitely many regions and construct a finite set of vectors $V\in\mathbb R^{123}$ on each region such that every $\bm{\theta}_2$ in that region satisfies
\begin{equation}
 F_2(G,\bm{\theta}_2)\ \leq\ \max_V \frac1m\sum_{e\in E} V_{i(e)}.
 \label{eq:upper}
\end{equation}
This bound averages over all edges before maximizing over $V$. The vectors $V$ are constructed in Sec.~\ref{sec:shared}.

Let $b_e\leq q_{j(e)}(\bm{\theta}_3)$ be a lower bound on the cut probability of edge $e$ at the preset angles. We introduce two corrections. The counting correction $c_e$ depends on $N_3(e)$. For each $V$, we also assign three numbers summing to zero to the three edges incident on each vertex. Let $P_e^V$ be the sum of the numbers assigned to $e$ at its endpoints. These assignments may vary with $V$, but the preset angles $\bm{\theta}_3$ remain fixed.

\begin{lemma}\label{lem:row}
Fix a graph $G$ and a region of the depth-two angle space. Suppose that $\sum_{e\in E}c_e\leq0$ and that for each $V$ in Eq.~\eqref{eq:upper} there exist $s\geq0$ and an assignment satisfying the zero-sum condition above such that for every edge $e\in E$ we have
\begin{equation}
 b_e+c_e\ \geq\ a+sV_{i(e)}+(1-s)H+P_e^{V},
 \label{eq:row}
\end{equation}
where $H=h$ when $s\leq1$ and $H=\ell$ when $s>1$. Then $F_3(G,\bm{\theta}_3)\geq f+a$ for every $\bm{\theta}_2$ in the region satisfying $f=F_2(G,\bm{\theta}_2)\in[\ell,h]$.
\end{lemma}

\noindent\emph{Proof.}
For any such $\bm{\theta}_2$, choose a maximizing $V$ in Eq.~\eqref{eq:upper}. Its edge average $\bar V=m^{-1}\sum_{e\in E} V_{i(e)}$ satisfies $\bar V\geq f$. We average Eq.~\eqref{eq:row} over all edges. The assignments cancel at each vertex, and the counting correction has nonpositive average. Thus
\begin{equation}
 F_3(G,\bm{\theta}_3)-f\geq a+s(\bar V-f)+(1-s)(H-f)\geq a .
 \label{eq:summed}
\end{equation}
The last two terms in the middle expression are nonnegative by $s\geq0$, $\bar V\geq f$, and the choice of endpoint $H$. \qedherep

For $s=1$, averaging Eq.~\eqref{eq:row} over the graph gives $F_3(G,\bm{\theta}_3)\geq a+\bar V$. For $s=0$, it suffices to show that $F_3(G,\bm{\theta}_3)\geq h+a$. We may choose $s$ separately for each $V$. The sign of $1-s$ determines whether to use $h$ or $\ell$.

\subsection{Shared angles and constraints from adjacent edges}
\label{sec:shared}

Within each angle region, the Bernstein expansions of all 123 cut probabilities share the same nonnegative weights, which sum to $1$. The weighted average of the four-dimensional grid indices defines an auxiliary variable common to all types. For each type, we bound the Bernstein coefficients on the grid from above by an affine function. Averaging with the same weights gives an affine upper bound on the cut probability in this common variable.

Summing the bounds over all edges before maximization allows slopes of opposite signs to cancel. The sum is affine and attains its maximum over the four-dimensional box enclosing the grid at a vertex. Thus at most $2^4=16$ vectors $V$ suffice per region in Eq.~\eqref{eq:upper} (Appendix~\ref{app:angles}).

At a vertex $v$, the depth-three neighborhood of each incident edge contains every vertex within distance two of $v$ and all edges incident on those vertices. This shared neighborhood determines the depth-two neighborhood types of all three edges and, when needed, further distinguishes edges of the same type (Appendix~\ref{app:labels}). When the three edges belong to three distinct classes, we assign $(u+w,-u,-w)$ in a prescribed order, with $u,w$ depending on the sorted triple of classes and $V$. Edges in the same class receive equal values, and the assignments to all three incident edges sum to zero. Thus the assignment is identical regardless of which incident edge neighborhood is used.

The counting correction $c_e$ uses connectivity and cycle structure to constrain how often different neighborhoods occur. In Fig.~\ref{fig:L}(b), only the two horizontal dashed edges inside the diamonds have both endpoints at distance 3 from the central bridge of $L_{14}$, so the depth-three neighborhood of the bridge contains the other 19 edges. Let $G\in\mathcal G$ be a graph not isomorphic to $L_{14}$ and suppose that the rooted neighborhood $N_3(e)$ of an edge $e$ in $G$ is isomorphic to this bridge neighborhood. At least one of the two corresponding edges must be absent from $G$. Otherwise, the 14 vertices would form a connected component isomorphic to $L_{14}$.

Choose a side with a missing edge, and map $e$ to the edge of the triangle disjoint from $e$ on that side. In $L_{14}$, both endpoints of the horizontal dashed edge on that side lie at distance 2 from this triangle edge, so the image edge has the same depth-two type as its counterpart in $L_{14}$, while the missing edge changes its depth-three type. Its endpoints have a unique common neighbor whose third incident edge is $e$. The map is therefore injective. The number of edges of the bridge type cannot exceed the number satisfying the two conditions on the image type. Subtracting the corresponding indicators gives a counting term with nonpositive sum over the graph.

\subsection{Sharp gain bound and piecewise selection rule}
\label{sec:sharp}

Fix the preset angles, a depth-two angle region, and a vector $V$. On either side of $s=1$, the right-hand side of Eq.~\eqref{eq:row} is affine in $s$ and the assignment coefficients. We group edges with the same depth-two type and the same expression for $P_e^V$. The right-hand side is constant within each group, so we need only test the smallest value of $b_e+c_e$ in that group.

Appendix~\ref{app:counts} proves the counting inequalities, gives the integer tests for the local bounds, and treats graphs with at most 10 vertices and the exceptional graph $D_{20}$ separately. Together with Lemma~\ref{lem:row}, these results show that for every graph in $\mathcal G$ not isomorphic to $L_{14}$, the rule $S_{\rm rat}$ guarantees a gain of at least $0.02438$ whenever $f\leq0.88$. Only $K_{3,3}$ can attain $f>0.88$, where the gain exceeds $0.09$ (Appendix~\ref{app:smallrows}).

For $L_{14}$, the depth-two reference angles in Table~\ref{tab:reference} and the depth-three reference angles $\bm{\theta}_3^{L_{14}}$ in Table~\ref{tab:angles} give lower bounds on the respective optima. Combining these with the upper bounds in Appendices~\ref{app:angles} and~\ref{app:opt} yields
\begin{align}
 0.705829 &< F_2^\star(L_{14})<0.705830,\notag\\
 0.730200 &< F_3^\star(L_{14})<0.730201 .
 \label{eq:Lvalues}
\end{align}
The tighter bounds in Table~\ref{tab:reference} give $0.024370<\Delta_{L_{14}}<0.024371$. For every other graph $G$, applying $S_{\rm rat}$ at $f=F_2^\star(G)$ yields $\Delta_G\geq0.02438>\Delta_{L_{14}}$. Hence $\Delta_{23}=\Delta_{L_{14}}$, and $L_{14}$ is the unique minimizer up to isomorphism. This proves Eq.~\eqref{eq:interval}.

Since $F_2^\star(L_{14})<0.709$, every input on $L_{14}$ falls in the first interval. The corresponding preset angles $\bm{\theta}_3^{L_{14}}$ yield an expected cut fraction within $10^{-14}$ of $F_3^\star(L_{14})$. Appendix~\ref{app:L} locates an exact depth-three maximizer of $L_{14}$ near these angles. Replacing only the preset angles on the first interval with this maximizer gives the rule $S$.

On $L_{14}$, the rule $S$ yields $F_3^\star(L_{14})$ for every depth-two input, ensuring a gain of at least $\Delta_{L_{14}}$. On every other graph in $\mathcal G$, only inputs in the first interval are affected. The bounds on the angle displacement and derivatives imply that the expected cut fraction changes by less than $6\times10^{-7}$ (Appendices~\ref{app:local} and~\ref{app:L}). Since $0.02438-6\times10^{-7}>\Delta_{L_{14}}$, the resulting gain remains strictly above $\Delta_{L_{14}}$. Thus $A(S)\geq\Delta_{L_{14}}$. The upper bounds now give $A(S)=\Delta_{\rm sel}=\Delta_{23}=\Delta_{L_{14}}$, proving Theorem~\ref{thm:gain}.
\section{Shallow information and parameter selection across depths}
\label{sec:select}

\subsection{Information required to guarantee cross-depth gains}
\label{sec:verifyrows}

\begin{theorem}[One-bit rule]\label{thm:bit}
There exist two fixed depth-three angle vectors $\bm{\theta}_3^{\rm low}$ and $\bm{\theta}_3^{\rm high}$ such that, for every $G\in\mathcal G$ and every expected cut fraction $f$ attainable at depth two on $G$,
\[
\begin{cases}
 F_3(G,\bm{\theta}_3^{\rm low})\geq f+0.020, & f<0.7607,\\
 F_3(G,\bm{\theta}_3^{\rm high})\geq f+0.020, & f\geq0.7607.
\end{cases}
\]
For any family $\{\mu_n\}$ of distributions over depth-three angles indexed only by the vertex count $n$, there exist an $n$-vertex graph $G\in\mathcal G$ and an attainable input $f$ on that graph for which $\mathbb E_{\bm{\theta}_3\sim\mu_n}[F_3(G,\bm{\theta}_3)]< f+0.020$.
\end{theorem}

Table~\ref{tab:angles} lists the rational tangent coordinates of these two angle vectors. We set $c_e=0$ in Lemma~\ref{lem:row}, leaving only the zero-sum assignments at each vertex. The integer tests in Appendix~\ref{app:certs} and the checks for small graphs in Appendix~\ref{app:smallrows} establish the following guarantees throughout $\mathcal G$. The vector $\bm{\theta}_3^{\rm low}$ guarantees a gain of at least $0.020$ when $f\leq0.76090$, and $\bm{\theta}_3^{\rm high}$ gives the same guarantee when $f\geq0.76045$. The threshold $0.7607$ lies inside the overlap $[0.76045,0.76090]$.

The truncated tetrahedron $T$ and the bipartite graph $J$ of Sec.~\ref{sec:redist} both belong to $\mathcal G$ and have 12 vertices. The depth-two reference circuits specified in Table~\ref{tab:reference} give $f_T\simeq0.721<0.7607<f_J\simeq0.828$, so the one-bit rule assigns different angles to the two graphs. A rule based only on the vertex count must use the same angle distribution for both. Let $\bar g_T$ and $\bar g_J$ denote the expected gains over the respective reference values under this distribution. The weighted gain upper bound in Appendix~\ref{sec:blind} gives $0.783\bar g_T+0.217\bar g_J<0.01731$, so at least one expected gain falls below $0.01731$. In particular, no single set of depth-three angles shared across all graphs can guarantee a gain of $\Delta_{23}$.

A table shared across $\mathcal G$ must contain at least three preset angle vectors to guarantee a gain of $\Delta_{23}$. For the two graphs above and $L_{14}$, Appendix~\ref{sec:blind} bounds the weighted gain for each pair under shared angles. A single distribution can give an expected gain of at least $0.02410$ over the corresponding depth-two reference value on at most one of the three graphs. Even if we choose the better of two fixed distributions for each graph, the expected gain on at least one graph falls below $0.02410<\Delta_{23}$.

\subsection{Compatibility of the two performance guarantees}
\label{sec:conflict}

\begin{theorem}\label{thm:compat}
For every $G\in\mathcal G$ and every expected cut fraction $f$ attainable at depth two on $G$, one additional exact evaluation of the depth-three expected cut fraction at a tree maximizer suffices to select depth-three angles $\bm{\theta}_3$ satisfying
\[
 F_3(G,\bm{\theta}_3)\geq\max\bigl\{f+\Delta_{23},\,\tau c_{\max}(G)\bigr\}.
\]
No selection rule based solely on the vertex count $n$ and $f$ can guarantee this inequality across $\mathcal G$, even if the left-hand side is replaced by the expectation of $F_3$ over a randomized angle distribution.
\end{theorem}

\noindent\emph{Proof.}
Evaluate the depth-three expected cut fraction exactly at a tree maximizer $\bm{\theta}_3^{\rm tree}$. If $F_3(G,\bm{\theta}_3^{\rm tree})\geq f+\Delta_{23}$, we set $\bm{\theta}_3=\bm{\theta}_3^{\rm tree}$, and Theorem~\ref{thm:tree} guarantees the approximation ratio. Otherwise we use the piecewise selection rule $S$ of Theorem~\ref{thm:gain} and set $\bm{\theta}_3=S(f)$, giving
\[
 F_3\bigl(G,S(f)\bigr)\geq f+\Delta_{23}>F_3(G,\bm{\theta}_3^{\rm tree})\geq\tau c_{\max}(G).
\]
Both guarantees hold in either case. This joint selection strategy requires neither knowledge of $c_{\max}(G)$ nor a prior evaluation of $F_3\bigl(G,S(f)\bigr)$.

Consider the two 14-vertex graphs $L_{14}$ and $H_{14}$. The bipartite graph $H_{14}\in\mathcal G$ constructed in Appendix~\ref{sec:H14} has girth at least 6, so Sec.~\ref{sec:gain} implies that the depth-two optimum $f_\star=F_2^\star(L_{14})$ is also attainable on $H_{14}$. Any selection rule depending only on $n$ and $f$ must assign the same angle distribution to the common input $(14,f_\star)$.

By Theorem~\ref{thm:gain}, $F_3^\star(L_{14})=f_\star+\Delta_{23}$. Achieving an expected gain of $\Delta_{23}$ on $L_{14}$ therefore requires the chosen angles to belong with probability $1$ to the set of depth-three maximizers of $L_{14}$. Yet Appendix~\ref{sec:H14} proves that every depth-three maximizer $\bm{\theta}_3^\star$ of $L_{14}$ satisfies
\begin{equation}
 F_3(H_{14},\bm{\theta}_3^\star)<0.772717<\tau-0.0196 .
 \label{eq:ratiofail}
\end{equation}
Since $c_{\max}(H_{14})=1$, the same angle distribution gives an expected approximation ratio on $H_{14}$ more than $1.96$ percentage points below $\tau$. Thus no deterministic or randomized rule based solely on $n$ and $f$ can guarantee both bounds across $\mathcal G$. \qedherep

\subsection{Error in estimating the depth-two expected cut fraction}
\label{sec:error}

For fixed depth-two angles $\bm{\theta}_2$, Eq.~\eqref{eq:local} expresses $f=F_2(G,\bm{\theta}_2)$ as a weighted average of the cut probabilities for the 123 depth-two neighborhood types. Counting edges of each type gives $f$ to fixed precision in $O(m)$ classical operations. Alternatively, we estimate $f$ by the sample mean $\widehat f$ of the cut fractions from independent repeated measurements of the depth-two circuit. By locality, we can partition the edge cut indicators into at most 125 classes. The indicators within each class are mutually independent. Appendix~\ref{app:samples} uses this property to construct a confidence interval $[l,u]$ at a prescribed confidence level.

For $|\widehat f-f|\leq0.0002$, the one-bit rule applied to $\widehat f$ instead of $f$ still guarantees a gain of at least $0.020$. An error of this size can change the outcome of the threshold test at $0.7607$ only when $f$ lies in the overlap where both vectors are valid.

Suppose the confidence interval covers the true value, so that $f\in[l,u]$. We use $f_0=\max\{1/2,l\}$ as input to both the piecewise rule and the joint strategy. Setting all angles to zero on $G\in\mathcal G$ gives an expected cut fraction of $1/2$. If $l>1/2$, then $l$ lies between $1/2$ and $f$. By continuity, $F_2$ attains $l$ along the line segment from zero to $\bm{\theta}_2$. Thus $f_0$ is attainable on $G$ and $f-f_0\leq u-l$.

By Sec.~\ref{sec:sharp} and the tighter bounds in Table~\ref{tab:reference}, the explicit rule $S_{\rm rat}$ in Table~\ref{tab:angles} satisfies $A(S_{\rm rat})>0.02437$. It follows that
\begin{align}
 F_3\bigl(G,S_{\rm rat}(f_0)\bigr)-f&\geq A(S_{\rm rat})-(u-l)\notag\\
 &>0.02437-(u-l).
 \label{eq:robust}
\end{align}
When $u-l\leq0.004$, the resulting gain exceeds $0.02037$.

The joint selection strategy of Theorem~\ref{thm:compat} uses the exact rule $S$ with input $f_0$. Assuming the depth-three expected cut fraction at a tree maximizer is known exactly, $f_0\geq f-(u-l)$ yields
\[
 F_3(G,\bm{\theta}_3)\geq
 \max\bigl\{\tau c_{\max}(G),\,f+\Delta_{23}-(u-l)\bigr\}.
\]
The approximation guarantee is unchanged, and the gain bound decreases by at most the interval width.
\section{Third-layer response and minimum circuit depth}
\label{sec:pulse}

\subsection{Gain from optimizing only the third layer}

The piecewise rule in Sec.~\ref{sec:gain} and the one-bit rule in Sec.~\ref{sec:verifyrows} both allow all six angles to change. Write $\bm{\theta}_3=(\bm{\theta}_2,\gamma_3,\beta_3)$. With the first two layers fixed at $\bm{\theta}_2$, the largest expected cut fraction attainable by optimizing only the two new angles is
\begin{equation}
 H_G(\bm{\theta}_2)=\max_{\gamma_3,\beta_3} F_3(G,\bm{\theta}_2,\gamma_3,\beta_3).
 \label{eq:continuation}
\end{equation}
For a given depth-two maximizer $\bm{\theta}_2^\star$, let $A_G$ denote the gain from optimizing only the third layer. Setting both new angles to zero preserves the depth-two optimum. Optimizing all six angles gives the full gain $\Delta_G$ in Eq.~\eqref{eq:delta}. Hence
\begin{equation}
 A_G=H_G(\bm{\theta}_2^\star)-F_2^\star(G),\qquad
 0\leq A_G\leq\Delta_G .
 \label{eq:changes}
\end{equation}

Let $\mathcal G_{\geq8}$ denote the subclass of graphs in $\mathcal G$ with girth at least 8. By the girth criterion in Sec.~\ref{sec:model}, all graphs in $\mathcal G_{\geq8}$ share the same objective function at each of depths two and three. Table~\ref{tab:depth} compares three strategies on the extremal graph $L_{14}$ and on $\mathcal G_{\geq8}$.

On $L_{14}$ and $\mathcal G_{\geq8}$, $A_G$ equals about $43\%$ and $55\%$ of $\Delta_G$, respectively, and both values fall below $\Delta_{23}$. In particular, the gain on $L_{14}$ is only about $1.04$ percentage points. By Theorem~\ref{thm:bit}, the one-bit rule guarantees a gain of at least two percentage points across all of $\mathcal G$. Consequently, reselecting all six angles using a single bit of information achieves a strictly larger worst-case gain than retaining optimal depth-two angles and optimizing only the third layer.

\begin{table}[tbp]
\caption{\label{tab:depth}Gains at depth three over the depth-two optimum $F_2^\star(G)$, in percentage points. The one-bit rule takes $f=F_2^\star(G)$ as input. Each entry is accurate to within $0.005$ percentage points for every depth-two maximizer (Appendix~\ref{app:prefix}).}
\begin{ruledtabular}
\begin{tabular}{lccc}
Graph & Third layer only & One-bit rule & All six angles\\
\hline
$L_{14}$ & 1.04 & 2.28 & 2.44 \\
$\mathcal G_{\geq8}$ & 2.01 & 2.72 & 3.65
\end{tabular}
\end{ruledtabular}
\end{table}

\begin{figure*}[t]
 \centering
 \includegraphics[width=.98\textwidth]{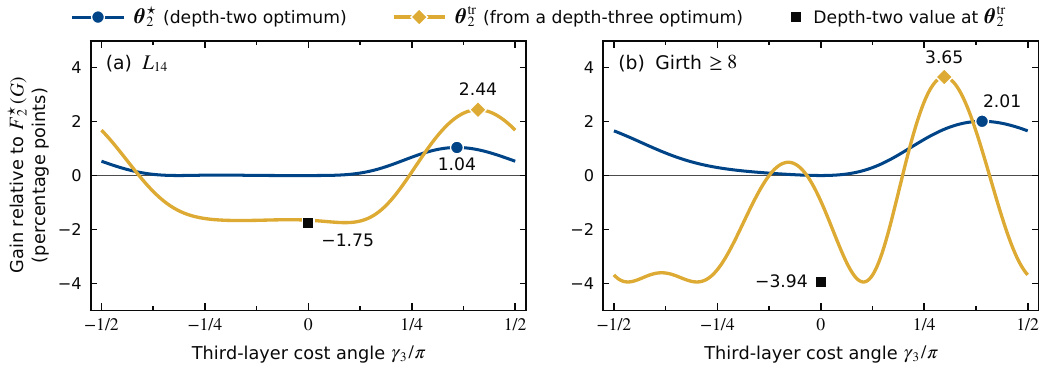}
\caption{\label{fig:response}Third-layer response on (a) $L_{14}$ and (b) $\mathcal G_{\geq8}$. At each $\gamma_3$, the curves show the maximum expected cut fraction over $\beta_3$ minus $F_2^\star(G)$, in percentage points. The dark blue and gold curves correspond to a depth-two maximizer $\bm{\theta}_2^\star$ and the first two layers $\bm{\theta}_2^{\rm tr}$ of a depth-three optimum, with filled circles and diamonds marking their respective peaks. For plotting, these two angle sets are approximated by the reference angles $\bm{\theta}_2^{(0)}$ and $\bm{\theta}_2^{\rm cut}$ in Tables~\ref{tab:angles} and~\ref{tab:reference}. Black squares show the relative depth-two value at $\bm{\theta}_2^{\rm tr}$, equivalent to direct truncation with $\gamma_3=\beta_3=0$. At $\gamma_3=0$, the gold curve still maximizes over $\beta_3$ and in (a) lies about $0.09$ percentage points above the black square.}
\end{figure*}

Let $\bm{\theta}_2^{\rm tr}$ consist of the first four angles of any depth-three maximizer $\bm{\theta}_3^\star$. Restoring the original third layer attains the depth-three optimum, so $H_G(\bm{\theta}_2^{\rm tr})=F_3^\star(G)$. In both examples in Fig.~\ref{fig:response}, every depth-two maximizer satisfies $A_G<\Delta_G$. Hence $\bm{\theta}_2^{\rm tr}$ must be suboptimal at depth two. The circuit with the lower expected cut fraction at depth two thus yields the higher value after optimizing only the third layer.

\subsection{Spin correlations and third-layer response}
\label{sec:response}

The energy change due to an added layer admits an expansion in commutators of the cost and mixer Hamiltonians~\cite{Hadfield}. For MaxCut, transforming $Z_uZ_v$ on each edge in the Heisenberg picture gives a closed expression for the response.

Fix a graph $G$ and angles $\bm{\theta}_2$, and write $f=F_2(G,\bm{\theta}_2)$. Denote the cost and mixer angles of the third layer by $\gamma$ and $\beta$. Let $\langle PQ\rangle_\gamma$ denote the expectation of $P_uQ_v$ in the state $e^{-\ii\gamma C}\ket{\psi_2(\bm{\theta}_2)}$, averaged over all edges $uv\in E$. Define
\begin{align}
 a&=\langle ZZ\rangle_\gamma=1-2f,\notag\\
 h(\gamma)&=\tfrac12\langle ZY+YZ\rangle_\gamma,\notag\\
 d(\gamma)&=\langle YY\rangle_\gamma-a ,
 \label{eq:hd}
\end{align}
where $Y_v$ is the Pauli $Y$ operator on vertex $v$. Because $C$ commutes with $Z_u Z_v$ on every edge, the third-layer cost evolution leaves $a$ unchanged. The mixer rotation by angle $\beta$ maps each $Z_v$ to $Z_v\cos 2\beta+Y_v\sin 2\beta$. Multiplying the transformed operators on each edge and averaging over all edges in the graph gives
\begin{align}
 F_3(G,\bm{\theta}_2,\gamma,\beta)-f
 &=-\tfrac12 h(\gamma)\sin 4\beta \notag\\
 &\quad-\tfrac12 d(\gamma)\sin^2 2\beta .
 \label{eq:spinchange}
\end{align}
Maximizing over $\beta$ at fixed $\gamma$ yields
\begin{align}
 g_{\bm{\theta}_2}(\gamma)&=\max_\beta F_3(G,\bm{\theta}_2,\gamma,\beta)-f\notag\\
 &=\frac{\sqrt{d(\gamma)^2+4h(\gamma)^2}-d(\gamma)}{4}.
 \label{eq:response}
\end{align}
Maximizing over $\gamma$ then gives $H_G(\bm{\theta}_2)-f$. Both curves in Fig.~\ref{fig:response} use the depth-two optimum as their baseline, so the plotted quantity is $100[g_{\bm{\theta}_2}(\gamma)-(F_2^\star(G)-f)]$. In Fig.~\ref{fig:response}(a), the circuit represented by the gold curve starts about $1.746$ percentage points below the depth-two optimum and gains about $4.183$ percentage points in the third layer. After accounting for the initial deficit, its diamond peak reaches about $2.437$ percentage points, compared with the circle peak at $1.04$ on the dark blue curve.

The depth-two expected cut fraction $f$ fixes the edge-averaged longitudinal correlation $a$, while the third-layer response also depends on $h(\gamma)$ and $d(\gamma)$ after the cost evolution. To test whether $f$ determines the maximum response, we construct two circuits on $L_{14}$ with identical expected cut fractions at depth two. Let $\bar{\bm{\theta}}_2$ denote the first two layers of $\bm{\theta}_3^{L_{14}}$ in Table~\ref{tab:angles}. These reference angles give the gold curve in Fig.~\ref{fig:response}(a) and yield $f\simeq0.68837$. At $\gamma=0$, the two successive mixer rotations combine into a single rotation with angle $\beta_2+\beta$. Equation~\eqref{eq:spinchange} gives a nonzero shift of $\beta_2$ that preserves $f$. Denote the shifted vector by $\bar{\bm{\theta}}_2'$. Since $\beta$ can offset the shift, the two circuits have the same maximum response at $\gamma=0$. Once $\gamma$ is also varied, the bounds in Appendix~\ref{app:response} give
\begin{align}
 F_2(L_{14},\bar{\bm{\theta}}_2')&=F_2(L_{14},\bar{\bm{\theta}}_2),\notag\\
 H_{L_{14}}(\bar{\bm{\theta}}_2')&<0.7280,\qquad
 H_{L_{14}}(\bar{\bm{\theta}}_2)>0.7302 .
 \label{eq:twostates}
\end{align}
With the first two layers fixed, only the circuit starting from $\bar{\bm{\theta}}_2$ can reach $0.729$. The common input $f$ lies in the first interval of the piecewise rule $S$ constructed in Sec.~\ref{sec:sharp}. Choosing all six angles by this rule lets both circuits attain $F_3^\star(L_{14})$.

To reconstruct $h(\gamma)$ and $d(\gamma)$, we set $\beta=\pi/8$, for which the right-hand side of Eq.~\eqref{eq:spinchange} is $-h(\gamma)/2-d(\gamma)/4$. On cubic graphs, $h(\gamma)$ contains only odd frequencies $\pm1,\pm3$, and $d(\gamma)$ only even frequencies $0,\pm2,\pm4$. Given $f$, nine exact evaluations of $F_3(G,\bm{\theta}_2,\gamma,\pi/8)$ at cost angles distinct modulo $2\pi$ suffice to separate the odd and even frequencies by interpolation (Appendix~\ref{app:response}).

\subsection{Minimum circuit depth and performance rankings}
\label{sec:target}

The two circuits in Eq.~\eqref{eq:twostates} show that missing a target when optimizing only the third layer need not imply that a fourth layer is required. To determine the minimum depth, we compare the optima at successive depths. Appending a layer with both angles set to zero leaves the expected cut fraction unchanged, so $F_{p+1}^\star(G)\geq F_p^\star(G)$. For $p\geq2$, a target $b$ satisfying $F_{p-1}^\star(G)<b\leq F_p^\star(G)$ requires a minimum depth of $p$~\cite{Bench}. By Theorem~\ref{thm:gain}, for every $G\in\mathcal G$ the minimum depth is three for all targets in $(F_2^\star(G),F_2^\star(G)+\Delta_{23}]$.

Consider the target $0.780$. For any $G\in\mathcal G$ of girth at least 6, every edge has a tree neighborhood at depth two. Section~\ref{sec:model} and Appendices~\ref{app:angles} and~\ref{app:localize} give
\begin{equation}
0.75590<F_2^\star(G)<0.75591.
 \label{eq:tree2}
\end{equation}
With input $f=F_2^\star(G)$, the piecewise rule $S$ gives an expected cut fraction of at least $F_2^\star(G)+\Delta_{23}>0.78027$ at depth three. Thus the minimum depth for $0.780$ is three on every such graph. For every $G\in\mathcal G_{\geq8}$ and every depth-two maximizer $\bm{\theta}_2^\star$, we have $H_G(\bm{\theta}_2^\star)<0.77601$ (Appendix~\ref{app:prefix}). Starting from any such maximizer, reaching $0.780$ at depth three requires changing at least one angle in the first two layers.

For higher targets, even the complete objective functions at depths one and two, together with the vertex count and maximum cut fraction, need not determine the minimum depth. For each integer $k\geq1$, Appendix~\ref{sec:matched} constructs two bipartite graphs $G_6(k)$ and $G_{10}(k)$ in $\mathcal G$, each with $126k$ vertices. Both have $c_{\max}=1$, and their girths are 6 and 10, respectively. Since their edge neighborhoods are trees at depths one and two, for all angles we have
\[
 F_p\bigl(G_6(k),\bm{\theta}_p\bigr)=F_p\bigl(G_{10}(k),\bm{\theta}_p\bigr),\qquad p=1,2 .
\]
At depth three, some edge neighborhoods of $G_6(k)$ contain six-cycles, whereas those of $G_{10}(k)$ remain trees through depth four. Appendices~\ref{app:opt} and~\ref{sec:depthrank} give
\begin{align*}
F_3^\star\bigl(G_6(k)\bigr)&>0.8057,\\
F_3^\star\bigl(G_{10}(k)\bigr)&=\tau<0.80,\\
 F_4^\star\bigl(G_{10}(k)\bigr)&>0.8168 .
\end{align*}
Write $F_2^\star$ for the common depth-two optimum. For $F_2^\star<b\leq\tau$, both graphs require a minimum of three layers. For $\tau<b\leq0.8057$, the minimum depth remains three on $G_6(k)$ but rises to four on $G_{10}(k)$.

Optimizing only the third layer reverses the ranking obtained by optimizing all six angles. For any common depth-two maximizer $\bm{\theta}_2^\star$, Appendix~\ref{sec:depthrank} gives
\[
H_{G_6(k)}(\bm{\theta}_2^\star)<0.77180<0.77600<H_{G_{10}(k)}(\bm{\theta}_2^\star).
\]
With the common depth-two optimum as input, both the one-bit rule and the piecewise rule $S$ also give a higher expected cut fraction on $G_{10}(k)$ (Appendix~\ref{sec:depthrank}). Thus the piecewise rule achieves the sharp worst-case gain on $\mathcal G$ yet reverses the ranking obtained by optimizing each graph separately.

Since both graphs are bipartite, Theorem~\ref{thm:tree} guarantees an expected cut fraction of at least $\tau$ for any tree maximizer on either graph. As $\tau>F_2^\star+\Delta_{23}$, the joint selection strategy in Theorem~\ref{thm:compat} uses the same tree maximizer on both graphs. The expected cut fraction exceeds $0.8057$ on $G_6(k)$ and equals the depth-three optimum $\tau$ on $G_{10}(k)$ (Appendix~\ref{sec:depthrank}). This restores the ranking obtained under full optimization.

Together with the bounds above, the same exact evaluation determines the minimum depth for any graph in these two families and any target $F_2^\star<b\leq0.8057$. Three layers are necessary and sufficient if the expected cut fraction reaches $b$ at these angles. Otherwise four layers are required. For example, a target of $0.80$ requires three layers on $G_6(k)$ and four on $G_{10}(k)$.
\section{Retuning after removal of the final layer}
\label{sec:retune}

\subsection{Loss from truncation and optimal choices of angles to retune}
\label{sec:bestpositions}

Lowering the target to $0.750$ makes two layers sufficient on both $G_6(k)$ and $G_{10}(k)$. The joint strategy attains the depth-three optimum $\tau$ on $G_{10}(k)$, yet removing the final layer leaves an expected cut fraction of only about $0.71646$ on each graph (Sec.~\ref{sec:target} and Appendix~\ref{app:loss}).

For any $G\in\mathcal G$, removing the final layer of a depth-three maximizer while retaining its first four angles $\bm{\theta}_2^{\rm tr}$ incurs a loss $D_G=F_3^\star(G)-F_2(G,\bm{\theta}_2^{\rm tr})$. Even after reoptimizing all four angles, the gap $\Delta_G$ between the two optima remains. The recoverable loss is therefore
\begin{equation}
 D_G-\Delta_G=F_2^\star(G)-F_2(G,\bm{\theta}_2^{\rm tr}).
 \label{eq:recover}
\end{equation}
In Fig.~\ref{fig:response}, the vertical separation between the diamond peak and the black square gives the total loss. The distance from the black square to the zero line gives the recoverable part. These losses are about $4.183$ and $1.746$ percentage points, respectively, on $L_{14}$ and $7.594$ and $3.945$ percentage points on $\mathcal G_{\geq8}$ (Appendix~\ref{app:loss}).

Let $\mathcal I=\{\gamma_1,\beta_1,\gamma_2,\beta_2\}$ index the four positions, with $(\bm{\theta}_2)_i$ denoting the angle at position $i$. For given angles $\bm{\theta}_2$, we maximize the expected cut fraction over the angles in a prescribed set $S\subseteq\mathcal I$ and then over all choices of $k\in\{0,1,2,3,4\}$ positions,
\begin{align}
 R_G(S\mid\bm{\theta}_2)&=\max_{\bm{\theta}_2':\,(\bm{\theta}_2')_i=(\bm{\theta}_2)_i,\;i\notin S}
 F_2(G,\bm{\theta}_2'),\notag\\
 R_{G,k}(\bm{\theta}_2)&=\max_{\substack{S\subseteq\mathcal I\\|S|=k}}R_G(S\mid\bm{\theta}_2).
 \label{eq:recoverk}
\end{align}
Allowing more angles to vary enlarges the feasible set. Thus $R_{G,k}(\bm{\theta}_2)$ is nondecreasing in $k$, with $R_{G,0}(\bm{\theta}_2)=F_2(G,\bm{\theta}_2)$ and $R_{G,4}(\bm{\theta}_2)=F_2^\star(G)$. The minimum number of angle changes needed to reach a target $b\leq F_2^\star(G)$ is
\begin{equation}
 N_G(\bm{\theta}_2,b)=\min\{k:R_{G,k}(\bm{\theta}_2)\geq b\}.
 \label{eq:needed}
\end{equation}

\begin{proposition}[Optimal retuning positions]\label{prop:retune}
Let $G=L_{14}$ or $G\in\mathcal G_{\geq8}$. For each $S\subseteq\mathcal I$, the constrained maximum $R_G(S\mid\bm{\theta}_2^{\rm tr})$ is independent of the choice of depth-three maximizer. Writing $R_G(S)=R_G(S\mid\bm{\theta}_2^{\rm tr})$ and $R_{G,k}=R_{G,k}(\bm{\theta}_2^{\rm tr})$, we have
\[
 R_{G,0}<R_{G,1}<R_{G,2}<R_{G,3}<R_{G,4}.
\]
For each $k\in\{1,2,3\}$, a unique set $S_k$ maximizes $R_G(S)$ among all sets of size $k$. These sets satisfy $S_1\subsetneq S_2\subsetneq S_3$. Each $S_k$ consists of the first $k$ positions in the corresponding row below,
\begin{align}
 L_{14}&:\quad \beta_1,\ \beta_2,\ \gamma_1,\ \gamma_2,\notag\\
 \mathcal G_{\geq8}&:\quad \beta_2,\ \beta_1,\ \gamma_2,\ \gamma_1 .
 \label{eq:order}
\end{align}
\end{proposition}

Appendix~\ref{app:retune} proves Proposition~\ref{prop:retune}.

\begin{table}[htbp]
\caption{\label{tab:repair}Maximum expected cut fraction $100R_{G,k}$ in percent when $k$ angles may be retuned after truncating an optimal depth-three circuit. Each entry is accurate to within $0.005$ percentage points.}
\begin{ruledtabular}
\setlength{\tabcolsep}{3pt}
\begin{tabular}{lccccc}
Graph & $k=0$ & $1$ & $2$ & $3$ & $4$\\
\hline
$L_{14}$ & 68.84 & 69.41 & 69.82 & 70.28 & 70.58\\
Girth $\geq8$ & 71.65 & 74.64 & 75.15 & 75.39 & 75.59
\end{tabular}
\end{ruledtabular}
\end{table}

At $\gamma_3=0$, optimizing $\beta_3$ is equivalent to retuning $\beta_2$ (Sec.~\ref{sec:response}). By Eq.~\eqref{eq:order}, the vertical gap between the gold curve and the black square at this point in Fig.~\ref{fig:response}(b) approximately gives the largest gain from changing one angle on $\mathcal G_{\geq8}$, about $3.0$ percentage points (Table~\ref{tab:repair}).

On both $L_{14}$ and $\mathcal G_{\geq8}$, jointly retuning the two mixer angles strictly outperforms retuning both angles of either layer, recovering about $56\%$ and $89\%$ of the recoverable loss $D_G-\Delta_G$, respectively.

Table~\ref{tab:repair} shows that after the final layer of an optimal depth-three circuit is removed, the minimum number of angle changes is three to reach $0.700$ on $L_{14}$ and two to reach $0.750$ on $\mathcal G_{\geq8}$. Both targets exceed the depth-one upper bound $\tfrac12+1/(3\sqrt3)<0.693$ on cubic graphs~\cite{Wang} (Appendix~\ref{app:retune}), so two is the minimum depth for both. Under the retuning choices in Appendix~\ref{app:retune}, both targets remain reachable with the same minimum numbers of changes whenever each retained and replacement angle stays within $0.01$ rad of its reference value (Appendix~\ref{app:stability}).

The joint strategy in Sec.~\ref{sec:target} yields the same retained angles on $G_6(k)$ and $G_{10}(k)$. Since the two graphs share the same depth-two objective everywhere and $G_{10}(k)\in\mathcal G_{\geq8}$, reaching $0.750$ on either graph requires at least two angle changes, and retuning the two mixer angles suffices.

\subsection{Retuning requirements at fixed cut fractions}
\label{sec:equal}

Let $r$ and $s$ denote the expected cut fractions before and after truncation.

\begin{proposition}[Equal cut fractions]\label{prop:equal}
For any $G\in\mathcal G_{\geq8}$ and any pair $(r,s)$ satisfying
\begin{equation}
 0.710\leq s\leq0.7165,\qquad s\leq r\leq0.7898 ,
 \label{eq:commonrange}
\end{equation}
there are four circuits $\bm{\theta}_3^{(k)}=(\bm{\theta}_2^{(k)},\gamma_3,\beta_3^{(k)})$ with a common third-layer cost angle $\gamma_3$ such that
\begin{align}
 F_3\bigl(G,\bm{\theta}_3^{(k)}\bigr)&=r,\qquad F_2\bigl(G,\bm{\theta}_2^{(k)}\bigr)=s,\notag\\
 N_G\bigl(\bm{\theta}_2^{(k)},0.750\bigr)&=k,\qquad k=1,2,3,4 .
 \label{eq:common}
\end{align}
In all four circuits, reaching $0.750$ requires changing the second mixer angle $\beta_2$.
\end{proposition}

\noindent\emph{Proof.}
Take the four triples $(\gamma_1,\beta_1,\gamma_2)$ and the common third-layer cost angle $\gamma_3$ from Appendix~\ref{app:equalproof}. For each triple, $F_2$ exceeds $0.7165$ at one end of a common interval $J$ for $\beta_2$ and falls below $0.710$ at the other, so continuity yields a choice of $\beta_2\in J$ with $F_2=s$. Setting $\beta_3=0$ gives $F_3=s$, whereas another fixed $\beta_3$ gives $F_3>0.7898$ for all four circuits. By continuity, adjusting $\beta_3$ separately for each circuit yields $F_3=r$.

\begin{table}[tbp]
\caption{\label{tab:same}Retuning bounds for the four circuits in Proposition~\ref{prop:equal}, valid for all $(r,s)$ in Eq.~\eqref{eq:commonrange}. Row $k$ gives an upper bound on the optimum with $k-1$ changes and a lower bound achieved with $k$ changes using the replacements in Appendix~\ref{app:equalproof}. Both columns are in percent.}
\begin{ruledtabular}
\begin{tabular}{ccc}
Minimum changes & Upper bound with & Feasible lower bound\\
$k$ & $k-1$ changes & with $k$ changes\\
\hline
1 & $\leq71.65$ & $>75.020$\\
2 & $<74.65$  & $>75.14$\\
3 & $<74.98$  & $>75.25$\\
4 & $<74.997$ & $>75.58$
\end{tabular}
\end{ruledtabular}
\end{table}

For every $\beta_2\in J$, keeping $\beta_2$ fixed caps $F_2$ below $0.732$ even when all three other angles are optimized, so reaching $0.750$ requires changing $\beta_2$. Because optimizing $\beta_2$ alone raises all four circuits above $0.732$, every optimal nonempty set of adjustable angles includes $\beta_2$, and hence for $j\geq1$ the constrained optimum $R_{G,j}\bigl(\bm{\theta}_2^{(k)}\bigr)$ is independent of the initial value of $\beta_2$ in $J$ (Appendix~\ref{app:equalproof}). Row $k$ of Table~\ref{tab:same} then gives
\begin{equation}
 R_{G,k-1}\bigl(\bm{\theta}_2^{(k)}\bigr)<0.74997<0.75020<R_{G,k}\bigl(\bm{\theta}_2^{(k)}\bigr),
 \label{eq:stepgap}
\end{equation}
for $k=1,2,3,4$, with $R_{G,0}\bigl(\bm{\theta}_2^{(1)}\bigr)=s$. Since $R_{G,j}(\bm{\theta}_2)$ is nondecreasing in $j$, we obtain $N_G\bigl(\bm{\theta}_2^{(k)},b\bigr)=k$ for every $b\in[0.74997,0.75020]$. \qedherep

On $\mathcal G_{\geq8}$, when $r=0.7898$ and $s=R_{G,0}$, Appendix~\ref{app:loss} and Proposition~\ref{prop:equal} show that the minimum number of angle changes needed to reach $0.750$ can take any value from 1 to 4. When $r>0.79235$, the value of $r$ alone fixes the minimum at two, and retuning the two mixer angles suffices (Appendix~\ref{app:stability}).

More generally, let $G=L_{14}$ or $G\in\mathcal G_{\geq8}$, and for a depth-three circuit $\bm{\theta}_3=(\bm{\theta}_2,\gamma_3,\beta_3)$ let $\epsilon=F_3^\star(G)-r$ denote the depth-three deficit. For $j\in\{1,2,3,4\}$, if a fixed target $b$ satisfies $R_{G,j-1}<b<R_{G,j}$, then $N_G(\bm{\theta}_2,b)=j$ whenever $\epsilon$ is sufficiently small (Appendix~\ref{app:stability}).

For $k\in\{1,2,3\}$, this stability breaks down at the critical target $b=R_{G,k}$. Near a depth-three maximum, the deficit $\epsilon$ varies quadratically with angular displacements, whereas the optimum with $k$ retuned angles can vary to first order. For every sufficiently small fixed $\epsilon>0$, even with $s=R_{G,0}$ held fixed, these optima fill a closed interval straddling $b$ with width of order $\sqrt{\epsilon}$ (Appendix~\ref{app:spread}). By Proposition~\ref{prop:retune} and continuity, two circuits sharing the same $r$ and $s$ can require $k$ and $k+1$ changes, respectively, to reach this critical target.
\section{Discussion and conclusion}
\label{sec:discussion}

The approximation ratio of depth-three QAOA is measured relative to the classical maximum cut, whereas cross-depth gain compares expected cut fractions at different depths on the same graph. On unweighted simple cubic graphs, sharing any optimal angle set on the cubic tree achieves the same worst-case approximation ratio $\tau\simeq0.7924$ as per-graph optimization, and both attain this lower bound if and only if the graph is bipartite with girth at least 8. When both depth-two and depth-three circuits are optimized separately, the minimum gain $\Delta_{23}$ across $\mathcal G$ is about $2.44$ percentage points and is attained uniquely on the short-cycle graph $L_{14}$. On that graph, a depth-three circuit using optimal tree angles yields an expected cut fraction even lower than the depth-two optimum.

Across $\mathcal G$, no single set of depth-three angles guarantees a gain of $\Delta_{23}$. Using only the expected cut fraction $f$ of any depth-two circuit, the piecewise rule reselects all six angles to achieve the same worst-case gain guarantee as per-graph optimization. Both performance guarantees can be satisfied simultaneously on every graph. Yet when $f=F_2^\star(L_{14})$, the 14-vertex graphs $L_{14}$ and $H_{14}$ admit no shared angle distribution meeting both guarantees. Consequently, selecting angles solely from the vertex count and $f$ cannot guarantee both bounds across $\mathcal G$, even if randomization is allowed. One additional exact evaluation of the depth-three expected cut fraction at a tree maximizer suffices to secure both guarantees without requiring knowledge of the maximum cut. For $G_6(k)$ and $G_{10}(k)$, the depth-one and depth-two objective functions agree everywhere, yet reaching $0.80$ requires a minimum depth of three and four, respectively. Together with the known optimal-value bounds, the same depth-three evaluation also determines the minimum depth on both graphs.

While the depth-two expected cut fraction suffices to guide full angle reselection at depth three, it does not determine the third-layer response when the first two layers are retained. This is because $f$ fixes only the edge-averaged longitudinal $ZZ$ correlation, whereas the third-layer response also depends on the $ZY$, $YZ$, and $YY$ correlations after the third-layer cost evolution. On both $L_{14}$ and $\mathcal G_{\geq8}$, the first two layers of any depth-three maximizer fall short of the depth-two optimum. When deepening the circuit, freezing optimal depth-two angles and optimizing only the third layer yields gains below $\Delta_{23}$, and the worst-case gain of this strategy across $\mathcal G$ falls strictly below the guarantee of reselecting all six angles with the one-bit rule. Conversely, after removing the final layer from an optimal depth-three circuit, jointly retuning the two mixer angles strictly outperforms retuning both angles of either layer, recovering about $56\%$ and $89\%$ of the recoverable loss, respectively. On a fixed graph of girth at least 8, four circuits can share the same expected cut fraction $r$ before truncation and the same expected cut fraction $s$ after truncation, yet require minimum numbers of one, two, three, and four angle changes, respectively, to reach $0.750$. As the depth-three circuit approaches the optimum, the minimum number of changes stabilizes for noncritical targets, whereas an ambiguity of one angle change persists at critical targets.

Reducing the number of adjustable parameters does not necessarily lower measurement overhead, as the actual cost also depends on the number of circuit evaluations and the required estimation precision~\cite{Hao}. Given $f$, the one-bit and piecewise rules reselect all six angles without prior depth-three evaluations. By contrast, holding the first two layers fixed and optimizing only the third layer still requires evaluating the depth-three circuit. For instance, setting $\beta_3=\pi/8$ and evaluating exact depth-three expectations at nine cost angles distinct modulo $2\pi$ suffices to reconstruct the third-layer response by interpolation. When $f$ is estimated from finite sampling, the one-bit rule continues to guarantee a gain of at least two percentage points whenever the estimation error does not exceed $0.0002$. Conditional on the confidence interval covering the true value and selecting the input as in Sec.~\ref{sec:error}, the gain bound of the rational piecewise rule decreases by at most one interval width. If the depth-three expectation at a tree maximizer is known exactly, the gain bound of the joint strategy likewise decreases by at most one interval width while its approximation ratio guarantee remains unchanged.

Taken together, our results offer a new perspective on the role of shallow variational circuits in parameter selection across depths. When deepening a circuit, the value of a shallow circuit lies not only in providing reusable parameters, but even more in the instance information carried by its observational outcomes. Even when retaining optimal shallow angles constrains the performance reachable at greater depth, reselecting all angles solely from the shallow expected cut fraction still attains the same worst-case gain guarantee as per-graph optimization. Assessing the benefit of deeper circuits therefore requires considering both the performance ceiling under full optimization and the guidance that shallow observations provide for choosing deeper parameters. Methodologically, our proofs also show that global performance guarantees for shallow QAOA are not simple sums of independent single-edge properties. Although short cycles break single-edge lower bounds, odd-cycle constraints on the maximum cut size, contribution redistribution across overlapping edge neighborhoods, and the shared-angle constraint act together to compensate local deficits in the global average. Yet the number of rooted neighborhood types jumps from roughly a hundred at depth two to nearly a million at depth three, and extending this framework to greater depths without exhaustively verifying every local configuration remains an open question. In light of the depth-two counterexample on nine-regular graphs~\cite{Binkowski}, both the limits of this local compensation mechanism at higher degrees and greater depths and whether optimizing only the third layer from optimal depth-two angles guarantees a uniform positive gain across $\mathcal G$ likewise remain open for further study.

\emph{Note added.} During the completion of this manuscript, Qian and Yu independently proved, by assigning weights to short cycles and incident edges, that there exists an optimal angle vector on the cubic tree for which depth-three QAOA satisfies the approximation ratio lower bound $\tau$ on every cubic graph~\cite{QianYu}. Our proof employs a different construction combining line-graph Laplacian transfers with local constraints on uncut edges from weighted non-backtracking walks, establishing this bound for every optimal angle vector on the cubic tree and giving the necessary and sufficient condition for equality.

\section*{Data availability}

The data that support the findings of this article are available from the authors upon reasonable request.
\appendix
\section{Reference angles, rooted neighborhoods, and edge cut probabilities}
\label{app:local}

Tables~\ref{tab:angles} and~\ref{tab:reference} specify exact rational tangent coordinates
\begin{equation}
 x_j=\tan(\gamma_j/2),\qquad y_j=\tan\beta_j ,
 \label{eq:chart}
\end{equation}
with corresponding angles $\gamma_j=2\arctan x_j$ and $\beta_j=\arctan y_j$.

\begin{table*}[!t]
\caption{\label{tab:angles}Preset angles for depth-three circuits. The piecewise rule $S_{\rm rat}$ selects the angles corresponding to the smallest upper endpoint $h\geq f$ among the 18 intervals, and satisfies $A(S_{\rm rat})>\Delta_{23}-10^{-14}$. Replacing the reference angles $\bm{\theta}_3^{L_{14}}$ at $h=0.709$ by the depth-three maximizer of $L_{14}$ located in Appendix~\ref{app:L} yields the rule $S$ of Theorem~\ref{thm:gain}. The one-bit rule of Theorem~\ref{thm:bit} selects $\bm{\theta}_3^{\rm low}$ when $f<0.7607$ and $\bm{\theta}_3^{\rm high}$ otherwise. For these two angle vectors, $h$ gives the upper and lower thresholds on $f$, respectively, over which a gain of at least $0.020$ is guaranteed.}
\centering
\small
\setlength{\tabcolsep}{2.7pt}
\renewcommand{\arraystretch}{1.00}
\begin{tabular*}{\linewidth}{@{\extracolsep{\fill}}cD{.}{.}{1,5}*{6}{D{.}{.}{1,9}}@{}}
\toprule
Row & \multicolumn{1}{c}{$h$} & \multicolumn{1}{c}{$x_1$} & \multicolumn{1}{c}{$x_2$} & \multicolumn{1}{c}{$x_3$} & \multicolumn{1}{c}{$y_1$} & \multicolumn{1}{c}{$y_2$} & \multicolumn{1}{c@{}}{$y_3$}\\
\midrule
1 & 0.709 & 0.203023484 & 0.517843131 & 0.750973245 & 0.597013359 & 0.290425328 & 0.175510202 \\
2 & 0.716 & 0.2021493 & 0.5196806 & 0.7152295 & 0.5943643 & 0.3029687 & 0.1782741 \\
3 & 0.722 & 0.2083471 & 0.5346887 & 0.6984306 & 0.6028762 & 0.3227544 & 0.1827693 \\
4 & 0.726 & 0.2151548 & 0.5329978 & 0.7130774 & 0.5831744 & 0.3155174 & 0.1730372 \\
5 & 0.734 & 0.215647 & 0.5177315 & 0.7837914 & 0.5730481 & 0.3054445 & 0.1561889 \\
6 & 0.74 & 0.2156659 & 0.5432372 & 0.8165966 & 0.5985803 & 0.2960997 & 0.171649 \\
7 & 0.749 & 0.2312 & 0.5656647 & 0.8884963 & 0.6024358 & 0.2759703 & 0.1734322 \\
8 & 0.752 & 0.2342668 & 0.5710443 & 0.8996037 & 0.6087138 & 0.2705696 & 0.1769848 \\
9 & 0.7543 & 0.2323623 & 0.5651796 & 0.8837537 & 0.6021381 & 0.2781668 & 0.1766452 \\
10 & 0.756 & 0.2334825 & 0.565808 & 0.8976866 & 0.6081397 & 0.2756077 & 0.1769389 \\
11 & 0.7572 & 0.2311347 & 0.5651655 & 0.9128734 & 0.6106001 & 0.2711855 & 0.182248 \\
12 & 0.758 & 0.2307914 & 0.5626582 & 0.9249566 & 0.6151362 & 0.2725997 & 0.1810575 \\
13 & 0.75865 & 0.2303363 & 0.5664402 & 0.9305193 & 0.6191239 & 0.270595 & 0.1853614 \\
14 & 0.759 & 0.2303356 & 0.5658848 & 0.9338638 & 0.6201432 & 0.2703323 & 0.1855514 \\
15 & 0.7625 & 0.1927504 & 0.3967952 & 0.5056479 & 0.6457217 & 0.4379311 & 0.1888258 \\
16 & 0.766 & 0.1944034 & 0.3959015 & 0.5033705 & 0.64538 & 0.4425789 & 0.1880497 \\
17 & 0.88 & 0.184 & 0.36677 & 0.47183 & 0.67252 & 0.49259 & 0.21966 \\
18 & 1 & 0.215371739 & 0.358262658 & 0.436102608 & 0.66251769 & 0.675171528 & 0.320467725\\
\midrule
$\bm{\theta}_3^{\rm low}$ &0.76090&0.22595&0.54635&0.86163&0.59848&0.28513&0.16773\\
$\bm{\theta}_3^{\rm high}$&0.76045&0.18400&0.36677&0.47183&0.67252&0.49259&0.21966\\
\bottomrule
\end{tabular*}
\end{table*}

\begin{table*}[!t]
\caption{\label{tab:reference}Reference angles and bounds on expected cut fractions. With the preceding depth-two reference angles $\bm{\theta}_2^{(0)}$ held fixed, each final pair gives a lower bound on $H_G(\bm{\theta}_2^{(0)})$. Removing the third layer from $\bm{\theta}_3^{L_{14}}$ in Table~\ref{tab:angles} on $L_{14}$ or from $\bm{\theta}_3^{(0)}$ on the tree gives $\bm{\theta}_2^{\rm cut}$. Each expected cut fraction lies in $(l,l+10^{-8}]$, where $l$ is the listed value. For the columns $F_2^\star(G)$ and $F_3^\star(G)$, this interval also contains the expected cut fraction at the corresponding reference angles.}
\centering
\small
\setlength{\tabcolsep}{3.5pt}
\renewcommand{\arraystretch}{1.00}
\begin{tabular*}{\linewidth}{@{\extracolsep{\fill}}lcll@{}}
\toprule
Graph and parameters & $d$ & $10^d x$ & $10^d y$ \\
\midrule
$L_{14},\ \bm{\theta}_2^{(0)}$ & 8 & 28604623, 64659134 & 39211539, 21718343\\
$L_{14}$, final pair & 9 & 632720879 & 83363721\\
$T$ & 7 & 3003194, 6302003 & 4335034, 2456272\\
$J$ & 7 & 2519400, 4300064 & 6849900, 4025518\\
Tree, $\bm{\theta}_2^{(0)}$ & 9 & 248873090, 481723245 & 619873275, 301007380\\
Tree, final pair & 9 & 702186242 & 132111301\\
Tree, $\bm{\theta}_3^{(0)}$ & 9 & 214115475, 421851979, 506068104 & 697357376, 494910459, 240132393\\
Tree, $p=4$ & 6 & 207270, 411388, 538560, 652961 & 683491, 463887, 305788, 160390\\
$K_4$, $z_0$ & 5 & 23464, 85650 & 28332, 16397\\
\bottomrule
\end{tabular*}\par\smallskip
\begin{tabular*}{\linewidth}{@{\extracolsep{\fill}}lcccc@{}}
\toprule
$G$ & $F_2^\star(G)$ & $F_3^\star(G)$ & $H_G(\bm{\theta}_2^{(0)})$ & $F_2(G,\bm{\theta}_2^{\rm cut})$\\
\midrule
$L_{14}$ & 0.70582944 & 0.73020030 & 0.71622529 & 0.68836603\\
Tree & 0.75590645 & 0.79239842 & 0.77600723 & 0.71645672\\
\bottomrule
\end{tabular*}
\end{table*}

\subsection{Generating the rooted types}
\label{app:types}

Partition the vertices by distance from the edge $e=uv$. Let $A$ contain $u$, $v$, and their neighbors, and let $B$ be the set of second-shell vertices. If the endpoints have $c$ common neighbors, then
\begin{equation}
 a=|A|=6-c,\qquad k=|B|\leq8.
\end{equation}
By Eq.~\eqref{eq:cone}, the depth-two neighborhood consists of all edges incident on $A$. For each $c\in\{0,1,2\}$, first add simple edges between first-shell vertices without exceeding degree three, and then connect first-shell vertices to vertices in $B$ so that every first-shell vertex attains degree three. Each vertex in $B$ joins one to three distinct first-shell vertices, and distinct vertices in $B$ may share the same neighbor set. Classifying these graphs up to isomorphisms that fix the edge $e$ while allowing $u$ and $v$ to be exchanged gives 123 depth-two neighborhood types.

Let $d'_b\leq2$ denote the remaining degree of a vertex $b\in B$. The remaining edges incident on $b$ fall into two classes. Edges joining pairs of vertices in $B$ form a simple graph $H$ on $B$. Edges to the third shell are specified by a multiset $\mathcal S$ of nonempty subsets of $B$ of size at most three, where each $S\in\mathcal S$ represents a new vertex joined to every member of $S$. The degree constraints are
\begin{equation}
 \deg_H b+\sum_{S\in\mathcal S}\ind\{b\in S\}=d'_b
 \qquad (b\in B).
 \label{eq:degconstraint}
\end{equation}
Every $N_3(e)$ arises in this way. The automorphisms of the depth-two type induce a group $\Gamma$ on $B$. Taking one $H$ per orbit under $\Gamma$ and one multiset $\mathcal S$ per orbit under the stabilizer of $H$ yields $930\,449$ rooted types.

For each of the 123 depth-two types, we can also count these orbits directly. An extension fixed by $\sigma\in\Gamma$ has an edge set of $H$ composed of whole $\sigma$-orbits and assigns equal multiplicities to subsets of $\mathcal S$ in the same orbit. Counting the solutions to these invariance conditions and Eq.~\eqref{eq:degconstraint} for each $\sigma\in\Gamma$ and averaging over $\Gamma$ reproduces every orbit count by Burnside's lemma.

\subsection{Computing the edge probabilities}
\label{app:contraction}

For all depth-three extensions $(H,\mathcal S)$ of a fixed depth-two neighborhood, the sum over spins in $A$ needs to be computed only once. Let $x,x'\in\{0,1\}^k$ be configurations on $B$ before the first mixer and $y,y'\in\{0,1\}^a$ configurations on $A$ after it. Write $C_A$ for the cost over edges inside $A$, $C_{AB}(x)$ for the cost over edges between $A$ and $B$ with $B$ fixed to $x$, and $C_0$ for the cost over edges incident on either endpoint of $e$. Put $M_{j,A}=\exp\bigl(-\ii\beta_j\sum_{v\in A}X_v\bigr)$, and define
\begin{align}
 D[y,x]&=\bra{y} M_{1,A}
 e^{-\ii\gamma_1[C_A+C_{AB}(x)]}\ket{+}^{\otimes a},
 \notag\\
 U&=M_{3,A}e^{-\ii\gamma_3 C_0}M_{2,A}e^{-\ii\gamma_2 C_A},\notag\\
 K&=U^\dagger Z_uZ_v U .
\end{align}
For $b\in B$, set $d_b(y',y)=\sum_{i\sim b,\,i\in A}(y'_i-y_i)$ and define
\begin{equation}
 R(d)=e^{\ii\beta_1 X}e^{\ii\gamma_2 dZ}e^{-\ii\beta_1 X}.
\end{equation}
In the second cost layer, the difference between the cost operators of edge $ib$ in configurations $y'$ and $y$ is $(y'_i-y_i)Z_b$. Summing over neighbors $i\in A$ of $b$ and conjugating the resulting phase operator by the first mixer on $b$ gives $R(d_b)$. The matrix element independent of $H$ and $\mathcal S$ is therefore
\begin{align}
 Q[x',x]
 &=\sum_{y',y}\overline{D[y',x']}K[y',y] D[y,x]\notag\\
 &\hspace{1em}\times\prod_{b\in B}R(d_b(y',y))[x'_b,x_b].
 \label{eq:Q}
\end{align}
It is a matrix element of a norm-one observable between normalized conditional states, so $|Q[x',x]|\leq1$.

In evaluating $\langle Z_u Z_v\rangle$, the added edges enter only through the first cost layer. Tracing over each third-shell spin produces a cosine factor, while the edges of $H$ contribute phase factors. With $C_H(x)$ denoting the number of cut edges of $H$ in configuration $x$, we obtain
\begin{align}
 \langle Z_u Z_v\rangle
 &=2^{-k}\sum_{x',x} Q[x',x]
 e^{\ii\gamma_1[C_H(x')-C_H(x)]}\notag\\
 &\quad\times\prod_{S\in\mathcal S}
 \cos\!\left(\gamma_1\sum_{b\in S}(x'_b-x_b)\right).
 \label{eq:outer}
\end{align}
The cosine product depends only on how many times $\left|\sum_{b\in S}(x'_b-x_b)\right|$ equals 1, 2, or 3. In evaluating Eq.~\eqref{eq:defect}, once a binary assignment on $A\cup B$ is fixed, each third-shell vertex can be optimized independently, leaving at most 14 vertices to enumerate.

\subsection{Rounding in the local calculation}

Set $S_0=2^{50}$. At the rational coordinates in Eq.~\eqref{eq:chart}, $e^{\ii\gamma_j}$ and $e^{2\ii\beta_j}$ have rational real and imaginary parts. We evaluate the phases, $K$, $R$, and the cosine products using integer numerators and common denominators, then truncate each real and imaginary part to the grid of spacing $1/S_0$. A common square-root factor remains in $D$ from the mixer and initial state, which is evaluated to the same precision with integer square roots.

Each summand in Eq.~\eqref{eq:Q} contains at most 11 factors of modulus at most one. Taking $\epsilon=\sqrt{2}/S_0$, the combined input and complex multiplication error is at most $22\epsilon(1+\epsilon)^{22}<33/S_0$. Adding the $4^a$ summands in integer arithmetic, multiplying by the remaining two factors in Eq.~\eqref{eq:outer}, summing over $4^k$ terms, and dividing by $2^k$ yields the correlator error bound
\begin{equation}
 R_0=60\cdot4^a 2^k+4
\end{equation}
in grid units. If the computed value of $\langle Z_u Z_v\rangle$ is $z/S_0$, then $b_e=(S_0-z-R_0)/(2S_0)$ is a lower bound on the cut probability. Evaluating all $930\,447$ ordinary neighborhood types at the tree reference angles $\bm{\theta}_3^{(0)}$ in Table~\ref{tab:reference} together with the transfer term in Eq.~\eqref{eq:transfer} confirms $b_e+d_e/200-P_e>0.79377$, establishing Eq.~\eqref{eq:fixedlocal}.

\subsection{An angular perturbation bound}
\label{app:lip}

Rescale the mixer angles by four and write
\begin{equation}
 \phi=(\gamma_1,4\beta_1,\gamma_2,4\beta_2,\gamma_3,4\beta_3).
 \label{eq:phi}
\end{equation}
For a parameter $\phi_j$ with generator $H$, let $\Pi$ be the edge projector propagated back to the gate for $\phi_j$. The commutator bound gives
\begin{equation}
 |\partial_{\phi_j}\langle\Pi\rangle|
 \leq 2\sqrt{\operatorname{Var}H\operatorname{Var}\Pi}
 \leq\sqrt{\operatorname{Var}H}.
\end{equation}
In the first cost layer at most 29 edges contribute. Their cut indicators in the initial state are pairwise uncorrelated, even for edges sharing an endpoint, so the standard deviation is at most $\sqrt{29}/2$. The second and third cost layers involve at most 13 and 5 edges, yielding bounds $13/2$ and $5/2$ from their spectral ranges. The three mixers act on at most 14, 6, and 2 relevant vertices, with generators $\sum_v X_v/4$ in the coordinates of Eq.~\eqref{eq:phi}. Componentwise,
\begin{equation}
 |\nabla_\phi q_j|\leq
 \lambda=(2.7,3.5,6.5,1.5,2.5,0.5).
 \label{eq:lip}
\end{equation}
Since $\sum_i\lambda_i=17.2$, integrating along the segment from $\phi$ to $\phi'$ shows that the cut probability of any edge changes by at most $17.2\|\phi'-\phi\|_\infty$.
\section{Polynomial bounds over continuous angle domains}
\label{app:angles}

\subsection{Symmetries and Fourier coefficients}
\label{app:symm}

On a cubic graph, increasing a cost angle by $\pi$ inserts the operator $\prod_{uv\in E}Z_uZ_v=\prod_vZ_v$. Commuting this operator to the end of the circuit negates the mixer angle of that layer and all subsequent layers. Increasing a mixer angle by $\pi/2$ performs a global bit flip up to an overall phase, and negating all angles complex-conjugates the state. All of these transformations preserve every edge cut probability~\cite{Zhou,Lotshaw}, so we may restrict to $\gamma_j\in[-\pi/2,\pi/2]$ with $\gamma_1\geq0$ and take each $4\beta_j$ modulo $2\pi$. Because tree neighborhoods occur on cubic graphs of large girth, the same symmetries apply to the cubic tree.

Let $\langle\cdot\rangle_-$ denote expectations immediately before the final mixer rotation, and define
\begin{equation}
 K_e=\begin{pmatrix}
 \langle Z_uZ_v\rangle_- &
 \langle Z_uY_v+Y_uZ_v\rangle_-/2\\
 \langle Z_uY_v+Y_uZ_v\rangle_-/2 &
 \langle Y_uY_v\rangle_-
 \end{pmatrix}.
 \label{eq:Kmatrix}
\end{equation}
With $v_\beta=(\cos2\beta_p,\sin2\beta_p)^{\mathsf T}$, the cut probability of edge $e$ is $(1-v_\beta^{\mathsf T}K_ev_\beta)/2$. Let $K$ denote the edge average of $K_e$ over a graph or a convex combination of such averages over several graphs. Since $v_\beta$ traverses the unit circle, the corresponding expected cut fraction is at most $u$ for all $\beta_p$ if and only if
\begin{equation}
 K+(2u-1)I\succeq0.
 \label{eq:psd}
\end{equation}

At depth two, the first cost layer involves at most 13 edges and the first mixer acts on at most 6 spins, so the highest frequency in $\beta_1$ is at most 12. By $\pi/2$ periodicity, the bandwidth in $4\beta_1$ is at most 3. In Eq.~\eqref{eq:Kmatrix}, $Z_uY_v$ and $Y_uZ_v$ each flip one spin, whereas $Y_uY_v$ flips both. Each term changes the cut status of at most four edges. Thus $(\gamma_1,4\beta_1,\gamma_2)$ has bandwidth upper bounds $(13,3,4)$.

The initial density matrix, the bra-ket action of the first mixer, and the averaging in the off-diagonal entry introduce denominators $2^{a+k}$, $4^a$, and $2$, respectively. Since $3a+k+1\leq27$, multiplying the Fourier coefficients of $K_e$ by $2^{27}$ yields Gaussian integers.

\subsection{Fourier coefficients of depth-three circuits}
\label{app:smallpoly}

For $L_{14}$, $T$, and $J$, we use the normalized symmetric superpositions of complementary bit strings as basis vectors, indexed by the $N=2^{n-1}$ strings ending in zero. Up to an overall phase, the mixer is
\begin{align}
 M(\beta)&=\sum_r e^{4\ii r\beta}P_r,\notag\\
 P_r(z,z')&=\frac1N\sum_{|s|=2r}
 (-1)^{s\cdot(z\oplus z')}.
 \label{eq:walsh}
\end{align}
The entries of $NP_r$ are integers depending only on the Hamming distance $d$, with $d$ and $n-d$ identified. Grouping representatives by cut value and refining until every pair of representatives in the same class has identical distance counts to every class produces a subspace of vectors constant on each class that is invariant under both cost evolutions and mixer rotations.

After two layers, the amplitudes share a common denominator $N^2\sqrt N$. After the third cost evolution, Eq.~\eqref{eq:Kmatrix} gives the Fourier coefficients of the edge-averaged matrix $K$ with common denominator $2mN^5$. When the amplitude frequencies lie in $0,\ldots,D_j$, retaining all differences in $[-D_j,D_j]$ prevents aliasing. The bandwidth in $\gamma_3$ is at most 4. Since every coefficient has modulus at most one, residues modulo coprime moduli whose product exceeds $4mN^5$ uniquely determine the signed integer numerators.

\subsection{Bernstein expansion}
\label{app:bern}

Set $\phi=2\arctan t$ with $0\leq t\leq1$. For $|k|\leq r$, substituting $1\pm\ii t=(1-t)+(1\pm\ii)t$ and expanding binomially gives
\begin{align}
 (1+t^2)^r e^{\ii k\phi}
 &=(1+\ii t)^{r+k}(1-\ii t)^{r-k}\notag\\
 &=\sum_{j=0}^{2r}c_{jk}t^j(1-t)^{2r-j}.
 \label{eq:bern}
\end{align}
Negating the angle replaces $c_{jk}$ with $\overline{c_{jk}}$, and shifting it by $\pi$ multiplies $c_{jk}$ by $(-1)^k$. Setting $D_j=c_{j0}>0$ and transforming the Fourier coefficients by $c_{jk}/D_j$ yields control coefficients. Setting $k=0$ shows that the weights $D_jt^j(1-t)^{2r-j}/(1+t^2)^r$ are nonnegative and sum to one. The multivariate weights are products of the univariate weights~\cite{Narkawicz,Garloff}.

When the final mixer angle is retained at depth two, $4\beta_2$ has bandwidth one and the reduced angle domain consists of $1\times4\times2\times4=32$ charts. Taking $r=(13,3,4,1)$ and centering each Bernstein index to $k_j\in\{-r_j,\ldots,r_j\}$, all neighborhood types share the same weights,
\begin{equation}
 p_i(\bm{\theta}_2)
 =\sum_k w_k(\bm{\theta}_2)A_{ik},
 \quad w_k\geq0,\quad\sum_k w_k=1.
 \label{eq:control}
\end{equation}
The entries of $K$ share the same weights as well, so if every control matrix satisfies Eq.~\eqref{eq:psd}, then $K$ satisfies Eq.~\eqref{eq:psd} throughout the region.

Substituting $t\mapsto t/2$ on the left half-interval and cancelling $2^{-2r}$ yields denominator coefficients
\begin{equation}
 D'_i=\sum_{j=0}^iD_j
 \binom{2r-j}{i-j}2^{2r-i}.
 \label{eq:split}
\end{equation}
The numerators transform identically. Dividing each term in Eq.~\eqref{eq:split} by $D'_i$ gives the convex-combination weights for the new control coefficients. For the right half-interval, we reverse the coefficient order both before and after the transformation.

When the edge counts of all neighborhood types are fixed, clearing denominators allows Eq.~\eqref{eq:psd} to be checked in integer arithmetic. To construct the affine upper bounds in Sec.~\ref{sec:shared}, for $d_i\in\mathbb R^4$ set $u_i=\max_k(A_{ik}-d_i\cdot k)$. Equation~\eqref{eq:control} gives $p_i(\bm{\theta}_2)\leq u_i+d_i\cdot\bar k$, where $\bar k=\sum_k w_k k$. After averaging over all edges, this affine bound attains its maximum at a vertex of the box $|\bar k_j|\leq r_j$, so in Eq.~\eqref{eq:upper} we may take
\begin{equation}
 V_i^\sigma=u_i+\sum_{j=1}^4\sigma_j r_j d_{ij},
 \qquad \sigma\in\{-1,1\}^4.
 \label{eq:signs}
\end{equation}
In computation, each $A_{ik}$ is rounded upward after adding its error bound, and $u_i$ is then computed using the rounded slope $d_i$. When only a single upper-bound vector is used, each component may be replaced by the minimum of that component and the individual upper bound for its type.

\subsection{Error bounds for the matrix test}
\label{app:round}

At depth three, eliminating $\beta_3$ leaves 64 charts. Working in units of the grid spacing $1/S$, suppose each real and imaginary input component has error at most $E$, and the sum of absolute input values along the transformed axis is at most $B$. Let $R$ denote the maximum absolute row sum of the real matrix representing the complex transform. Rounding the matrix entries and outputs to the nearest grid point yields the error bound
\begin{equation}
 E'=RE+\left\lceil\frac{B+S}{2S}\right\rceil.
 \label{eq:fixedround}
\end{equation}
When the transform weights are exact and outputs are truncated directly, Eq.~\eqref{eq:fixedround} becomes $E'=1+\lceil R\rceil E$. During subdivision, rounding the convex-combination weights $w$ to $\widetilde w$ increases the error by at most $M\|\widetilde w-w\|_1+\eta_{\rm out}$, where $M$ bounds the absolute input values and $\eta_{\rm out}$ bounds the output rounding error. When subdivision rounds $d$ weights downward to multiples of $1/S$ and truncates the output, we have $\|\widetilde w-w\|_1\leq d/S$ and $\eta_{\rm out}=1$.

If the accumulated error in each matrix entry is at most $E_{\rm tot}$, then the operator-norm error of each $2\times2$ control matrix is at most $2E_{\rm tot}$. Set
\begin{equation}
 b(u)=\lfloor(2u-1)S\rfloor-2E_{\rm tot}.
 \label{eq:safe}
\end{equation}
Multiply each approximate control matrix by $S$ and add $b(u)$ to both diagonal entries. If all resulting matrices have nonnegative diagonal entries and determinants, then Eq.~\eqref{eq:psd} holds throughout the region. Otherwise we bisect the region and test the two subregions separately. The grid spacings and error bounds for each step are recorded in the verification data.
\section{Optima on the cubic tree, \texorpdfstring{$L_{14}$}{L14}, and \texorpdfstring{$K_4$}{K4}}
\label{app:opt}

\subsection{Recursive evaluation on the cubic tree}
\label{app:tree}

Following Basso \emph{et al.}~\cite{Basso}, write $\sigma=(s,s')$, where $s_j,s'_j=\pm1$ are the spin values in the ket and bra immediately before the $j$th cost layer. Let $\alpha=(a,a')$ denote the spin sequence at the parent vertex, set $R_j=e^{-\ii\beta_j X}$ with Pauli matrix $X$, and define
\begin{align}
 P_r(\alpha,\sigma)&=\prod_{j=1}^r
 e^{\ii\gamma_j(a_js_j-a'_js'_j)/2},\notag\\
 V_r(\sigma)&=\frac12\prod_{j<r}
 (R_j)_{s_{j+1},s_j}\overline{(R_j)_{s'_{j+1},s'_j}}.
 \label{eq:treefactors}
\end{align}
On the cubic tree, the two subtrees descending from each vertex are identical. Starting from $L_0=1$, a subtree of depth $r$ satisfies the recursion
\begin{equation}
 L_r(\alpha)=\sum_\sigma P_r(\alpha,\sigma)V_r(\sigma)
 \ind\{s_r=s'_r\}L_{r-1}(\sigma_{<r})^2,
 \label{eq:treecontract}
\end{equation}
where $\sigma_{<r}$ contains the spin values from the first $r-1$ layers and the indicator implements the partial trace on the final spin. To compute edge correlations on $uv$, replace the indicator by the matrix element of $O\in\{Z,Y\}$, giving
\begin{align}
 W_O(\sigma)&=V_p(\sigma)L_p(\sigma)^2 O_{s'_p,s_p},\notag\\
 K_{OO'}&=\sum_{\sigma,\alpha}W_O(\sigma)W_{O'}(\alpha)P_p(\alpha,\sigma).
 \label{eq:root}
\end{align}
By reflection symmetry, $K_{ZY}=K_{YZ}$. Setting $p=3$ and evaluating at the reference angles in Table~\ref{tab:reference} gives $\tau_0>0.79239842$. With respect to $(\gamma_1,4\beta_1,\gamma_2,4\beta_2,\gamma_3)$, the Fourier bandwidths of $K_{ZZ}$, $K_{ZY}$, and $K_{YY}$ are $(9,3,4,1,0)$, $(21,5,9,2,3)$, and $(25,7,12,3,4)$, respectively.

\subsection{Localization of optimal angles}
\label{app:localize}

For $L_{14}$ and the cubic tree, we work in the angle coordinates of Eq.~\eqref{eq:phi}. The depth-two reference angles are $\bm{\theta}_2^{(0)}$ in Table~\ref{tab:reference}, and the depth-three reference angles are $\bm{\theta}_3^{L_{14}}$ and $\bm{\theta}_3^{(0)}$, with coordinates $\phi_L$ and $\phi_0$, respectively. Eliminating the final mixer angle via Eq.~\eqref{eq:psd}, we apply Appendix~\ref{app:angles} to discard all regions whose upper bound on the expected cut fraction lies below the corresponding reference value.

For each remaining angle, choose $0\leq t_j\leq1$ such that $\phi_j=2\arctan t_j$ or $\pi-2\arctan t_j$. If $t_j\in[l,h]$ and the reference coordinate is $w$, the tangent difference identity yields the angular displacement bound
\begin{equation}
 D_j=\frac{2\max\{|l-w|,|h-w|\}}{1+lw}.
 \label{eq:chartdist}
\end{equation}
By Eq.~\eqref{eq:Kmatrix}, the optimal final mixer direction $(\cos4\beta_p,\sin4\beta_p)$ aligns with $b=(K_{YY}-K_{ZZ},-2K_{ZY})$. Denote the reference direction by $b_0=(\cos4\beta_{p,0},\sin4\beta_{p,0})$. If $b$ lies in the convex hull of vectors $b_i$ satisfying $b_0\cdot b_i>0$, then the displacement of $4\beta_p$ is bounded by
\begin{equation}
 D_{2p}=\max_i\frac{|\det(b_0,b_i)|}{b_0\cdot b_i}.
 \label{eq:mixdist}
\end{equation}
Let $\alpha$ and $\alpha_i$ denote the signed angles from $b_0$ to $b$ and to each $b_i$, respectively. Then $\tan\alpha$ is a weighted average of the $\tan\alpha_i$ and $|\alpha|<\pi/2$, so $|\alpha|\leq|\tan\alpha|$.

At depth three, the cost coordinates in all surviving regions are $x_j$. On $L_{14}$, the two mixer coordinates are $\cot2\beta_1$ and $\tan2\beta_2$, and the first five coordinates stay within $\rho/2$ of their reference values, where $\rho=1/2000$. By Eq.~\eqref{eq:chartdist}, every depth-three maximizer satisfies $|\phi_j-\phi_{L,j}|\leq\rho$ for $j\leq5$.

On the cubic tree, both mixer coordinates are $\cot2\beta_j$. The matrix test in Eq.~\eqref{eq:safe} establishes $\tau\leq0.79239843$. Using the control coefficients and their error bounds to enclose $b$ in a rectangle and taking its four corners as $b_i$, all four satisfy $b_0\cdot b_i>0$. By Eqs.~\eqref{eq:chartdist} and~\eqref{eq:mixdist}, every surviving region satisfies $\max_j D_j\leq1.25\times10^{-4}<\rho$.

At depth two, eliminating $\beta_2$ leaves eight charts. Every surviving region satisfies the upper bound on $F_2^\star$ in Table~\ref{tab:reference}. The first three coordinates are $(x_1,\tan2\beta_1,x_2)$ on $L_{14}$ and $(x_1,\cot2\beta_1,x_2)$ on the cubic tree. Taking the Bernstein control values of the vector $b$ associated with the pre-mixer matrix $K^{(2)}$ as $b_i$, all satisfy $b_0\cdot b_i>0$. By Eqs.~\eqref{eq:chartdist} and~\eqref{eq:mixdist}, every surviving region satisfies
\begin{equation}
 2.7D_1+3.5D_2+6.5D_3+1.5D_4<\varepsilon=9.35\times10^{-7}.
 \label{eq:prefixlip}
\end{equation}

\subsection{Uniqueness of depth-three maximizers}
\label{app:L}

Let $F$ denote the depth-three expected cut fraction on $L_{14}$ or on the cubic tree, and let $a$ denote the corresponding reference point $\phi_L$ or $\phi_0$. Write $g=\nabla F(a)$ and $H=\nabla^2 F(a)$. Matrices carry the maximum absolute row-sum norm, and third derivatives carry $\|D^3 F\|_\infty=\max_i\sum_{jk}|\partial_{ijk}F|$.

Appendix~\ref{app:smallpoly} and Eq.~\eqref{eq:root} give the Fourier expansion $F=1/2+\sum_k c_k e^{\ii k\cdot\phi}$. At the reference point $a$, the real and imaginary parts of all phase factors are rational. Differentiating term by term and performing rational elimination on $H$ yields six negative pivots in both cases, together with
\begin{align}
 \|D^3 F(a)\|_\infty&<12,\notag\\
 M_4=\max_i\sum_k |c_k|\,|k_i|\,\|k\|_1^3&<34\,000.
 \label{eq:m4}
\end{align}
On $L_{14}$, $\|g\|_\infty<5\times10^{-10}$ and $\|H^{-1}\|_\infty<40$. On the cubic tree, the corresponding bounds are $10^{-8}$ and $22$. By Taylor's theorem, throughout $\|\phi-a\|_\infty\leq\rho$,
\begin{equation}
 \|\nabla^2 F(\phi)-H\|_\infty
 \leq 12\rho+17000\rho^2=\eta=0.01025.
 \label{eq:localvariation}
\end{equation}

On $L_{14}$, we also need to bound the final mixer angle. Fixing the first five coordinates at those of any maximizer, Eq.~\eqref{eq:Kmatrix} yields $F=A+b\cos z+c\sin z$, where $z=\phi_6-a_6$. Evaluating derivatives at $z=0$ and combining $-H_{66}>0.180$, $\sum_{j<6}|H_{6j}|<0.131$, and Eq.~\eqref{eq:localvariation} gives
\begin{align}
 b&>0.180-\eta,\notag\\
 |c|&<5\times10^{-10}+(0.131+\eta)\rho<b\rho.
 \label{eq:sixthcoord}
\end{align}
Hence every maximizer satisfies $|z|\leq|c|/b<\rho$ modulo $2\pi$.

In both cases, $\eta\|H^{-1}\|_2\leq\eta\|H^{-1}\|_\infty<1$, so the Hessian remains negative definite throughout the box $\|\phi-a\|_\infty\leq\rho$. By strict concavity, the depth-three maximizer is unique up to angle symmetries. Integrating the Hessian along the segment from $a$ to the maximizer $\phi^\star$ yields
\begin{align}
 \|\phi^\star-a\|_\infty
 &\leq\frac{\|H^{-1}\|_\infty\|g\|_\infty}{1-\eta\|H^{-1}\|_\infty}\notag\\
 &<\begin{cases}
 3.4\times10^{-8},&L_{14},\\
 3\times10^{-7},&\text{tree}.
 \end{cases}
 \label{eq:closeopt}
\end{align}

On $L_{14}$, concavity further gives
\begin{align}
 0\leq F(\phi^\star)-F(a)
 &\leq g^{\mathsf T}(\phi^\star-a)\notag\\
 &\leq 6\|g\|_\infty\|\phi^\star-a\|_\infty
 <10^{-14}.
 \label{eq:Lgap}
\end{align}
Combining the angle symmetries of Appendix~\ref{app:angles} with Eqs.~\eqref{eq:lip} and~\eqref{eq:closeopt}, replacing either reference setting by any corresponding depth-three maximizer changes every edge cut probability on any cubic graph by less than $6\times10^{-7}$ for $L_{14}$ and less than $6\times10^{-6}$ for the tree, establishing the perturbation bound in Sec.~\ref{sec:sharp} and Eq.~\eqref{eq:treeaccuracy}. Combining Eq.~\eqref{eq:Lgap} with the reference value gives the interval for $F_3^\star(L_{14})$ in Table~\ref{tab:reference}, and subtracting the depth-two interval yields $0.02437085<\Delta_{L_{14}}<0.02437087$.

\subsection{The complete graph on four vertices}
\label{app:k4}

On $K_4$, a bit string of Hamming weight $a$ cuts $a(4-a)$ edges. By permutation symmetry and global bit-flip symmetry~\cite{ShaydulinSym}, attaining the maximum cut with probability one requires only that the two representative amplitudes of weights 0 and 1 vanish simultaneously.

In the symmetric basis of Appendix~\ref{app:smallpoly}, multiply these two amplitudes by $\sqrt8$ and collect their real and imaginary parts into a vector $g(z)$ of $z=(x_1,x_2,y_1,y_2)$. At $z_0$ from Table~\ref{tab:reference}, set $B=g'(z_0)^{-1}$. Rational evaluation gives $\|B\|_\infty<1.62$ and $\|Bg(z_0)\|_\infty<5\times10^{-6}$.

Each generator and its derivatives have norm at most 8, so every second partial derivative of each component of $g$ is bounded in magnitude by $(8^2+8)\sqrt8<204$. On the closed ball $\|z-z_0\|_\infty\leq r=10^{-5}$, the map $z\mapsto z-Bg(z)$ has Lipschitz constant at most $16(204)r\|B\|_\infty<0.06$. Since the center moves by less than $r/2$, the map carries the ball into itself and therefore has a fixed point with $g(z)=0$. Hence $F_2^\star(K_4)=c_{\max}(K_4)=2/3$.
\section{Local constraints and small-graph checks for cross-depth gains}
\label{app:counts}

Set $c_e=C'_e/2^{32}$ in Eq.~\eqref{eq:row}. For the piecewise selection rule, we choose $C'_e$ according to the interval upper endpoint $h$ in Table~\ref{tab:angles} as
\begin{equation}
 C'_e=\begin{cases}
 R_e,&h\leq0.726,\\
 2\cdot10^6 D_e,&h\in\{0.752,0.7543\},\\
 2.25\cdot10^6 U_e,&h=0.756,\\
 3.5\cdot10^6 U_e,&h=0.7572,\\
 3\cdot10^6 U_e,&0.758\leq h\leq0.759,\\
 B_e,&h=0.7625,\\
 0,&\text{otherwise}.
 \end{cases}
 \label{eq:corrections}
\end{equation}
For the one-bit selection rule, we set $C'_e=0$. Below we construct $P_e^V$ and each counting correction, verifying $\sum_e P_e^V=0$ and $\sum_e c_e\leq0$.

\subsection{Zero-sum assignments at shared vertices}
\label{app:labels}

Let $B_v$ denote the subgraph consisting of all vertices within distance two of $v$ together with all edges incident on them. By Sec.~\ref{sec:shared}, the three edges incident on $v$ each determine the same $B_v$ from their depth-three neighborhoods. Within a given cut-fraction interval, we classify these three edges by their depth-two types $i(e)$, refining further by the isomorphism class of $(B_v,v,e)$ when needed.

Let $p_v^V(e)$ denote the value assigned to edge $e$ at vertex $v$. The assignment depends on the refined classes of the three incident edges and on $V$, with edges in the same class receiving the same value at $v$. For $e=uv$, set
\begin{equation}
 P_e^V=p_u^V(e)+p_v^V(e),\qquad
 \sum_{e\ni v}p_v^V(e)=0.
 \label{eq:labels}
\end{equation}
Summing over the graph yields $\sum_e P_e^V=0$.

\subsection{Bridge and triangle counting constraints}

In $L_{14}$, shown in Fig.~\ref{fig:L}(b), let $j_b$ denote the depth-three type of the central bridge. The two vertical dashed edges lie opposite the bridge endpoints in their respective triangles. The automorphism exchanging the two halves of $L_{14}$ gives these edges a common depth-two type $i_t$ and a common depth-three type $j_t$. For any graph in $\mathcal G$ not isomorphic to $L_{14}$, the injection in Sec.~\ref{sec:shared} implies $\sum_e I_e\leq0$, where
\begin{align}
 I_e={}&\ind\{j(e)=j_b\}\notag\\
       &-\ind\{i(e)=i_t,\ j(e)\ne j_t\}.
 \label{eq:inject}
\end{align}

Let $\mathcal D$ be the set of edges having exactly one endpoint on a triangle. Consider $e=uv$ whose depth-two neighborhood $N_2(e)$ contains a unique cycle, namely a triangle through $e$. Let $a$ and $b$ be the neighbors of $u$ and $v$ outside this triangle, and set $A'=N(a)\setminus\{u\}$ and $B'=N(b)\setminus\{v\}$. When the two vertices of $A'$ are adjacent and the two vertices of $B'$ are adjacent, let $r_e$ count the vertices outside the triangle and $\{a,b\}\cup A'\cup B'$ that have exactly one neighbor in $A'$ and one in $B'$. Set $r_e=0$ otherwise.

For any vertex $w$ counted by $r_e$, denote its neighbors in $A'$ and $B'$ by $i$ and $k$. The vertices $i$ and $k$ belong to the disjoint triangles $\{a\}\cup A'$ and $\{b\}\cup B'$, with their other two neighbors lying inside those respective triangles. Since $a$ and $b$ already have degree three and $w$ has only one neighbor in each of $A'$ and $B'$, the vertex $w$ cannot lie on a triangle, so $iw,kw\in\mathcal D$.

Once $iw$ is fixed, there are at most two choices each for $k$, $a$, and $b$, which then determine $e$ through the neighbors of $a$ and $b$ outside their triangles. Hence $2\sum_e r_e\leq8|\mathcal D|$, and therefore $\sum_e R_e\leq0$ for
\begin{equation}
 R_e=10^6\left[22 I_e+
 8\left(r_e/4-\ind\{e\in\mathcal D\}\right)\right].
 \label{eq:tax}
\end{equation}

\subsection{Vertices with identical neighbors}

Consider two vertices sharing the same three neighbors $s,y,z$, where $s,y,z$ form an independent set and have pairwise distinct neighbors outside these five vertices. These five vertices induce a complete bipartite subgraph $K_{2,3}$. Two such subgraphs cannot share an internal edge, for otherwise either a third vertex is adjacent to all of $s,y,z$ or two of $s,y,z$ share the same neighbor set, contradicting the distinctness of the external neighbors.

Let $\mathcal I$ denote the set of internal edges of these subgraphs. For every $e\in\mathcal I$, $N_2(e)$ contains the entire $K_{2,3}$ and its three edges to the outside. Subdivide one edge of $K_4$ once, and let $\mathcal B$ be the set of bridges joining the added vertex to such a $K_{2,3}$. The subgraphs on both sides of a bridge in $\mathcal B$ are determined by $N_3(e)$.

If all three edges leaving a $K_{2,3}$ belong to $\mathcal B$, then it and its three attached subgraphs form a connected component $D_{20}$. Outside $D_{20}$, each such $K_{2,3}$ meets $k\leq2$ bridges in $\mathcal B$. Since the six internal edges are not shared across distinct subgraphs and $3k\leq6$, we have $\sum_e D_e\leq0$ for
\begin{equation}
 D_e=3\ind\{e\in\mathcal B\}-\ind\{e\in\mathcal I\}.
\end{equation}

For each of the remaining $3-k$ edges $st$ leaving the $K_{2,3}$, let $b(s,t)$ count the external neighbors of $y$ and $z$ that have degree one inside $N_3(st)$. If $y$ or $z$ is incident on a bridge in $\mathcal B$, the far endpoint of that bridge lies at distance at least three from both $s$ and $t$, so it has degree one in $N_3(st)$. Thus $b(s,t)\geq k$, and summing over the $3-k$ edges gives $\sum b(s,t)^2\geq(3-k)k^2\geq2k$. Define
\begin{align}
 U_e={}&2\ind\{e\in\mathcal B\}\notag\\
       &-\ind\{e\notin\mathcal B\}
       \sum_{(s,t):\,st=e} b(s,t)^2 .
\end{align}
The sum runs over both orientations of $e$. We evaluate $b(s,t)$ as above only when $st\notin\mathcal B$, $s$ lies in such a $K_{2,3}$, and $t$ lies outside it, setting the term to zero otherwise. Because only one endpoint of each bridge belongs to such a subgraph, $\sum_e U_e\leq0$.

\subsection{Five-cycle counting constraints}
\label{app:pent}

Starting from the depth-two tree neighborhood of $e=uv$, pair the two first-shell neighbors of $u$ with the two first-shell neighbors of $v$. For each pair, choose one child from each neighbor and identify them, creating two five-cycles through $e$. Denote this depth-two type by $T_0$. Identifying the remaining two children on the same side gives type $T_1$.

Let $\mathcal Q$ be the set of vertices whose three incident edges all have type $T_0$, and let $\mathcal P$ be the set of vertices that lie on no six-cycle and whose three incident edges all belong to $\{T_0,T_1\}$. Membership of the endpoints of $e$ in either set is determined by $N_3(e)$. For both types, the only cycles of length at most five through $e$ are the two five-cycles above. Every vertex in $\mathcal Q$ or $\mathcal P$ therefore lies on no triangle or four-cycle, and each pair of incident edges belongs to a unique five-cycle.

When $f\geq0.759$, neither set can contain all vertices of the graph. Otherwise, no four-cycles occur and every edge has type $T_0$. By Eq.~\eqref{eq:psd} and the Bernstein subdivision in Appendix~\ref{app:bern}, the depth-two cut probability of this type is below $0.747$, giving $f<0.747$, a contradiction.

Take a connected component of the subgraph induced by either set, with $g$ vertices, $a$ internal edges, $t$ boundary edges, and $F$ internal five-cycles. Then $3g=2a+t$, and $t\geq2$ because every boundary edge lies on a five-cycle.

The internal five-cycles are linearly independent in the cycle space over $\mathbb F_2$. Otherwise a nonempty subset of them visits every edge an even number of times. By uniqueness of the five-cycle on each pair of incident edges, every vertex met by this subset must have all three incident edges used, which propagates to the whole graph and contradicts that the component is proper. Hence $F\leq a-g+1$.

Every boundary edge belongs to two five-cycles, so the five-cycles crossing the boundary leave $t$ segments inside the component, each containing at most four vertices. Thus $3g\leq5F+4t$, giving $g\leq3t+10\leq8t$ and $2a\leq23t$. Set $Z_e=2$ on internal edges of $\mathcal Q$, $Z_e=-23$ on its boundary edges, and $Z_e=0$ elsewhere.

No vertex outside $\mathcal P$ can have two neighbors in $\mathcal P$. Otherwise no six-cycle can pass through it without meeting one of those two neighbors, and checking the finite list of depth-three types enumerated in Appendix~\ref{app:types} shows that whenever two incident edges lie in $\{T_0,T_1\}$ with no six-cycle present, the third edge also lies in $\{T_0,T_1\}$, contradicting that the vertex lies outside $\mathcal P$. Each crossing five-cycle therefore leaves a single segment inside the component, containing at most three vertices. This yields $3g\leq5F+3t$ and $g\leq t+10$.

Every boundary edge meets two segments. No pair of boundary edges can join two segments, as that would reuse a pair of incident edges or form a triangle or four-cycle from two paths of length at most two. Hence $t\geq3$.

When $t=3$, the three segments connect the three pairs of boundary edges. If every segment contains three vertices, the inner endpoints of the three boundary edges must be distinct, for a shared endpoint would produce a one-vertex segment. By uniqueness of the five-cycle on each incident edge pair, consecutive segments cannot backtrack along an edge, and since no triangles or four-cycles occur in the component, the three segments form a six-cycle, contradicting the definition of $\mathcal P$. Hence $3g\leq5F+8$ and $a\leq15$. For $t\geq4$, $a\leq t+15\leq5t$. In both cases $a\leq5t$. Set $W_e=1$ on internal edges of $\mathcal P$, $W_e=-5$ on its boundary edges, and $W_e=0$ elsewhere.

For an internal edge $e$ of $\mathcal P$, consider the four remaining neighbors of its endpoints. If one such neighbor $v$ lies in $\mathcal P$, then its other two neighbors $a$ and $b$ must be joined by a path $a,x,y,b$ avoiding $v$. All neighbors of $a$ and $b$ are visible in $N_3(e)$. If edge $xy$ is not already present, it can be added only if both $x$ and $y$ have degree less than three inside $N_3(e)$. If $N_3(e)$ already contains a six-cycle through $v$, then $v\notin\mathcal P$.

Testing these conditions simultaneously across all four neighbors, counting shared added edges once and keeping all degrees at most three, let $h_e$ be the maximum number of neighbors that can simultaneously qualify. Then at least $4-h_e$ adjacent edges cross the boundary. Set $0\leq Y_e\leq4-h_e$ on internal edges, $Y_e=-2$ on boundary edges, and $Y_e=0$ elsewhere. Each boundary edge is adjacent to at most two internal edges, so $\sum_e Y_e\leq0$. Combining these bounds gives $\sum_e B_e\leq0$ for
\begin{equation}
 B_e=10^4(62W_e+104Y_e+9Z_e) .
\end{equation}

\subsection{Small graphs and exceptional graphs}
\label{app:smallrows}

Among the depth-three rooted neighborhoods enumerated in Appendix~\ref{app:types}, 88 are themselves cubic graphs on at most ten vertices and therefore form complete connected components. Forgetting the distinguished edge $e$ leaves $1,2,5,19$ nonisomorphic connected cubic graphs on $4,6,8,10$ vertices, respectively~\cite{BrinkmannCubic}.

To verify completeness, we count labeled graphs with prescribed degrees recursively by choosing the neighbors of the first vertex, decrementing their remaining degrees, and recursing on the remaining vertices. Choosing $k_j$ of the $n_j$ vertices of remaining degree $j$ contributes multiplicity $\prod_j\binom{n_j}{k_j}$. Let $N_n$ and $N_n^{\rm c}$ denote the numbers of labeled cubic graphs and connected labeled cubic graphs on $n$ vertices. Classifying by the size of the component containing vertex 1 yields
\begin{equation}
 N_n^{\rm c}=N_n-\sum_{4\leq s<n}\binom{n-1}{s-1}N_s^{\rm c} N_{n-s}.
\end{equation}
For each $n\in\{4,6,8,10\}$, summing $n!/|\operatorname{Aut}(G)|$ over our enumerated nonisomorphic graphs reproduces $N_n^{\rm c}$, confirming completeness.

Excluding $K_4$, for each of the remaining 26 graphs we compute an upper bound $U$ on $F_2^\star(G)$. Since $f\leq U$, only intervals with $\ell\leq U$ can apply, and for each such interval it suffices to verify
\begin{equation}
 F_3(G,\bm{\theta}_3)-\min\{U,h\}\geq a.
 \label{eq:small}
\end{equation}
All 26 graphs satisfy Eq.~\eqref{eq:small} on every applicable interval.

On intervals using $D_e$ or $U_e$, the exceptional graph $D_{20}$ is checked separately. Since $F_2^\star(D_{20})<0.7543$, only $0.749<f\leq0.752$ and $0.752<f\leq0.7543$ apply, where Eq.~\eqref{eq:small} yields gains exceeding $0.0265$ and $0.0245$, respectively.

For each depth-two neighborhood type $i$, we obtain an upper bound $U_i$ on the single-edge cut probability $p_i(\bm{\theta}_2)$ by the method of Appendix~\ref{app:bern}. The depth-three neighborhood $N_3(e)$ determines the depth-two types of $e$ and its four adjacent edges. Checking all depth-three neighborhoods enumerated in Appendix~\ref{app:types} shows that on every graph in $\mathcal G$ not isomorphic to $K_{3,3}$,
\begin{equation}
 \frac{2U_{i(e)}+\sum_{h'\sim e}U_{i(h')}}{6}<0.852 ,
 \label{eq:exception}
\end{equation}
where $h'\sim e$ runs over the four edges adjacent to $e$. Summing over all edges counts each edge six times in the numerator, so $f<0.852$. Consequently $f>0.88$ implies $G=K_{3,3}$. On $K_{3,3}$, we have $F_2^\star<0.892$, whereas the corresponding preset angles in Table~\ref{tab:angles} give $F_3>0.984$, a gain exceeding $0.09$.

\subsection{Integer verification of the local inequalities}
\label{app:certs}

Within each region of depth-two angles and for each upper-bound vector $V$, group edges that share the same depth-two type $i(e)$ and the same expression for $P_e^V$. Set $K=2^{32}$ and $W=10^6$, and for each group $g$ take $B_g=\min_{e\in g}(\lfloor Kb_e\rfloor+C'_e)$.

Choose the slope and assignment coefficients so that $s'=Ws\geq0$ and $P'_g=KP_e^V$ are integers, and set $V'_i=\lceil KV_i\rceil$. Take $H'=\lceil Kh\rceil$ when $s'\leq W$ and $H'=\lfloor K\ell\rfloor$ otherwise. For every group we verify
\begin{equation}
 \label{eq:integercert}
 WB_g\ \geq\ \lceil WKa\rceil+s'V'_i+(W-s')H'+WP'_g .
\end{equation}
Since $B_g\leq K(b_e+c_e)$ and $(W-s')H'\geq K(W-s')H$, dividing by $WK$ yields Eq.~\eqref{eq:row}.

All applicable local inequalities hold with $a=0.02438$ on $f\leq0.88$ for the piecewise rule $S_{\rm rat}$ in Table~\ref{tab:angles} and with $a=0.020$ for the one-bit rule. Together with Appendix~\ref{app:smallrows} and Lemma~\ref{lem:row}, these establish the corresponding gain guarantees on $\mathcal G\setminus\{L_{14}\}$ and across all of $\mathcal G$, respectively.
\section{Limits on selection information and sampling error}
\label{app:info}

\subsection{Gain upper bounds under shared depth-three angles}
\label{sec:blind}

\begin{figure*}[t!]
 \centering
 \includegraphics[width=0.99\textwidth]{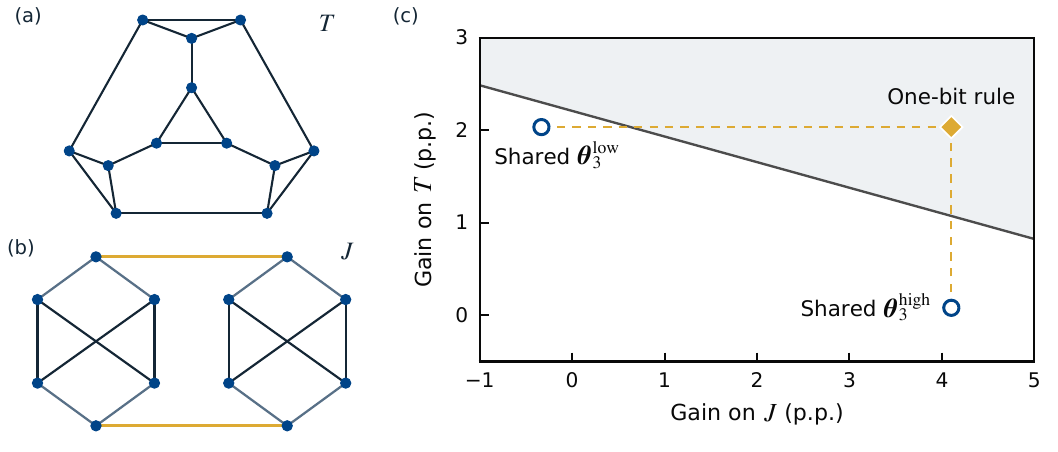}
 \caption{\label{fig:pair}Cross-depth gains from the one-bit selection rule. (a) Truncated tetrahedron $T$. (b) Bipartite graph $J$ with the two added links in gold. (c) Gains on $J$ and $T$ relative to $f_J$ and $f_T$, shown on the horizontal and vertical axes, respectively, in percentage points (p.p.). The two open blue circles show the gains when both graphs share $\bm{\theta}_3^{\rm low}$ or both share $\bm{\theta}_3^{\rm high}$, and the gold diamond shows the result of selecting angles by the one-bit rule. Under any angle distribution shared by both graphs, the expected gains cannot enter the shaded region or its dark gray boundary.}
\end{figure*}

Replacing each vertex of $K_4$ by a triangle and attaching its three incident edges to the three vertices of that triangle yields the truncated tetrahedron $T$ shown in Fig.~\ref{fig:pair}(a). Figure~\ref{fig:pair}(b) shows the bipartite graph $J$ constructed in Sec.~\ref{sec:redist}.

For $G\in\{L_{14},T,J\}$, let $f_G$ denote the expected cut fraction at the depth-two reference angles in Table~\ref{tab:reference}, and let $g_G=F_3(G,\bm{\theta}_3)-f_G$ be the gain at depth-three angles $\bm{\theta}_3$. For two graphs $A,B$ sharing depth-three angles and a weight $w\in[0,1]$, define
\begin{align}
 M_2&=w f_A+(1-w)f_B,\notag\\
 M_3&=\max_{\bm{\theta}_3}\bigl\{wF_3(A,\bm{\theta}_3)+(1-w)F_3(B,\bm{\theta}_3)\bigr\}.
 \label{eq:weighted}
\end{align}
The maximum weighted gain $wg_A+(1-w)g_B$ equals $M_3-M_2$. Evaluating the reference angles in Table~\ref{tab:reference} yields strict lower bounds on $M_2$. Taking the weighted sum of the edge-averaged correlation matrices of the two graphs, eliminating the shared final mixer angle via Eq.~\eqref{eq:psd}, and applying Appendix~\ref{app:angles} yields upper bounds on $M_3$.
\par\smallskip
{\centering\footnotesize\setlength{\tabcolsep}{2.5pt}
\begin{tabular*}{\linewidth}{@{\extracolsep{\fill}}lccc@{}}
\toprule
Weighted gain & $M_2$ & $M_3$ & $M_3-M_2$\\
 & Strict lower & Upper & Strict upper\\
\midrule
$0.783g_T+0.217g_J$ & $0.744019453$ & $0.761329453$ & $0.01731$\\
$(2g_{L_{14}}+g_T)/3$ & $0.71083474$ & $0.73493474$ & $0.02410$\\
$(3g_{L_{14}}+g_J)/4$ & $0.73628170$ & $0.75628170$ & $0.02000$\\
\bottomrule
\end{tabular*}\par\smallskip}

By linearity of expectation, the same bounds hold for expected gains under any angle distribution shared by the two graphs, with the first row giving the excluded region in Fig.~\ref{fig:pair}(c).

\subsection{Expected cut fraction on the bipartite graph \texorpdfstring{$H_{14}$}{H14}}
\label{sec:H14}

The bipartite graph $H_{14}$ has seven vertices on each side indexed by $\mathbb Z_7$, with left vertex $i$ joined to right vertices $i$, $i+1$, and $i+3$~\cite{Basic}. Left vertices $i$ and $i+1$ share a neighbor, so the graph is connected. The ordered differences of distinct elements of $\{0,1,3\}$ are pairwise distinct modulo 7, ruling out four-cycles. Thus $H_{14}\in\mathcal G$ and has girth at least 6.

For the reference angles $\bm{\theta}_3^{L_{14}}$ in Table~\ref{tab:angles}, we expand the 14-qubit state vector in the computational basis using exact integer arithmetic. Set $D=10^9$, so Eq.~\eqref{eq:chart} gives integers $r_j=Dx_j$ and $s_j=Dy_j$. Omitting common nonzero factors, we initialize all computational basis amplitudes to $1$. In layer $j$, the cost evolution multiplies the amplitude of a bit string cutting $c$ edges by the Gaussian integer $(D-\ii r_j)^c(D+\ii r_j)^{21-c}$, and applying the mixer one qubit at a time maps each corresponding amplitude pair $(a,b)$ to $(Da-\ii s_j b,Db-\ii s_j a)$. After three layers, normalizing the squared moduli of the amplitudes and averaging the cut fractions $c/21$ over the resulting probabilities gives
\begin{equation}
 F_3(H_{14},\bm{\theta}_3^{L_{14}})<0.77271550 .
 \label{eq:H14ref}
\end{equation}
By the angle symmetries of Appendix~\ref{app:symm} and the uniqueness and perturbation bound of Appendix~\ref{app:L}, replacing $\bm{\theta}_3^{L_{14}}$ with any depth-three maximizer of $L_{14}$ changes the expected cut fraction by less than $6\times10^{-7}$. Combining this bound with Eq.~\eqref{eq:treeaccuracy} yields Eq.~\eqref{eq:ratiofail}.

\subsection{Confidence interval for the depth-two expected cut fraction}
\label{app:samples}

Fix a depth-two circuit and let $\widehat f$ denote the mean cut fraction over $N$ independent measurements. Cut indicators of edges with pairwise disjoint backward light cones are mutually independent in each measurement because the corresponding Heisenberg projectors act on disjoint spin sets in the initial product state~\cite{Farhi}.

If two edges have intersecting backward light cones, their distance in the line graph is at most five. At most $1+4\sum_{j=0}^4 2^j=125$ edges lie within distance five of any edge. Applying greedy coloring to the $m$ edges and using independence across measurements partitions all $Nm$ indicators into $q=\min\{m,125\}$ classes with mutual independence within each class.

Let $S_c$ denote the centered sum of the indicators in class $c$, so that $\sum_c S_c=Nm(\widehat f-f)$. By H\"older's inequality and Hoeffding's lemma~\cite{Hoeffding,Janson},
\begin{equation}
 \mathbb E e^{t\sum_c S_c}
 \leq\prod_c(\mathbb E e^{qtS_c})^{1/q}
 \leq e^{qNmt^2/8}.
 \label{eq:mgf}
\end{equation}
Optimizing the exponential bounds on the two tails yields
\begin{equation}
 \Pr\{|\widehat f-f|\geq h\}\leq 2e^{-2Nmh^2/q}.
 \label{eq:shots}
\end{equation}
For $0<\delta<1$, setting
\begin{equation}
 h_\delta=\sqrt{\frac{q\ln(2/\delta)}{2Nm}},\qquad
 [l,u]=[\widehat f-h_\delta,\widehat f+h_\delta]
 \label{eq:ci}
\end{equation}
gives an interval containing $f$ with probability at least $1-\delta$. If the depth-two angles were chosen from earlier measurement outcomes, Eqs.~\eqref{eq:shots} and~\eqref{eq:ci} apply to fresh independent measurements taken at those angles.
\section{Third-layer response and minimum circuit depth}
\label{app:append}

\subsection{Computing the third-layer response}
\label{app:response}

By Eqs.~\eqref{eq:Kmatrix} and~\eqref{eq:hd}, the edge-averaged correlation matrix is
\[
 K(\bm{\theta}_2,\gamma)=
 \begin{pmatrix}
  a & h(\gamma)\\
  h(\gamma) & a+d(\gamma)
 \end{pmatrix}.
\]
Optimizing over the third-layer mixer angle yields
\begin{equation}
 H_G(\bm{\theta}_2)=\frac12\left[1-\min_\gamma
 \lambda_{\min}K(\bm{\theta}_2,\gamma)\right].
 \label{eq:minlast}
\end{equation}
The frequencies generated by the cost evolution are determined by the cut-value differences between bit strings. For an edge $uv$, each of $Z_uY_v$ and $Y_uZ_v$ flips a single spin, so its three incident edges restrict $h(\gamma)$ to frequencies $\pm1,\pm3$. The operator $Y_uY_v$ flips both spins and leaves the cut status of $uv$ unchanged, so the four remaining incident edges restrict $d(\gamma)$ to frequencies $0,\pm2,\pm4$.

Set $R(\gamma)=F_3(G,\bm{\theta}_2,\gamma,\pi/8)$. Equation~\eqref{eq:spinchange} and the opposite frequency parity give
\begin{align}
 h(\gamma)&=R(\gamma+\pi)-R(\gamma),\notag\\
 d(\gamma)&=2[2f-R(\gamma+\pi)-R(\gamma)].
 \label{eq:splitfreq}
\end{align}
Because $e^{4\ii\gamma}R(\gamma)$ is a polynomial of degree at most eight in $e^{\ii\gamma}$, interpolating at nine cost angles distinct modulo $2\pi$ determines $R$~\cite{Wierichs,LaiICD}.

At the depth-two reference angles $\bm{\theta}_2^{(0)}$ in Table~\ref{tab:reference}, we compute $K$ on $L_{14}$ by grouping terms according to cut-value differences. On the cubic tree, we evaluate at $\tan(\gamma/2)=j/4$ for $j=-4,\ldots,4$ and obtain $K$ by nine-point interpolation and Eq.~\eqref{eq:splitfreq}. Because the rotated observable at $\beta=\pi/8$ is $(Z+Y)\otimes(Z+Y)/2$ and the density matrix before rotation has rational real and imaginary parts, the calculation can be carried out in exact rational arithmetic.

By the symmetries of Appendix~\ref{app:symm}, it suffices to take $\tan(\gamma/2)=\pm t$ with $0\leq t\leq1$. Setting $u$ equal to the upper bound on $H_G(\bm{\theta}_2^{(0)})$ in Table~\ref{tab:reference}, the matrix polynomial $(1+t^2)^4[K+(2u-1)I]$ has degree at most eight, and after subdivision all Bernstein control matrices are positive definite. Equation~\eqref{eq:psd} then yields the upper bound, while the final-layer angles in Table~\ref{tab:reference} give the lower bound.

On $L_{14}$, let $\bar{\bm{\theta}}_2$ consist of the first two layers of $\bm{\theta}_3^{L_{14}}$ in Table~\ref{tab:angles}. Direct computation yields $h(0)>0$ and $d(0)>0$. By Eq.~\eqref{eq:spinchange}, the nonzero shift $\delta$ preserving the depth-two expected cut fraction satisfies
\begin{equation}
 q=\tan(2\delta)=-\frac{2h(0)}{d(0)},\qquad -\frac{\pi}{4}<\delta<0.
 \label{eq:reflect}
\end{equation}
Replacing $\beta_2$ by $\beta_2+\delta$ gives $\bar{\bm{\theta}}_2'$. Since the tangent coordinates of the reference angles are rational, $q$ is rational, and the corresponding phase factors in Eq.~\eqref{eq:walsh} are $e^{4\ii r\delta}=[(1+\ii q)/(1-\ii q)]^r$, so the shifted matrix $K$ can still be evaluated in exact rational arithmetic. The matrix test above yields $H_{L_{14}}(\bar{\bm{\theta}}_2')<0.72795$. Appending the third layer of $\bm{\theta}_3^{L_{14}}$ to $\bar{\bm{\theta}}_2$ gives $H_{L_{14}}(\bar{\bm{\theta}}_2)>0.7302$, establishing Eq.~\eqref{eq:twostates}.

\subsection{Gains from depth-two maximizers}
\label{app:prefix}

For $L_{14}$ and for cubic graphs of girth at least 6, take the depth-two reference angles $\bm{\theta}_2^{(0)}$ for $L_{14}$ and the cubic tree in Table~\ref{tab:reference}, respectively. By the symmetries of Appendix~\ref{app:symm} together with Eqs.~\eqref{eq:lip} and~\eqref{eq:prefixlip}, replacing the reference angles by a nearby depth-two maximizer changes the expected cut fraction by less than $\varepsilon=9.35\times10^{-7}$ for every choice of the third-layer angles. Since the angle symmetries act bijectively on the third-layer angle space, every depth-two maximizer satisfies
\begin{equation}
 \left|H_G(\bm{\theta}_2^\star)-H_G(\bm{\theta}_2^{(0)})\right|<\varepsilon .
 \label{eq:allprefix}
\end{equation}
On $L_{14}$ and $\mathcal G_{\geq8}$, we have $F_2^\star<0.7607$. Evaluating the one-bit angle vector $\bm{\theta}_3^{\rm low}$ gives depth-three expected cut fractions in $(0.72865493,0.72865494)$ and $(0.78315472,0.78315473)$, respectively. Combining Eq.~\eqref{eq:allprefix} with Table~\ref{tab:reference} yields Table~\ref{tab:depth}.

\subsection{Graph families with identical depth-one and depth-two objectives}
\label{sec:matched}

For each integer $k\geq1$, we construct two connected bipartite cubic graphs $G_6(k)$ and $G_{10}(k)$, each with $126k$ vertices.

Arrange $9k$ copies of the graph $H_{14}$ from Appendix~\ref{sec:H14} in a ring, labeling the left and right vertices of each copy by $L_i$ and $R_i$. Redirecting the edge $L_0R_0$ in each copy to connect $L_0$ in that copy to $R_0$ in the next copy produces $G_6(k)$. Since the edges $L_iR_i$ and $L_iR_{i+1}$ form a cycle through all vertices of a copy, each copy remains connected after removing $L_0R_0$. By Appendix~\ref{sec:H14}, each copy of $H_{14}$ has girth at least 6, so no cycle of length less than 6 lies inside a copy after removing that edge. Any cycle crossing between copies traverses at least $9k$ connecting edges, whereas each copy still contains the six-cycle $L_1R_1L_0R_3L_2R_2L_1$. Thus $G_6(k)$ has girth 6.

For $G_{10}(k)$, take left and right vertices $L(i,x)$ and $R(i,x)$ with $i\in\{0,1,2\}$ and $x\in\mathbb Z_{21k}$. Join $L(i,x)$ to $R(j,x+s_{ij})$, where
\begin{equation}
 (s_{ij})=\begin{pmatrix}0&0&0\\0&1&5\\0&8&2\end{pmatrix}.
 \label{eq:lift}
\end{equation}
The path $L(0,x)R(0,x)L(1,x)R(1,x+1)L(0,x+1)$ increments the second coordinate by one, so the graph is connected.

Taking the second coordinate modulo 21, the numbers of vertices at distances one through four from any $L(i,0)$ are $3,6,12,24$, matching the cubic tree. These vertices remain distinct modulo $21k$. By translation symmetry and bipartiteness, the graph contains no cycle shorter than 10. Moreover, the ten-cycle
\[
\begin{aligned}
 L(0,0)&\to R(0,0)\to L(1,0)\to R(1,1)\to L(0,1)\\
 &\to R(2,1)\to L(2,-1)\to R(0,-1)\to L(1,-1)\\
 &\to R(1,0)\to L(0,0)
\end{aligned}
\]
lies in $G_{10}(k)$, so $G_{10}(k)$ has girth 10.

Both graphs have tree edge neighborhoods at depths one and two, so Eq.~\eqref{eq:cone} implies that their depth-one and depth-two objectives agree at all angles.

\subsection{Minimum circuit depth and performance rankings}
\label{sec:depthrank}

The four depth-three neighborhood types of $G_6(1)$ are distinguished by the number $n_6(e)$ of six-cycles containing edge $e$. Counting simple paths of length five between the endpoints of $e$ gives edge multiplicities $9,36,72,72$ for $n_6(e)=0,4,6,7$, respectively.

Project the $9k$ copies of $H_{14}$ in $G_6(k)$ onto $G_6(1)$ by reducing the copy index modulo 9. Distinct vertices with the same projection are separated by at least nine connecting edges, whereas any two vertices in the same depth-three neighborhood lie at distance at most seven. Hence every depth-three neighborhood is preserved under the projection, and the proportions of the four edge types equal $(1,4,8,8)/21$ independently of $k$.

The common depth-two optimum satisfies $F_2^\star\in(0.7543,0.756]$. By Table~\ref{tab:angles}, the piecewise rule $S$ selects the angles at $h=0.756$, and the one-bit rule selects $\bm{\theta}_3^{\rm low}$. On $G_6(k)$ we average the four neighborhood types with the proportions above using Eq.~\eqref{eq:outer}, and on $G_{10}(k)$ we evaluate the cubic-tree recursion via Eq.~\eqref{eq:root}. Each entry below is a strict lower bound on the depth-three expected cut fraction, and adding $10^{-8}$ gives the corresponding upper bound.
\par\smallskip
{\centering\footnotesize\setlength{\tabcolsep}{6pt}
\begin{tabular*}{\linewidth}{@{\extracolsep{\fill}}lcc@{}}
\toprule
Depth-three angles & $G_6(k)$ & $G_{10}(k)$\\
\midrule
$\bm{\theta}_3^{\rm low}$ & $0.78030162$ & $0.78315472$\\
$S(F_2^\star)$ & $0.78165815$ & $0.78357798$\\
$\bm{\theta}_3^{(0)}$ & $0.80570903$ & $0.79239842$\\
\bottomrule
\end{tabular*}\par\smallskip}

By Eq.~\eqref{eq:treeaccuracy}, every tree maximizer satisfies
\begin{align}
 F_3\bigl(G_6(k),\bm{\theta}_3^{\rm tree}\bigr)
 &>0.80570903-6\times10^{-6}\notag\\
 &>0.8057 .
 \label{eq:target6}
\end{align}
All depth-three and depth-four neighborhoods of $G_{10}(k)$ are trees, so $F_3^\star\bigl(G_{10}(k)\bigr)=\tau<0.80$. Substituting the depth-four angles in Table~\ref{tab:reference} into Eq.~\eqref{eq:root} gives $F_4^\star\bigl(G_{10}(k)\bigr)>0.8168$. Together with Eq.~\eqref{eq:tree2}, this establishes the minimum circuit depths in Sec.~\ref{sec:target}.

Fixing the cubic-tree depth-two reference angles $\bm{\theta}_2^{(0)}$, averaging the correlation matrices $K$ of the four neighborhood types of $G_6(k)$ with the proportions above, and optimizing the third-layer angles via Eq.~\eqref{eq:minlast} gives
\begin{equation}
 0.771795<H_{G_6(k)}(\bm{\theta}_2^{(0)})<0.771796 .
 \label{eq:ringupper}
\end{equation}
Evaluating the circuit at $(x_3,y_3)=(0.5908,0.1212)$ gives an expected cut fraction strictly above $0.771795$. The upper bound follows from the matrix test in Appendix~\ref{app:response}. Combining Table~\ref{tab:reference} with Eq.~\eqref{eq:allprefix}, every common depth-two maximizer satisfies
\begin{align}
 0.77179&<H_{G_6(k)}(\bm{\theta}_2^\star)<0.77180,\notag\\
 0.77600&<H_{G_{10}(k)}(\bm{\theta}_2^\star)<0.77601 .
 \label{eq:reversal}
\end{align}
\section{Retuning and stability after layer removal}
\label{app:retune_all}

\subsection{Error bounds from truncated reference angles}
\label{app:loss}

Let $G=L_{14}$ or $G\in\mathcal G_{\geq8}$. By Appendix~\ref{app:L}, the depth-three maximizer is unique up to angle symmetries. The symmetries of Appendix~\ref{app:symm} preserve $F_2$ and leave each adjustable angle position unchanged, so for every $S\subseteq\mathcal I$ the constrained optimum $R_G(S\mid\bm{\theta}_2^{\rm tr})$ is independent of the choice of depth-three maximizer.

Let $\bm{\theta}_2^{\rm cut}$ denote the truncated reference angles in Table~\ref{tab:reference}, and set $R_G^0(S)=R_G(S\mid\bm{\theta}_2^{\rm cut})$. By the partial-derivative bounds of Appendix~\ref{app:lip}, in the coordinates $(\gamma_1,4\beta_1,\gamma_2,4\beta_2)$ the sum of the absolute partial derivatives of $F_2$ is at most $\sqrt{13}/2+6/4+5/2+2/4<6.31$.

Choosing the depth-three maximizer representative close to the reference angles and assigning the same values to the angles in $S$ in both truncated circuits, Eq.~\eqref{eq:closeopt} implies that their expected cut fractions differ by at most $6.31\delta_G$. Taking the maximum over the adjustable angles yields
\begin{align}
 |R_G(S)-R_G^0(S)|&\leq\epsilon_G=6.31\delta_G,\notag\\
 \delta_G&=
 \begin{cases}
  3.4\times10^{-8},&G=L_{14},\\
  3\times10^{-7},&G\in\mathcal G_{\geq8}.
 \end{cases}
 \label{eq:subseterror}
\end{align}
Setting $S=\varnothing$ and combining with Table~\ref{tab:reference} gives the truncation losses in Sec.~\ref{sec:bestpositions}. On $\mathcal G_{\geq8}$, this yields $0.716454<R_{G,0}<0.716459$.

\subsection{Optimal retuning positions}
\label{app:retune}

Substituting the fixed angles into the Fourier expansion of $F_2$ leaves bandwidths given by the corresponding components of $(13,3,4,1)$. Since shifting a cost angle by $\pi$ can negate a fixed mixer angle, each adjustable angle must be checked over a full period. Set
\begin{align}
 \phi_j&=b_j\pi+2\arctan t_j,\qquad b_j=0,1,\notag\\
 t_j&=\frac{w_j-1}{w_j+1},\qquad w_j\geq0 .
 \label{eq:fullperiod}
\end{align}
For each of the 14 nonempty proper subsets of $\mathcal I$, we express the difference between $F_2$ and the corresponding upper bound in Table~\ref{tab:trials} as a polynomial in the variables $w_j$ following Appendix~\ref{app:bern}. After clearing positive denominators and subdividing, every coefficient is strictly negative, and the leading coefficients certify the sign as $w_j\to\infty$.

\begin{table*}[!t]
\caption{\label{tab:trials}Optimal retuning positions and expected cut-fraction bounds at the truncated reference angles. Dashes indicate retained angles. Evaluating the listed replacement values yields an expected cut fraction above $l$. Optimizing over the listed positions or over any other $k$ positions yields values below $u$ and $v$, respectively.}
\centering
\small
\setlength{\tabcolsep}{3.5pt}
\renewcommand{\arraystretch}{1.13}
\begin{tabular*}{\linewidth}{@{\extracolsep{\fill}}lcccccccr@{}}
\toprule
Graph & $k$ & $x_1$ & $x_2$ & $y_1$ & $y_2$ & $l$ & $u$ & $v$\\
\midrule
$L_{14}$ & 1 & -- & -- & 0.486 & -- & 0.69411 & 0.69413 & 0.69000\\
$L_{14}$ & 2 & -- & -- & 0.461 & 0.230 & 0.69820 & 0.69822 & 0.69750\\
$L_{14}$ & 3 & 0.257 & -- & 0.433 & 0.220 & 0.70276 & 0.70278 & 0.69990\\
Tree & 1 & -- & -- & -- & 0.329 & 0.74640 & 0.74642 & 0.72300\\
Tree & 2 & -- & -- & 0.587 & 0.295 & 0.75146 & 0.751467 & 0.75143\\
Tree & 3 & -- & 0.465 & 0.619 & 0.308 & 0.753856 & 0.75388 & 0.75335\\
\bottomrule
\end{tabular*}
\end{table*}

The smallest value of $l-v-2\epsilon_G$ in Table~\ref{tab:trials} occurs when retuning two angles on the tree, giving
\begin{align*}
 l-v-2\epsilon_G
 &=0.75146-0.75143-2(1.893\times10^{-6})\\
 &>2.6\times10^{-5}.
\end{align*}
By Eq.~\eqref{eq:subseterror}, for every depth-three maximizer, the set $S_k$ in Eq.~\eqref{eq:order} is the unique optimal set of $k$ retuning positions, and $l-\epsilon_G<R_{G,k}<u+\epsilon_G$. Combining with Table~\ref{tab:reference} establishes Table~\ref{tab:repair} and Proposition~\ref{prop:retune}. For a symmetry-equivalent depth-three maximizer, the replacement angles transform under the same symmetry.

By Eq.~\eqref{eq:recover}, retuning the two mixer angles recovers a fraction $(R_{G,2}-R_{G,0})/(R_{G,4}-R_{G,0})$ of the recoverable loss. Substituting the bounds in Tables~\ref{tab:reference} and~\ref{tab:trials} gives about $56\%$ on $L_{14}$ and $89\%$ on $\mathcal G_{\geq8}$.

Let an edge $e$ belong to $t\in\{0,1,2\}$ triangles. By the depth-one QAOA cut-probability formula~\cite{Wang},
\begin{align*}
 q_e={}&\frac12+\frac12\sin4\beta_1\sin\gamma_1\cos^2\gamma_1\\
 &-\frac14\sin^2(2\beta_1)\cos^{4-2t}\gamma_1
 \bigl[1-\cos^t(2\gamma_1)\bigr].
\end{align*}
The last term is nonpositive, and $\max_{|x|\leq1}|x|(1-x^2)=2/(3\sqrt3)$, so $F_1^\star(G)\leq\tfrac12+1/(3\sqrt3)<0.693$.

\subsection{Circuit construction for \texorpdfstring{Proposition~\ref{prop:equal}}{Proposition 2}}
\label{app:equalproof}

\begin{table*}[!t]
\caption{\label{tab:examples}Fixed coordinates and post-truncation retuning values for the four circuits of Proposition~\ref{prop:equal}. Primed coordinates denote replacement values, and dashes indicate retained angles.}
\centering
\small
\setlength{\tabcolsep}{4pt}
\renewcommand{\arraystretch}{1.10}
\begin{tabular*}{.92\linewidth}{@{\extracolsep{\fill}}cccccccc@{}}
\toprule
$k$ & $x_1$ & $y_1$ & $x_2$ & $x'_1$ & $y'_1$ & $x'_2$ & $y'_2$\\
\midrule
1 & 0.222 & 0.684 & 0.437 & -- & -- & -- & 0.325\\
2 & 0.214 & 0.697 & 0.422 & -- & 0.59 & -- & 0.30\\
3 & 0.204 & 0.703 & 0.413 & -- & 0.62 & 0.46 & 0.31\\
4 & 0.189 & 0.740 & 0.407 & 0.25 & 0.62 & 0.48 & 0.30\\
\bottomrule
\end{tabular*}
\end{table*}

For each of the four triples $(x_1,y_1,x_2)$ in Table~\ref{tab:examples}, set $y_2=u$, $x_3=0.49$, and $y_3=v$, and denote the resulting depth-two and depth-three expected cut fractions by $p(u)$ and $q(u,v)$. Take $L=0.483$ and $U=0.520$, so that $J=[\arctan L,\arctan U]$ in Sec.~\ref{sec:equal}.

Propagating the edge cut observable backward to the second mixer involves at most six spins. Since each single-spin rotation operator is proportional to $I-\ii uX$, clearing the denominator $(1+u^2)^6$ leaves a polynomial of degree at most 12 in $u$. Setting $z=(u-L)/(U-L)$, we write its Bernstein expansion as
\begin{equation}
 (1+u^2)^6\bigl[q(u,0.24)-0.7898\bigr]
 =\sum_{i=0}^{12}B_i\binom{12}{i}z^i(1-z)^{12-i}.
 \label{eq:equalbern}
\end{equation}
Evaluating Eq.~\eqref{eq:root} in exact rational arithmetic at $z=j/12$ for $j=0,\ldots,12$ and interpolating shows that all four circuits satisfy
\[
 p(U)<0.710,\qquad p(L)>0.7165,\qquad \min_i B_i>10^{-4}.
\]
Hence $q(u,0.24)>0.7898$ for every $u\in[L,U]$.

When $\beta_2$ is fixed at either endpoint of $J$, the method of Appendix~\ref{app:retune} bounds the expected cut fraction below $0.730$ even after optimizing the remaining three angles. With the other angles fixed, the double commutator of the mixer Hamiltonian with the edge cut observable gives $|\partial_{\beta_2}^2F_2|\leq8$. Using $\arctan U-\arctan L\leq U-L$ and the linear interpolation error bound yields, for every $\beta_2\in J$,
\begin{equation}
 F_2<0.730+(U-L)^2<0.732 .
 \label{eq:fixedbeta2}
\end{equation}

Changing $y_2$ alone to $0.325$ gives $F_2>0.73727$ for all four circuits. Combined with Eq.~\eqref{eq:fixedbeta2}, every optimal nonempty set of retuning positions includes $\beta_2$.

For $k=2,3,4$, checking all subsets of $k-1$ angles containing $\beta_2$ by the method of Appendix~\ref{app:retune} bounds $R_{G,k-1}\bigl(\bm{\theta}_2^{(k)}\bigr)$ above by $0.746465$, $0.749775$, and $0.749965$, respectively. For $k=1$, $R_{G,0}\bigl(\bm{\theta}_2^{(1)}\bigr)=s\leq0.7165$. Substituting the replacement values in Table~\ref{tab:examples} yields the feasible lower bounds in Table~\ref{tab:same}.

\subsection{Stability of the minimum number of changes}
\label{app:stability}

By the uniqueness of the depth-three maximizer in Appendix~\ref{app:L} and compactness of the angle domain, as $r$ approaches $F_3^\star(G)$ one may choose symmetry-equivalent angles converging to a depth-three maximizer. The maximum in Eq.~\eqref{eq:recoverk} is taken over a compact set, so $R_{G,j}(\bm{\theta}_2)$ is continuous. Consequently, whenever $R_{G,j-1}<b<R_{G,j}$, we have $N_G(\bm{\theta}_2,b)=j$ for all sufficiently small depth-three deficits.

For $G\in\mathcal G_{\geq8}$, suppose the tangent coordinates of the retained angles satisfy
\begin{align}
 0.207&\leq x_1\leq0.222,& 0.680&\leq y_1\leq0.720,\notag\\
 0.414&\leq x_2\leq0.430,& 0.480&\leq y_2\leq0.510 .
 \label{eq:retunebox}
\end{align}
For each bounded coordinate $t\in[l,h]$, set $t=(l+hw)/(1+w)$ with $w\geq0$. Applying Appendix~\ref{app:retune} across the entire box~\eqref{eq:retunebox} shows that optimizing any single angle yields $F_2<0.750$, whereas setting $y_1=0.587$ and $y_2=0.295$ yields $F_2>0.750$.

Applying the matrix test of Appendix~\ref{app:round} across all 64 charts and subdividing shows that all subregions where $F_3>0.79235$ is not ruled out lie in the chart of the tree maximizer. By the monotonicity of $\cot2\beta=(1-y^2)/(2y)$ for $y>0$, up to angle symmetries the first four angles in every such subregion satisfy Eq.~\eqref{eq:retunebox}. Thus, for $r>0.79235$, the minimum number of angle changes required to reach $0.750$ is two.

Suppose each retained angle differs from the truncated reference angles, and each replacement angle differs from the values listed in Table~\ref{tab:trials}, by at most $0.01$ rad. For a tangent coordinate $z$, set $\rho=0.005$ for cost angles and $\rho=0.01$ for mixer angles. Because $|\tan t|\leq a=\rho/(1-\rho^2/2)$ for $|t|\leq\rho$, the perturbed coordinate lies in
\begin{equation}
 \left[\frac{z-a}{1+az},\frac{z+a}{1-az}\right].
 \label{eq:tanshift}
\end{equation}
On $\mathcal G_{\geq8}$, the retained angles still satisfy Eq.~\eqref{eq:retunebox}, and retuning the two mixer angles according to Table~\ref{tab:trials} still gives $F_2>0.750$ after accounting for replacement-angle errors. On $L_{14}$, optimizing any two angles gives $F_2<0.700$, while retuning the three angles in Table~\ref{tab:trials} still gives $F_2>0.700$. All of these bounds follow across the full error intervals by the method of Appendix~\ref{app:retune}.
\section{Square-root scaling near critical targets}
\label{app:spread}

\begin{figure*}[t]
 \centering
 \includegraphics[width=.986\textwidth]{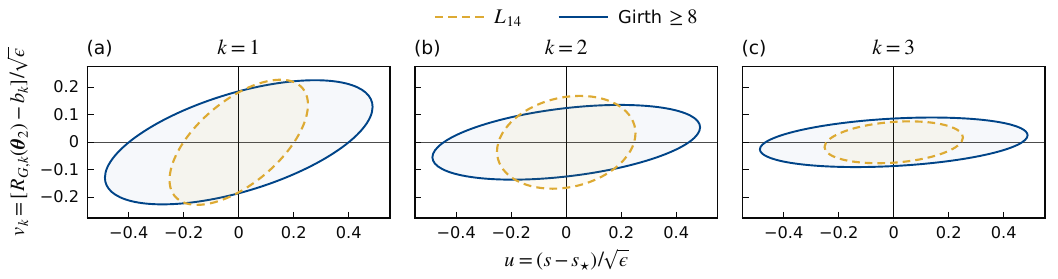}
 \caption{\label{fig:regions}Limiting attainable regions of $(u,v_k)$ in Eq.~\eqref{eq:spread} as the depth-three deficit $\epsilon\to0^+$. Panels (a)--(c) correspond to retuning $k=1,2,3$ angles, respectively. Dashed gold and solid dark blue curves bound the regions for $L_{14}$ and $\mathcal G_{\geq8}$, respectively. The vertical line $u=0$ fixes the expected cut fraction after truncation at $s=s_\star$. Each vertical slice $[-\kappa_k,\kappa_k]$ then straddles the horizontal line $v_k=0$ corresponding to the critical target.}
\end{figure*}

Let $G=L_{14}$ or $G\in\mathcal G_{\geq8}$, and write $b_j=R_{G,j}$ for $j=0,\ldots,4$ with $s_\star=b_0$. Following the notation of Sec.~\ref{sec:equal}, for depth-three deficit $\epsilon=F_3^\star(G)-r>0$ and $k\in\{1,2,3\}$, normalize the deviations of the truncated and retuned expected cut fractions by $\sqrt{\epsilon}$,
\begin{equation}
 u=\frac{s-s_\star}{\sqrt{\epsilon}},\qquad
 v_k=\frac{R_{G,k}(\bm{\theta}_2)-b_k}{\sqrt{\epsilon}} .
 \label{eq:spread}
\end{equation}

\begin{proposition}[Limiting ellipse]\label{prop:spread}
There exist positive constants $a$, $\lambda_k$, and $\kappa_k$ for $L_{14}$ and for $\mathcal G_{\geq8}$, with all graphs in $\mathcal G_{\geq8}$ sharing the same constants. As $\epsilon\to0^+$, the attainable region of $(u,v_k)$ at fixed deficit $\epsilon$ converges in Hausdorff distance to the filled ellipse
\begin{equation}
 \frac{u^2}{a^2}+\frac{(v_k-\lambda_k u)^2}{\kappa_k^2}\leq1 .
 \label{eq:ellipse}
\end{equation}
For fixed $|u|<a$ and all sufficiently small $\epsilon>0$, the attainable values of $v_k$ form a closed interval with endpoints
\begin{equation}
 v_k^\pm=\lambda_k u\pm\kappa_k\sqrt{1-u^2/a^2}+O(\sqrt{\epsilon}) .
 \label{eq:rootlaw}
\end{equation}
\end{proposition}

The coefficients of the ellipses in Fig.~\ref{fig:regions} are defined by Eq.~\eqref{eq:project} and listed in Table~\ref{tab:ellipse}. Setting $u=0$ fixes $s=s_\star$. By Eq.~\eqref{eq:rootlaw}, the attainable interval for $R_{G,k}(\bm{\theta}_2)$ has endpoints $b_k\pm\kappa_k\sqrt{\epsilon}+O(\epsilon)$ and width
\begin{equation}
 2\kappa_k\sqrt{\epsilon}+O(\epsilon).
 \label{eq:width}
\end{equation}
Since $\kappa_k>0$, this interval straddles $b_k$ for all sufficiently small $\epsilon>0$. By Proposition~\ref{prop:retune} and the continuity argument in Appendix~\ref{app:stability}, we also have
\[
 R_{G,k-1}(\bm{\theta}_2)<b_k<R_{G,k+1}(\bm{\theta}_2).
\]
Consequently, two circuits sharing the same $r$ and $s$ can require $k$ and $k+1$ angle changes, respectively, to reach the critical target $b_k$.

\subsection{Smoothness of the retuned optimum}
\label{app:smooth}

In the coordinates $\phi$ of Eq.~\eqref{eq:phi}, write $P=F_2(G,\bm{\theta}_2)$, $Q=F_3(G,\bm{\theta}_3)$, and $M=F_3^\star(G)$. By Appendices~\ref{app:loss} and~\ref{app:stability}, for sufficiently small depth-three deficits it suffices to work near the maximizer $\phi^\star$ in Appendix~\ref{app:L}. By the strict gaps in Proposition~\ref{prop:retune} and continuity, the optimal set of retuning positions remains $S_k$.

Let $P_k(\phi,z)$ denote the depth-two expected cut fraction obtained by replacing the components of $\phi$ in $S_k$ with $z$. By Eq.~\eqref{eq:order}, whenever a cost angle $\gamma_j$ is adjustable, all retained mixer angles from layer $j$ onward are also adjustable. Each adjustable cost angle may therefore be reduced modulo $\pi$, while each $4\beta_j$ is taken modulo $2\pi$.

Take the approximation $\bar\phi$ from Appendix~\ref{app:coefficients}, whose retained coordinates have maximum error below $3\times10^{-11}$. Let $z^\star$ be any maximizer of $P_k(\phi^\star,z)$, and let $\bar z$ denote the corresponding angles in the verification data with rational tangent coordinates. By the partial-derivative bound in Appendix~\ref{app:loss},
\begin{align}
 P_k(\bar\phi,z^\star)
 &\geq P_k(\bar\phi,\bar z)-2(6.31)(3\times10^{-11})\notag\\
 &>P_k(\bar\phi,\bar z)-4\times10^{-10}.
 \label{eq:nearlevel}
\end{align}
Applying the method of Appendix~\ref{app:retune} over the reduced angle domain shows that for every angle vector $z$ satisfying the lower bound in Eq.~\eqref{eq:nearlevel}, each $z_j$ lies in the same coordinate branch as $\bar z_j$, so $z_j=\eta_j\pi+2\arctan t_j$ and $\bar z_j=\eta_j\pi+2\arctan\bar t_j$ with $\eta_j\in\{0,1\}$. From $|t_j-\bar t_j|\leq1/10000$, we obtain $\|z-\bar z\|_\infty\leq1/5000$.

At $(\bar\phi,\bar z)$, the Hessian $H_z$ with respect to the adjustable angles is negative definite and satisfies $\|H_z^{-1}\|_\infty<16$. By the third-derivative bound in Appendix~\ref{app:coefficients}, throughout this region $\nabla_z^2 P_k(\phi^\star,z)$ differs from $H_z$ by at most $200/5000=0.04$ in maximum row-sum norm. Since $16\times0.04<1$, this Hessian remains negative definite and the maximizer is unique. By the implicit function theorem, compactness, and uniqueness, the optimal angles $z^\star$ vary smoothly with $\phi$ near $\phi^\star$.

Set $g_0=\nabla P(\phi^\star)$. By the stationarity condition $\nabla_z P_k(\phi^\star,z^\star)=0$ and the chain rule, the gradient of the retuned optimum at $\phi^\star$ is $g_k=\nabla_\phi P_k(\phi^\star,z^\star)$, whose components on $S_k$ and on the last two coordinates vanish.

\subsection{Attainable region at fixed depth-three deficit}

By Appendix~\ref{app:L}, the matrix $A=-\nabla^2Q(\phi^\star)$ is positive definite. Define
\begin{align}
 \langle x,y\rangle_*&=2x^{\mathsf T}A^{-1}y,&
 a^2&=\langle g_0,g_0\rangle_*,\notag\\
 c_k^2&=\langle g_k,g_k\rangle_*,&
 \lambda_k&=\frac{\langle g_0,g_k\rangle_*}{a^2},\notag\\
 \kappa_k^2&=c_k^2-\lambda_k^2 a^2 .
 \label{eq:project}
\end{align}
For $0<\epsilon<\Delta_G$, the conditions $Q=M-\epsilon$ and $Q\geq M-\epsilon$ yield the same attainable region of $(P,R_{G,k})$. Indeed, starting from any point satisfying the latter condition and continuously reducing $\beta_3$ to zero leaves both $P$ and $R_{G,k}$ unchanged while bringing $Q$ to $P\leq F_2^\star(G)<M-\epsilon$, so $Q=M-\epsilon$ is attained along the path.

By Eq.~\eqref{eq:project} and Table~\ref{tab:ellipse}, $a>0$ and $\kappa_k>0$. The vectors $e_1=g_0/a$ and $e_2=(g_k-\lambda_k g_0)/\kappa_k$ are orthonormal with respect to $\langle\cdot,\cdot\rangle_*$. Extend them to an orthonormal basis $e_1,\ldots,e_6$ for this inner product. Setting $x=\phi-\phi^\star$, introduce local coordinates
\begin{align}
 y_1&=\frac{P-s_\star}{a},\notag\\
 y_2&=\frac{R_{G,k}(\bm{\theta}_2)-b_k-\lambda_k(P-s_\star)}{\kappa_k},\notag\\
 y_j&=e_j^{\mathsf T}x,\qquad j=3,\ldots,6 .
 \label{eq:chartP}
\end{align}
The Jacobian of this map at the origin has rows $e_j^{\mathsf T}$ and is therefore invertible. Since $\sum_j(e_j^{\mathsf T}x)^2=x^{\mathsf T}Ax/2$, we obtain
\begin{equation}
 M-Q=\|y\|^2+O(\|y\|^3).
 \label{eq:projectexp}
\end{equation}
Near the origin, $M-Q$ is strictly convex. Let $\Omega_\epsilon$ consist of all $w=y/\sqrt{\epsilon}$ for which $y$ lies in this neighborhood and satisfies $Q\geq M-\epsilon$. For sufficiently small $\epsilon$, $\Omega_\epsilon$ is compact and convex, accounts for all attainable pairs $(u,v_k)$, and by Eq.~\eqref{eq:projectexp} satisfies
\begin{equation}
 B_{1-C\sqrt{\epsilon}}\subseteq\Omega_\epsilon\subseteq B_{1+C\sqrt{\epsilon}},
 \label{eq:sandwich}
\end{equation}
where $B_t=\{w:\|w\|^2\leq t\}$ and $C>0$ is a constant. By Eqs.~\eqref{eq:spread} and~\eqref{eq:chartP},
\[
 w_1=\frac{u}{a},\qquad w_2=\frac{v_k-\lambda_k u}{\kappa_k}.
\]
Projecting Eq.~\eqref{eq:sandwich} onto the first two coordinates shows that the attainable region of $(u,v_k)$ converges in Hausdorff distance to the filled ellipse in Eq.~\eqref{eq:ellipse}.

\subsection{Attainable interval at fixed truncated cut fraction}

For fixed $|u|<a$, we have $w_1=u/a$. Because $\Omega_\epsilon$ is compact and convex, the attainable values of $w_2$ form a closed interval. Both balls in Eq.~\eqref{eq:sandwich} intersect the slice $w_1=u/a$ in balls of radius
\[
 \sqrt{1-u^2/a^2}+O(\sqrt{\epsilon}).
\]
Since $v_k=\lambda_k u+\kappa_k w_2$, this proves Eq.~\eqref{eq:rootlaw}, with an error term uniform over every compact subinterval of $(-a,a)$. \qedherep

\subsection{Coefficients of the limiting ellipses}
\label{app:coefficients}

\begin{table}[tbp]
\caption{\label{tab:ellipse}Coefficients of the limiting ellipses in Fig.~\ref{fig:regions}, each accurate to within $5\times10^{-5}$. Here $a$ and $c_k$ are the half-widths of the projections onto the horizontal and vertical axes, respectively, and $\kappa_k$ is the half-width of the vertical slice at $u=0$.}
\centering
\footnotesize
\setlength{\tabcolsep}{1.6pt}
\renewcommand{\arraystretch}{1.08}
\begin{tabular*}{\linewidth}{@{\extracolsep{\fill}}lcccccc@{}}
\toprule
Graph & $k$ & $S_k$ & $a$ & $\lambda_k$ & $\kappa_k$ & $c_k$\\
\midrule
$L_{14}$ & 1 & $\beta_1$ & 0.25176 & 0.54312 & 0.18185 & 0.22752\\
 & 2 & $\beta_1,\beta_2$ & 0.25176 & 0.13276 & 0.16541 & 0.16875\\
 & 3 & $\beta_1,\beta_2,\gamma_1$ & 0.25176 & 0.06871 & 0.07414 & 0.07613\\
\midrule
Tree & 1 & $\beta_2$ & 0.48666 & 0.26457 & 0.18538 & 0.22571\\
 & 2 & $\beta_2,\beta_1$ & 0.48666 & 0.11205 & 0.12446 & 0.13588\\
 & 3 & $\beta_2,\beta_1,\gamma_2$ & 0.48666 & 0.05246 & 0.08640 & 0.09009\\
\bottomrule
\end{tabular*}
\end{table}

Following the notation of Appendix~\ref{app:localize}, set $\phi_{\rm ref}=\phi_L$ for $G=L_{14}$ and $\phi_{\rm ref}=\phi_0$ for $G\in\mathcal G_{\geq8}$, and write $H=\nabla^2Q(\phi_{\rm ref})$, $T=\nabla^3Q(\phi_{\rm ref})$, and $d=-H^{-1}\nabla Q(\phi_{\rm ref})$. By Taylor expansion of the stationarity equation together with the higher-derivative bounds in Appendix~\ref{app:L} and $\delta_G$ in Eq.~\eqref{eq:subseterror},
\[
 \|\phi^\star-\phi_{\rm ref}-d\|_\infty
 \leq\|H^{-1}\|_\infty(6\delta_G^2+34000\delta_G^3/6)<2.2\times10^{-11}.
\]
For each coordinate $\phi_j=n\arctan t$, with $n=2$ for cost angles and $n=4$ for mixer angles, we replace $t$ by $(t+d_j/n)/(1-td_j/n)$ and round to 12 decimal places. Since $\|d\|_\infty<\delta_G$, the additional angular error is below $\delta_G^3+2\times10^{-12}$, so the resulting $\bar\phi$ satisfies $\|\bar\phi-\phi^\star\|_\infty<3\times10^{-11}$.

In all six cases of Table~\ref{tab:ellipse}, we have $\|\nabla_z P_k(\bar\phi,\bar z)\|_\infty<10^{-10}$. Differentiating the Fourier expansion of $P$ yields the Hessian bounds used in Appendix~\ref{app:smooth} together with the third-derivative bound
\[
 \max_i\sum_\nu|\widehat P_\nu|\,|\nu_i|\,\|\nu\|_1^2<200 .
\]
Throughout the region of Appendix~\ref{app:smooth}, the full Hessian has norm below $3$. Integrating the Hessian with respect to the adjustable angles along the segment between $\bar z$ and $z^\star$ gives
\[
 \|z^\star-\bar z\|_\infty
 \leq\frac{16(10^{-10}+3\cdot3\times10^{-11})}{1-16(0.04)}<10^{-8}.
\]

Let $A_0$ be obtained by rounding each entry of $-H-T[d]$ to 12 decimal places. By the third- and fourth-derivative bounds of Appendix~\ref{app:L},
\[
 \|A-A_0\|_\infty
 \leq12(2.2\times10^{-11})+17000\delta_G^2+3\times10^{-12}<2\times10^{-9}.
\]
The matrix $A_0$ is positive definite with $\|A_0^{-1}\|_\infty<41$, so replacing $A^{-1}$ by $A_0^{-1}$ changes the quadratic form by a relative error below $2\times10^{-7}$. By the derivative bounds above, each component of $g_0$ and $g_k$ has error below $3\times10^{-8}$. Each vector has at most four nonzero components, so in the norm induced by $2A_0^{-1}$ both gradient errors are below $6\times10^{-7}$. The approximate gradients have norms below $0.49$, so the Cauchy--Schwarz inequality bounds the error in each of the three inner products in Eq.~\eqref{eq:project} below $10^{-6}$, yielding Table~\ref{tab:ellipse}.

\begin{thebibliography}{52}%
\makeatletter
\providecommand \@ifxundefined [1]{%
 \@ifx{#1\undefined}
}%
\providecommand \@ifnum [1]{%
 \ifnum #1\expandafter \@firstoftwo
 \else \expandafter \@secondoftwo
 \fi
}%
\providecommand \@ifx [1]{%
 \ifx #1\expandafter \@firstoftwo
 \else \expandafter \@secondoftwo
 \fi
}%
\providecommand \natexlab [1]{#1}%
\providecommand \enquote  [1]{``#1''}%
\providecommand \bibnamefont  [1]{#1}%
\providecommand \bibfnamefont [1]{#1}%
\providecommand \citenamefont [1]{#1}%
\providecommand \href@noop [0]{\@secondoftwo}%
\providecommand \href [0]{\begingroup \@sanitize@url \@href}%
\providecommand \@href[1]{\@@startlink{#1}\@@href}%
\providecommand \@@href[1]{\endgroup#1\@@endlink}%
\providecommand \@sanitize@url [0]{\catcode `\\12\catcode `\$12\catcode
  `\&12\catcode `\#12\catcode `\^12\catcode `\_12\catcode `\%12\relax}%
\providecommand \@@startlink[1]{}%
\providecommand \@@endlink[0]{}%
\providecommand \url  [0]{\begingroup\@sanitize@url \@url }%
\providecommand \@url [1]{\endgroup\@href {#1}{\urlprefix }}%
\providecommand \urlprefix  [0]{URL }%
\providecommand \Eprint [0]{\href }%
\providecommand \doibase [0]{https://doi.org/}%
\providecommand \selectlanguage [0]{\@gobble}%
\providecommand \bibinfo  [0]{\@secondoftwo}%
\providecommand \bibfield  [0]{\@secondoftwo}%
\providecommand \translation [1]{[#1]}%
\providecommand \BibitemOpen [0]{}%
\providecommand \bibitemStop [0]{}%
\providecommand \bibitemNoStop [0]{.\EOS\space}%
\providecommand \EOS [0]{\spacefactor3000\relax}%
\providecommand \BibitemShut  [1]{\csname bibitem#1\endcsname}%
\let\auto@bib@innerbib\@empty
\bibitem [{\citenamefont {Cerezo}\ \emph {et~al.}(2021)\citenamefont {Cerezo},
  \citenamefont {Arrasmith}, \citenamefont {Babbush}, \citenamefont {Benjamin},
  \citenamefont {Endo}, \citenamefont {Fujii}, \citenamefont {McClean},
  \citenamefont {Mitarai}, \citenamefont {Yuan}, \citenamefont {Cincio},\ and\
  \citenamefont {Coles}}]{Cerezo}%
  \BibitemOpen
  \bibfield  {author} {\bibinfo {author} {\bibfnamefont {M.}~\bibnamefont
  {Cerezo}}, \bibinfo {author} {\bibfnamefont {A.}~\bibnamefont {Arrasmith}},
  \bibinfo {author} {\bibfnamefont {R.}~\bibnamefont {Babbush}}, \bibinfo
  {author} {\bibfnamefont {S.~C.}\ \bibnamefont {Benjamin}}, \bibinfo {author}
  {\bibfnamefont {S.}~\bibnamefont {Endo}}, \bibinfo {author} {\bibfnamefont
  {K.}~\bibnamefont {Fujii}}, \bibinfo {author} {\bibfnamefont {J.~R.}\
  \bibnamefont {McClean}}, \bibinfo {author} {\bibfnamefont {K.}~\bibnamefont
  {Mitarai}}, \bibinfo {author} {\bibfnamefont {X.}~\bibnamefont {Yuan}},
  \bibinfo {author} {\bibfnamefont {L.}~\bibnamefont {Cincio}},\ and\ \bibinfo
  {author} {\bibfnamefont {P.~J.}\ \bibnamefont {Coles}},\ }\bibfield  {title}
  {\bibinfo {title} {Variational quantum algorithms},\ }\href
  {https://doi.org/10.1038/s42254-021-00348-9} {\bibfield  {journal} {\bibinfo
  {journal} {Nat. Rev. Phys.}\ }\textbf {\bibinfo {volume} {3}},\ \bibinfo
  {pages} {625} (\bibinfo {year} {2021})}\BibitemShut {NoStop}%
\bibitem [{\citenamefont {Blekos}\ \emph {et~al.}(2024)\citenamefont {Blekos},
  \citenamefont {Brand}, \citenamefont {Ceschini}, \citenamefont {Chou},
  \citenamefont {Li}, \citenamefont {Pandya},\ and\ \citenamefont
  {Summer}}]{Blekos}%
  \BibitemOpen
  \bibfield  {author} {\bibinfo {author} {\bibfnamefont {K.}~\bibnamefont
  {Blekos}}, \bibinfo {author} {\bibfnamefont {D.}~\bibnamefont {Brand}},
  \bibinfo {author} {\bibfnamefont {A.}~\bibnamefont {Ceschini}}, \bibinfo
  {author} {\bibfnamefont {C.-H.}\ \bibnamefont {Chou}}, \bibinfo {author}
  {\bibfnamefont {R.-H.}\ \bibnamefont {Li}}, \bibinfo {author} {\bibfnamefont
  {K.}~\bibnamefont {Pandya}},\ and\ \bibinfo {author} {\bibfnamefont
  {A.}~\bibnamefont {Summer}},\ }\bibfield  {title} {\bibinfo {title} {A review
  on {Quantum Approximate Optimization Algorithm} and its variants},\ }\href
  {https://doi.org/10.1016/j.physrep.2024.03.002} {\bibfield  {journal}
  {\bibinfo  {journal} {Phys. Rep.}\ }\textbf {\bibinfo {volume} {1068}},\
  \bibinfo {pages} {1} (\bibinfo {year} {2024})}\BibitemShut {NoStop}%
\bibitem [{\citenamefont {Shaydulin}\ \emph {et~al.}(2024)\citenamefont
  {Shaydulin} \emph {et~al.}}]{ShaydulinLABS}%
  \BibitemOpen
  \bibfield  {author} {\bibinfo {author} {\bibfnamefont {R.}~\bibnamefont
  {Shaydulin}} \emph {et~al.},\ }\bibfield  {title} {\bibinfo {title} {Evidence
  of scaling advantage for the quantum approximate optimization algorithm on a
  classically intractable problem},\ }\href
  {https://doi.org/10.1126/sciadv.adm6761} {\bibfield  {journal} {\bibinfo
  {journal} {Sci. Adv.}\ }\textbf {\bibinfo {volume} {10}},\ \bibinfo {pages}
  {eadm6761} (\bibinfo {year} {2024})}\BibitemShut {NoStop}%
\bibitem [{\citenamefont {Boulebnane}\ and\ \citenamefont
  {Montanaro}(2024)}]{BoulebnaneSAT}%
  \BibitemOpen
  \bibfield  {author} {\bibinfo {author} {\bibfnamefont {S.}~\bibnamefont
  {Boulebnane}}\ and\ \bibinfo {author} {\bibfnamefont {A.}~\bibnamefont
  {Montanaro}},\ }\bibfield  {title} {\bibinfo {title} {Solving {Boolean}
  satisfiability problems with the quantum approximate optimization
  algorithm},\ }\href {https://doi.org/10.1103/PRXQuantum.5.030348} {\bibfield
  {journal} {\bibinfo  {journal} {PRX Quantum}\ }\textbf {\bibinfo {volume}
  {5}},\ \bibinfo {pages} {030348} (\bibinfo {year} {2024})}\BibitemShut
  {NoStop}%
\bibitem [{\citenamefont {Farhi}\ \emph {et~al.}(2014)\citenamefont {Farhi},
  \citenamefont {Goldstone},\ and\ \citenamefont {Gutmann}}]{Farhi}%
  \BibitemOpen
  \bibfield  {author} {\bibinfo {author} {\bibfnamefont {E.}~\bibnamefont
  {Farhi}}, \bibinfo {author} {\bibfnamefont {J.}~\bibnamefont {Goldstone}},\
  and\ \bibinfo {author} {\bibfnamefont {S.}~\bibnamefont {Gutmann}},\
  }\href@noop {} {\bibinfo {title} {A quantum approximate optimization
  algorithm}} (\bibinfo {year} {2014}),\ \Eprint
  {https://arxiv.org/abs/1411.4028} {arXiv:1411.4028} \BibitemShut {NoStop}%
\bibitem [{\citenamefont {Harrigan}\ \emph {et~al.}(2021)\citenamefont
  {Harrigan} \emph {et~al.}}]{Harrigan}%
  \BibitemOpen
  \bibfield  {author} {\bibinfo {author} {\bibfnamefont {M.~P.}\ \bibnamefont
  {Harrigan}} \emph {et~al.},\ }\bibfield  {title} {\bibinfo {title} {Quantum
  approximate optimization of non-planar graph problems on a planar
  superconducting processor},\ }\href
  {https://doi.org/10.1038/s41567-020-01105-y} {\bibfield  {journal} {\bibinfo
  {journal} {Nat. Phys.}\ }\textbf {\bibinfo {volume} {17}},\ \bibinfo {pages}
  {332} (\bibinfo {year} {2021})}\BibitemShut {NoStop}%
\bibitem [{\citenamefont {He}\ \emph {et~al.}(2025)\citenamefont {He},
  \citenamefont {Amaro}, \citenamefont {Shaydulin},\ and\ \citenamefont
  {Pistoia}}]{HeIceberg}%
  \BibitemOpen
  \bibfield  {author} {\bibinfo {author} {\bibfnamefont {Z.}~\bibnamefont
  {He}}, \bibinfo {author} {\bibfnamefont {D.}~\bibnamefont {Amaro}}, \bibinfo
  {author} {\bibfnamefont {R.}~\bibnamefont {Shaydulin}},\ and\ \bibinfo
  {author} {\bibfnamefont {M.}~\bibnamefont {Pistoia}},\ }\bibfield  {title}
  {\bibinfo {title} {Performance of quantum approximate optimization with
  quantum error detection},\ }\href
  {https://doi.org/10.1038/s42005-025-02136-8} {\bibfield  {journal} {\bibinfo
  {journal} {Commun. Phys.}\ }\textbf {\bibinfo {volume} {8}},\ \bibinfo
  {pages} {217} (\bibinfo {year} {2025})}\BibitemShut {NoStop}%
\bibitem [{\citenamefont {Boy}\ and\ \citenamefont {Wales}(2024)}]{Landscape}%
  \BibitemOpen
  \bibfield  {author} {\bibinfo {author} {\bibfnamefont {C.}~\bibnamefont
  {Boy}}\ and\ \bibinfo {author} {\bibfnamefont {D.~J.}\ \bibnamefont
  {Wales}},\ }\bibfield  {title} {\bibinfo {title} {Energy landscapes for the
  quantum approximate optimization algorithm},\ }\href
  {https://doi.org/10.1103/PhysRevA.109.062602} {\bibfield  {journal} {\bibinfo
   {journal} {Phys. Rev. A}\ }\textbf {\bibinfo {volume} {109}},\ \bibinfo
  {pages} {062602} (\bibinfo {year} {2024})}\BibitemShut {NoStop}%
\bibitem [{\citenamefont {Saavedra-Pino}\ \emph {et~al.}(2026)\citenamefont
  {Saavedra-Pino}, \citenamefont {Quispe-Mendiz{\'a}bal}, \citenamefont
  {Alvarado~Barrios}, \citenamefont {Solano}, \citenamefont {Retamal},\ and\
  \citenamefont {Albarr{\'a}n-Arriagada}}]{Saavedra}%
  \BibitemOpen
  \bibfield  {author} {\bibinfo {author} {\bibfnamefont {S.}~\bibnamefont
  {Saavedra-Pino}}, \bibinfo {author} {\bibfnamefont {R.}~\bibnamefont
  {Quispe-Mendiz{\'a}bal}}, \bibinfo {author} {\bibfnamefont {G.}~\bibnamefont
  {Alvarado~Barrios}}, \bibinfo {author} {\bibfnamefont {E.}~\bibnamefont
  {Solano}}, \bibinfo {author} {\bibfnamefont {J.~C.}\ \bibnamefont
  {Retamal}},\ and\ \bibinfo {author} {\bibfnamefont {F.}~\bibnamefont
  {Albarr{\'a}n-Arriagada}},\ }\bibfield  {title} {\bibinfo {title} {Quantum
  approximate optimization algorithm with fixed number of parameters},\ }\href
  {https://doi.org/10.1140/epjqt/s40507-026-00548-1} {\bibfield  {journal}
  {\bibinfo  {journal} {EPJ Quantum Technol.}\ }\textbf {\bibinfo {volume}
  {13}},\ \bibinfo {pages} {115} (\bibinfo {year} {2026})}\BibitemShut
  {NoStop}%
\bibitem [{\citenamefont {Streif}\ and\ \citenamefont {Leib}(2020)}]{Streif}%
  \BibitemOpen
  \bibfield  {author} {\bibinfo {author} {\bibfnamefont {M.}~\bibnamefont
  {Streif}}\ and\ \bibinfo {author} {\bibfnamefont {M.}~\bibnamefont {Leib}},\
  }\bibfield  {title} {\bibinfo {title} {Training the quantum approximate
  optimization algorithm without access to a quantum processing unit},\ }\href
  {https://doi.org/10.1088/2058-9565/ab8c2b} {\bibfield  {journal} {\bibinfo
  {journal} {Quantum Sci. Technol.}\ }\textbf {\bibinfo {volume} {5}},\
  \bibinfo {pages} {034008} (\bibinfo {year} {2020})}\BibitemShut {NoStop}%
\bibitem [{\citenamefont {Wurtz}\ and\ \citenamefont
  {Lykov}(2021)}]{WurtzLykov}%
  \BibitemOpen
  \bibfield  {author} {\bibinfo {author} {\bibfnamefont {J.}~\bibnamefont
  {Wurtz}}\ and\ \bibinfo {author} {\bibfnamefont {D.}~\bibnamefont {Lykov}},\
  }\bibfield  {title} {\bibinfo {title} {Fixed-angle conjectures for the
  quantum approximate optimization algorithm on regular {MaxCut} graphs},\
  }\href {https://doi.org/10.1103/PhysRevA.104.052419} {\bibfield  {journal}
  {\bibinfo  {journal} {Phys. Rev. A}\ }\textbf {\bibinfo {volume} {104}},\
  \bibinfo {pages} {052419} (\bibinfo {year} {2021})}\BibitemShut {NoStop}%
\bibitem [{\citenamefont {Lykov}\ \emph {et~al.}(2023)\citenamefont {Lykov},
  \citenamefont {Wurtz}, \citenamefont {Poole}, \citenamefont {Saffman},
  \citenamefont {Noel},\ and\ \citenamefont {Alexeev}}]{LykovCycles}%
  \BibitemOpen
  \bibfield  {author} {\bibinfo {author} {\bibfnamefont {D.}~\bibnamefont
  {Lykov}}, \bibinfo {author} {\bibfnamefont {J.}~\bibnamefont {Wurtz}},
  \bibinfo {author} {\bibfnamefont {C.}~\bibnamefont {Poole}}, \bibinfo
  {author} {\bibfnamefont {M.}~\bibnamefont {Saffman}}, \bibinfo {author}
  {\bibfnamefont {T.}~\bibnamefont {Noel}},\ and\ \bibinfo {author}
  {\bibfnamefont {Y.}~\bibnamefont {Alexeev}},\ }\bibfield  {title} {\bibinfo
  {title} {Sampling frequency thresholds for the quantum advantage of the
  quantum approximate optimization algorithm},\ }\href
  {https://doi.org/10.1038/s41534-023-00718-4} {\bibfield  {journal} {\bibinfo
  {journal} {npj Quantum Inf.}\ }\textbf {\bibinfo {volume} {9}},\ \bibinfo
  {pages} {73} (\bibinfo {year} {2023})}\BibitemShut {NoStop}%
\bibitem [{\citenamefont {Monta{\~n}ez-Barrera}\ and\ \citenamefont
  {Michielsen}(2025)}]{Montanez}%
  \BibitemOpen
  \bibfield  {author} {\bibinfo {author} {\bibfnamefont {J.~A.}\ \bibnamefont
  {Monta{\~n}ez-Barrera}}\ and\ \bibinfo {author} {\bibfnamefont
  {K.}~\bibnamefont {Michielsen}},\ }\bibfield  {title} {\bibinfo {title}
  {Toward a linear-ramp {QAOA} protocol: Evidence of a scaling advantage in
  solving some combinatorial optimization problems},\ }\href
  {https://doi.org/10.1038/s41534-025-01082-1} {\bibfield  {journal} {\bibinfo
  {journal} {npj Quantum Inf.}\ }\textbf {\bibinfo {volume} {11}},\ \bibinfo
  {pages} {131} (\bibinfo {year} {2025})}\BibitemShut {NoStop}%
\bibitem [{\citenamefont {Campos}\ \emph {et~al.}(2021)\citenamefont {Campos},
  \citenamefont {Rabinovich}, \citenamefont {Akshay},\ and\ \citenamefont
  {Biamonte}}]{Campos}%
  \BibitemOpen
  \bibfield  {author} {\bibinfo {author} {\bibfnamefont {E.}~\bibnamefont
  {Campos}}, \bibinfo {author} {\bibfnamefont {D.}~\bibnamefont {Rabinovich}},
  \bibinfo {author} {\bibfnamefont {V.}~\bibnamefont {Akshay}},\ and\ \bibinfo
  {author} {\bibfnamefont {J.}~\bibnamefont {Biamonte}},\ }\bibfield  {title}
  {\bibinfo {title} {Training saturation in layerwise quantum approximate
  optimization},\ }\href {https://doi.org/10.1103/PhysRevA.104.L030401}
  {\bibfield  {journal} {\bibinfo  {journal} {Phys. Rev. A}\ }\textbf {\bibinfo
  {volume} {104}},\ \bibinfo {pages} {L030401} (\bibinfo {year}
  {2021})}\BibitemShut {NoStop}%
\bibitem [{\citenamefont {Lee}\ \emph {et~al.}(2024)\citenamefont {Lee},
  \citenamefont {Yan}, \citenamefont {Xie}, \citenamefont {Cai}, \citenamefont
  {Saito},\ and\ \citenamefont {Asai}}]{LeeITLW}%
  \BibitemOpen
  \bibfield  {author} {\bibinfo {author} {\bibfnamefont {X.}~\bibnamefont
  {Lee}}, \bibinfo {author} {\bibfnamefont {X.}~\bibnamefont {Yan}}, \bibinfo
  {author} {\bibfnamefont {N.}~\bibnamefont {Xie}}, \bibinfo {author}
  {\bibfnamefont {D.}~\bibnamefont {Cai}}, \bibinfo {author} {\bibfnamefont
  {Y.}~\bibnamefont {Saito}},\ and\ \bibinfo {author} {\bibfnamefont
  {N.}~\bibnamefont {Asai}},\ }\bibfield  {title} {\bibinfo {title} {Iterative
  layerwise training for the quantum approximate optimization algorithm},\
  }\href {https://doi.org/10.1103/PhysRevA.109.052406} {\bibfield  {journal}
  {\bibinfo  {journal} {Phys. Rev. A}\ }\textbf {\bibinfo {volume} {109}},\
  \bibinfo {pages} {052406} (\bibinfo {year} {2024})}\BibitemShut {NoStop}%
\bibitem [{\citenamefont {Jang}\ \emph {et~al.}(2026)\citenamefont {Jang},
  \citenamefont {Chen}, \citenamefont {Ha}, \citenamefont {Choi}, \citenamefont
  {Lee}, \citenamefont {Kwon}, \citenamefont {Zhang}, \citenamefont {Huang},\
  and\ \citenamefont {Ro}}]{JangOrbit}%
  \BibitemOpen
  \bibfield  {author} {\bibinfo {author} {\bibfnamefont {E.}~\bibnamefont
  {Jang}}, \bibinfo {author} {\bibfnamefont {Z.}~\bibnamefont {Chen}}, \bibinfo
  {author} {\bibfnamefont {D.}~\bibnamefont {Ha}}, \bibinfo {author}
  {\bibfnamefont {S.}~\bibnamefont {Choi}}, \bibinfo {author} {\bibfnamefont
  {Y.}~\bibnamefont {Lee}}, \bibinfo {author} {\bibfnamefont {J.}~\bibnamefont
  {Kwon}}, \bibinfo {author} {\bibfnamefont {E.~Z.}\ \bibnamefont {Zhang}},
  \bibinfo {author} {\bibfnamefont {Y.}~\bibnamefont {Huang}},\ and\ \bibinfo
  {author} {\bibfnamefont {W.~W.}\ \bibnamefont {Ro}},\ }\bibfield  {title}
  {\bibinfo {title} {Layerwise retraining and freezing for multi-angle
  {QAOA}},\ }\href {https://doi.org/10.1007/s42484-026-00357-w} {\bibfield
  {journal} {\bibinfo  {journal} {Quantum Mach. Intell.}\ }\textbf {\bibinfo
  {volume} {8}},\ \bibinfo {pages} {5} (\bibinfo {year} {2026})}\BibitemShut
  {NoStop}%
\bibitem [{\citenamefont {Wang}\ \emph {et~al.}(2018)\citenamefont {Wang},
  \citenamefont {Hadfield}, \citenamefont {Jiang},\ and\ \citenamefont
  {Rieffel}}]{Wang}%
  \BibitemOpen
  \bibfield  {author} {\bibinfo {author} {\bibfnamefont {Z.}~\bibnamefont
  {Wang}}, \bibinfo {author} {\bibfnamefont {S.}~\bibnamefont {Hadfield}},
  \bibinfo {author} {\bibfnamefont {Z.}~\bibnamefont {Jiang}},\ and\ \bibinfo
  {author} {\bibfnamefont {E.~G.}\ \bibnamefont {Rieffel}},\ }\bibfield
  {title} {\bibinfo {title} {Quantum approximate optimization algorithm for
  {MaxCut}: A fermionic view},\ }\href
  {https://doi.org/10.1103/PhysRevA.97.022304} {\bibfield  {journal} {\bibinfo
  {journal} {Phys. Rev. A}\ }\textbf {\bibinfo {volume} {97}},\ \bibinfo
  {pages} {022304} (\bibinfo {year} {2018})}\BibitemShut {NoStop}%
\bibitem [{\citenamefont {Farhi}\ \emph {et~al.}(2020)\citenamefont {Farhi},
  \citenamefont {Gamarnik},\ and\ \citenamefont {Gutmann}}]{Lightcone}%
  \BibitemOpen
  \bibfield  {author} {\bibinfo {author} {\bibfnamefont {E.}~\bibnamefont
  {Farhi}}, \bibinfo {author} {\bibfnamefont {D.}~\bibnamefont {Gamarnik}},\
  and\ \bibinfo {author} {\bibfnamefont {S.}~\bibnamefont {Gutmann}},\
  }\href@noop {} {\bibinfo {title} {The quantum approximate optimization
  algorithm needs to see the whole graph: Worst case examples}} (\bibinfo
  {year} {2020}),\ \Eprint {https://arxiv.org/abs/2005.08747}
  {arXiv:2005.08747} \BibitemShut {NoStop}%
\bibitem [{\citenamefont {Marwaha}(2021)}]{Marwaha}%
  \BibitemOpen
  \bibfield  {author} {\bibinfo {author} {\bibfnamefont {K.}~\bibnamefont
  {Marwaha}},\ }\bibfield  {title} {\bibinfo {title} {Local classical {MAX-CUT}
  algorithm outperforms $p=2$ {QAOA} on high-girth regular graphs},\ }\href
  {https://doi.org/10.22331/q-2021-04-20-437} {\bibfield  {journal} {\bibinfo
  {journal} {Quantum}\ }\textbf {\bibinfo {volume} {5}},\ \bibinfo {pages}
  {437} (\bibinfo {year} {2021})}\BibitemShut {NoStop}%
\bibitem [{\citenamefont {Basso}\ \emph {et~al.}(2022)\citenamefont {Basso},
  \citenamefont {Farhi}, \citenamefont {Marwaha}, \citenamefont {Villalonga},\
  and\ \citenamefont {Zhou}}]{Basso}%
  \BibitemOpen
  \bibfield  {author} {\bibinfo {author} {\bibfnamefont {J.}~\bibnamefont
  {Basso}}, \bibinfo {author} {\bibfnamefont {E.}~\bibnamefont {Farhi}},
  \bibinfo {author} {\bibfnamefont {K.}~\bibnamefont {Marwaha}}, \bibinfo
  {author} {\bibfnamefont {B.}~\bibnamefont {Villalonga}},\ and\ \bibinfo
  {author} {\bibfnamefont {L.}~\bibnamefont {Zhou}},\ }\bibfield  {title}
  {\bibinfo {title} {The quantum approximate optimization algorithm at high
  depth for {MaxCut} on large-girth regular graphs and the
  {Sherrington-Kirkpatrick} model},\ }in\ \href
  {https://doi.org/10.4230/LIPIcs.TQC.2022.7} {\emph {\bibinfo {booktitle}
  {17th Conference on the Theory of Quantum Computation, Communication and
  Cryptography ({TQC} 2022)}}},\ \bibinfo {series} {Leibniz International
  Proceedings in Informatics}, Vol.\ \bibinfo {volume} {232},\ \bibinfo
  {editor} {edited by\ \bibinfo {editor} {\bibfnamefont {F.}~\bibnamefont
  {Le~Gall}}\ and\ \bibinfo {editor} {\bibfnamefont {T.}~\bibnamefont
  {Morimae}}}\ (\bibinfo  {publisher} {Schloss Dagstuhl -- Leibniz-Zentrum
  f{\"u}r Informatik},\ \bibinfo {address} {Dagstuhl, Germany},\ \bibinfo
  {year} {2022})\ pp.\ \bibinfo {pages} {7:1--7:21}\BibitemShut {NoStop}%
\bibitem [{\citenamefont {Farhi}\ \emph {et~al.}(2025)\citenamefont {Farhi},
  \citenamefont {Gutmann}, \citenamefont {Ranard},\ and\ \citenamefont
  {Villalonga}}]{FarhiGirth}%
  \BibitemOpen
  \bibfield  {author} {\bibinfo {author} {\bibfnamefont {E.}~\bibnamefont
  {Farhi}}, \bibinfo {author} {\bibfnamefont {S.}~\bibnamefont {Gutmann}},
  \bibinfo {author} {\bibfnamefont {D.}~\bibnamefont {Ranard}},\ and\ \bibinfo
  {author} {\bibfnamefont {B.}~\bibnamefont {Villalonga}},\ }\href@noop {}
  {\bibinfo {title} {Lower bounding the {MaxCut} of high girth 3-regular graphs
  using the {QAOA}}} (\bibinfo {year} {2025}),\ \Eprint
  {https://arxiv.org/abs/2503.12789} {arXiv:2503.12789} \BibitemShut {NoStop}%
\bibitem [{\citenamefont {Wurtz}\ and\ \citenamefont {Love}(2021)}]{WurtzLove}%
  \BibitemOpen
  \bibfield  {author} {\bibinfo {author} {\bibfnamefont {J.}~\bibnamefont
  {Wurtz}}\ and\ \bibinfo {author} {\bibfnamefont {P.}~\bibnamefont {Love}},\
  }\bibfield  {title} {\bibinfo {title} {{MaxCut} quantum approximate
  optimization algorithm performance guarantees for $p>1$},\ }\href
  {https://doi.org/10.1103/PhysRevA.103.042612} {\bibfield  {journal} {\bibinfo
   {journal} {Phys. Rev. A}\ }\textbf {\bibinfo {volume} {103}},\ \bibinfo
  {pages} {042612} (\bibinfo {year} {2021})}\BibitemShut {NoStop}%
\bibitem [{\citenamefont {Binkowski}(2026)}]{Binkowski}%
  \BibitemOpen
  \bibfield  {author} {\bibinfo {author} {\bibfnamefont {L.}~\bibnamefont
  {Binkowski}},\ }\href@noop {} {\bibinfo {title} {Refuting the {QAOA}
  fixed-angle conjecture}} (\bibinfo {year} {2026}),\ \Eprint
  {https://arxiv.org/abs/2609.27703} {arXiv:2609.27703} \BibitemShut {NoStop}%
\bibitem [{\citenamefont {Yannakakis}(1978)}]{Yannakakis}%
  \BibitemOpen
  \bibfield  {author} {\bibinfo {author} {\bibfnamefont {M.}~\bibnamefont
  {Yannakakis}},\ }\bibfield  {title} {\bibinfo {title} {Node- and
  edge-deletion {NP}-complete problems},\ }in\ \href
  {https://doi.org/10.1145/800133.804355} {\emph {\bibinfo {booktitle}
  {Proceedings of the Tenth Annual {ACM} Symposium on Theory of Computing
  ({STOC} '78)}}}\ (\bibinfo  {publisher} {ACM},\ \bibinfo {address} {New
  York},\ \bibinfo {year} {1978})\ pp.\ \bibinfo {pages} {253--264}\BibitemShut
  {NoStop}%
\bibitem [{\citenamefont {Berman}\ and\ \citenamefont
  {Karpinski}(1999)}]{Berman1999}%
  \BibitemOpen
  \bibfield  {author} {\bibinfo {author} {\bibfnamefont {P.}~\bibnamefont
  {Berman}}\ and\ \bibinfo {author} {\bibfnamefont {M.}~\bibnamefont
  {Karpinski}},\ }\bibfield  {title} {\bibinfo {title} {On some tighter
  inapproximability results (extended abstract)},\ }in\ \href
  {https://doi.org/10.1007/3-540-48523-6_17} {\emph {\bibinfo {booktitle}
  {Automata, Languages and Programming ({ICALP} 1999)}}},\ \bibinfo {series}
  {Lecture Notes in Computer Science}, Vol.\ \bibinfo {volume} {1644}\
  (\bibinfo  {publisher} {Springer},\ \bibinfo {address} {Berlin, Heidelberg},\
  \bibinfo {year} {1999})\ pp.\ \bibinfo {pages} {200--209}\BibitemShut
  {NoStop}%
\bibitem [{\citenamefont {Li}\ \emph {et~al.}(2025)\citenamefont {Li},
  \citenamefont {Su}, \citenamefont {Yang},\ and\ \citenamefont {Zhang}}]{Li}%
  \BibitemOpen
  \bibfield  {author} {\bibinfo {author} {\bibfnamefont {T.}~\bibnamefont
  {Li}}, \bibinfo {author} {\bibfnamefont {Y.}~\bibnamefont {Su}}, \bibinfo
  {author} {\bibfnamefont {Z.}~\bibnamefont {Yang}},\ and\ \bibinfo {author}
  {\bibfnamefont {S.}~\bibnamefont {Zhang}},\ }\bibfield  {title} {\bibinfo
  {title} {Quantum approximate optimization algorithms for maximum cut on
  low-girth graphs},\ }\href {https://doi.org/10.1103/jypq-v1fn} {\bibfield
  {journal} {\bibinfo  {journal} {Phys. Rev. Res.}\ }\textbf {\bibinfo {volume}
  {7}},\ \bibinfo {pages} {033014} (\bibinfo {year} {2025})}\BibitemShut
  {NoStop}%
\bibitem [{\citenamefont {Sack}\ \emph {et~al.}(2023)\citenamefont {Sack},
  \citenamefont {Medina}, \citenamefont {Kueng},\ and\ \citenamefont
  {Serbyn}}]{Sack}%
  \BibitemOpen
  \bibfield  {author} {\bibinfo {author} {\bibfnamefont {S.~H.}\ \bibnamefont
  {Sack}}, \bibinfo {author} {\bibfnamefont {R.~A.}\ \bibnamefont {Medina}},
  \bibinfo {author} {\bibfnamefont {R.}~\bibnamefont {Kueng}},\ and\ \bibinfo
  {author} {\bibfnamefont {M.}~\bibnamefont {Serbyn}},\ }\bibfield  {title}
  {\bibinfo {title} {Recursive greedy initialization of the quantum approximate
  optimization algorithm with guaranteed improvement},\ }\href
  {https://doi.org/10.1103/PhysRevA.107.062404} {\bibfield  {journal} {\bibinfo
   {journal} {Phys. Rev. A}\ }\textbf {\bibinfo {volume} {107}},\ \bibinfo
  {pages} {062404} (\bibinfo {year} {2023})}\BibitemShut {NoStop}%
\bibitem [{\citenamefont {Medina}\ and\ \citenamefont {Serbyn}(2024)}]{Medina}%
  \BibitemOpen
  \bibfield  {author} {\bibinfo {author} {\bibfnamefont {R.~A.}\ \bibnamefont
  {Medina}}\ and\ \bibinfo {author} {\bibfnamefont {M.}~\bibnamefont
  {Serbyn}},\ }\href@noop {} {\bibinfo {title} {A recursive lower bound on the
  energy improvement of the quantum approximate optimization algorithm}}
  (\bibinfo {year} {2024}),\ \Eprint {https://arxiv.org/abs/2405.10125}
  {arXiv:2405.10125} \BibitemShut {NoStop}%
\bibitem [{\citenamefont {Zhou}\ \emph {et~al.}(2020)\citenamefont {Zhou},
  \citenamefont {Wang}, \citenamefont {Choi}, \citenamefont {Pichler},\ and\
  \citenamefont {Lukin}}]{Zhou}%
  \BibitemOpen
  \bibfield  {author} {\bibinfo {author} {\bibfnamefont {L.}~\bibnamefont
  {Zhou}}, \bibinfo {author} {\bibfnamefont {S.-T.}\ \bibnamefont {Wang}},
  \bibinfo {author} {\bibfnamefont {S.}~\bibnamefont {Choi}}, \bibinfo {author}
  {\bibfnamefont {H.}~\bibnamefont {Pichler}},\ and\ \bibinfo {author}
  {\bibfnamefont {M.~D.}\ \bibnamefont {Lukin}},\ }\bibfield  {title} {\bibinfo
  {title} {Quantum approximate optimization algorithm: Performance, mechanism,
  and implementation on near-term devices},\ }\href
  {https://doi.org/10.1103/PhysRevX.10.021067} {\bibfield  {journal} {\bibinfo
  {journal} {Phys. Rev. X}\ }\textbf {\bibinfo {volume} {10}},\ \bibinfo
  {pages} {021067} (\bibinfo {year} {2020})}\BibitemShut {NoStop}%
\bibitem [{\citenamefont {Ni}\ \emph {et~al.}(2024)\citenamefont {Ni},
  \citenamefont {Cai}, \citenamefont {Liu}, \citenamefont {Qin}, \citenamefont
  {Gao},\ and\ \citenamefont {Wen}}]{NiMLI}%
  \BibitemOpen
  \bibfield  {author} {\bibinfo {author} {\bibfnamefont {X.-H.}\ \bibnamefont
  {Ni}}, \bibinfo {author} {\bibfnamefont {B.-B.}\ \bibnamefont {Cai}},
  \bibinfo {author} {\bibfnamefont {H.-L.}\ \bibnamefont {Liu}}, \bibinfo
  {author} {\bibfnamefont {S.-J.}\ \bibnamefont {Qin}}, \bibinfo {author}
  {\bibfnamefont {F.}~\bibnamefont {Gao}},\ and\ \bibinfo {author}
  {\bibfnamefont {Q.-Y.}\ \bibnamefont {Wen}},\ }\bibfield  {title} {\bibinfo
  {title} {Multilevel leapfrogging initialization strategy for quantum
  approximate optimization algorithm},\ }\href
  {https://doi.org/10.1002/qute.202300419} {\bibfield  {journal} {\bibinfo
  {journal} {Adv. Quantum Technol.}\ }\textbf {\bibinfo {volume} {7}},\
  \bibinfo {pages} {2300419} (\bibinfo {year} {2024})}\BibitemShut {NoStop}%
\bibitem [{\citenamefont {Apte}\ \emph {et~al.}(2026)\citenamefont {Apte},
  \citenamefont {Sureshbabu}, \citenamefont {Shaydulin}, \citenamefont
  {Boulebnane}, \citenamefont {He}, \citenamefont {Herman}, \citenamefont
  {Sud},\ and\ \citenamefont {Pistoia}}]{ApteII}%
  \BibitemOpen
  \bibfield  {author} {\bibinfo {author} {\bibfnamefont {A.}~\bibnamefont
  {Apte}}, \bibinfo {author} {\bibfnamefont {S.~H.}\ \bibnamefont
  {Sureshbabu}}, \bibinfo {author} {\bibfnamefont {R.}~\bibnamefont
  {Shaydulin}}, \bibinfo {author} {\bibfnamefont {S.}~\bibnamefont
  {Boulebnane}}, \bibinfo {author} {\bibfnamefont {Z.}~\bibnamefont {He}},
  \bibinfo {author} {\bibfnamefont {D.}~\bibnamefont {Herman}}, \bibinfo
  {author} {\bibfnamefont {J.}~\bibnamefont {Sud}},\ and\ \bibinfo {author}
  {\bibfnamefont {M.}~\bibnamefont {Pistoia}},\ }\bibfield  {title} {\bibinfo
  {title} {Iterative interpolation schedules for quantum approximate
  optimization algorithm},\ }\href {https://doi.org/10.1145/3815778} {\bibfield
   {journal} {\bibinfo  {journal} {ACM Trans. Quantum Comput.}\ }\textbf
  {\bibinfo {volume} {7}},\ \bibinfo {pages} {23} (\bibinfo {year}
  {2026})}\BibitemShut {NoStop}%
\bibitem [{\citenamefont {Shaydulin}\ \emph {et~al.}(2023)\citenamefont
  {Shaydulin}, \citenamefont {Lotshaw}, \citenamefont {Larson}, \citenamefont
  {Ostrowski},\ and\ \citenamefont {Humble}}]{ShaydulinWeighted}%
  \BibitemOpen
  \bibfield  {author} {\bibinfo {author} {\bibfnamefont {R.}~\bibnamefont
  {Shaydulin}}, \bibinfo {author} {\bibfnamefont {P.~C.}\ \bibnamefont
  {Lotshaw}}, \bibinfo {author} {\bibfnamefont {J.}~\bibnamefont {Larson}},
  \bibinfo {author} {\bibfnamefont {J.}~\bibnamefont {Ostrowski}},\ and\
  \bibinfo {author} {\bibfnamefont {T.~S.}\ \bibnamefont {Humble}},\ }\bibfield
   {title} {\bibinfo {title} {Parameter transfer for quantum approximate
  optimization of weighted {MaxCut}},\ }\href {https://doi.org/10.1145/3584706}
  {\bibfield  {journal} {\bibinfo  {journal} {ACM Trans. Quantum Comput.}\
  }\textbf {\bibinfo {volume} {4}},\ \bibinfo {pages} {19} (\bibinfo {year}
  {2023})}\BibitemShut {NoStop}%
\bibitem [{\citenamefont {Pelofske}\ \emph {et~al.}(2024)\citenamefont
  {Pelofske}, \citenamefont {B{\"a}rtschi}, \citenamefont {Cincio},
  \citenamefont {Golden},\ and\ \citenamefont {Eidenbenz}}]{Pelofske}%
  \BibitemOpen
  \bibfield  {author} {\bibinfo {author} {\bibfnamefont {E.}~\bibnamefont
  {Pelofske}}, \bibinfo {author} {\bibfnamefont {A.}~\bibnamefont
  {B{\"a}rtschi}}, \bibinfo {author} {\bibfnamefont {L.}~\bibnamefont
  {Cincio}}, \bibinfo {author} {\bibfnamefont {J.}~\bibnamefont {Golden}},\
  and\ \bibinfo {author} {\bibfnamefont {S.}~\bibnamefont {Eidenbenz}},\
  }\bibfield  {title} {\bibinfo {title} {Scaling whole-chip {QAOA} for
  higher-order {Ising} spin glass models on heavy-hex graphs},\ }\href
  {https://doi.org/10.1038/s41534-024-00906-w} {\bibfield  {journal} {\bibinfo
  {journal} {npj Quantum Inf.}\ }\textbf {\bibinfo {volume} {10}},\ \bibinfo
  {pages} {109} (\bibinfo {year} {2024})}\BibitemShut {NoStop}%
\bibitem [{\citenamefont {Lyngfelt}\ and\ \citenamefont
  {Garc{\'i}a-{\'A}lvarez}(2025)}]{LyngfeltTransfer}%
  \BibitemOpen
  \bibfield  {author} {\bibinfo {author} {\bibfnamefont {I.}~\bibnamefont
  {Lyngfelt}}\ and\ \bibinfo {author} {\bibfnamefont {L.}~\bibnamefont
  {Garc{\'i}a-{\'A}lvarez}},\ }\bibfield  {title} {\bibinfo {title}
  {Symmetry-informed transferability of optimal parameters in the quantum
  approximate optimization algorithm},\ }\href
  {https://doi.org/10.1103/PhysRevA.111.022418} {\bibfield  {journal} {\bibinfo
   {journal} {Phys. Rev. A}\ }\textbf {\bibinfo {volume} {111}},\ \bibinfo
  {pages} {022418} (\bibinfo {year} {2025})}\BibitemShut {NoStop}%
\bibitem [{\citenamefont {Pelofske}\ \emph {et~al.}(2026)\citenamefont
  {Pelofske}, \citenamefont {Rams}, \citenamefont {B{\"a}rtschi}, \citenamefont
  {Czarnik}, \citenamefont {Braccia}, \citenamefont {Cincio},\ and\
  \citenamefont {Eidenbenz}}]{Transfer}%
  \BibitemOpen
  \bibfield  {author} {\bibinfo {author} {\bibfnamefont {E.}~\bibnamefont
  {Pelofske}}, \bibinfo {author} {\bibfnamefont {M.~M.}\ \bibnamefont {Rams}},
  \bibinfo {author} {\bibfnamefont {A.}~\bibnamefont {B{\"a}rtschi}}, \bibinfo
  {author} {\bibfnamefont {P.}~\bibnamefont {Czarnik}}, \bibinfo {author}
  {\bibfnamefont {P.}~\bibnamefont {Braccia}}, \bibinfo {author} {\bibfnamefont
  {L.}~\bibnamefont {Cincio}},\ and\ \bibinfo {author} {\bibfnamefont
  {S.}~\bibnamefont {Eidenbenz}},\ }\bibfield  {title} {\bibinfo {title}
  {Evaluating the limits of quantum approximate optimization algorithm
  parameter transfer at high rounds on sparse {Ising} models with geometrically
  local cubic terms},\ }\href {https://doi.org/10.1103/p2lg-z4kn} {\bibfield
  {journal} {\bibinfo  {journal} {Phys. Rev. Res.}\ }\textbf {\bibinfo {volume}
  {8}},\ \bibinfo {pages} {023023} (\bibinfo {year} {2026})}\BibitemShut
  {NoStop}%
\bibitem [{\citenamefont {Venturelli}\ \emph {et~al.}(2025)\citenamefont
  {Venturelli}, \citenamefont {Das},\ and\ \citenamefont
  {Caruso}}]{LayerTransfer}%
  \BibitemOpen
  \bibfield  {author} {\bibinfo {author} {\bibfnamefont {F.~A.}\ \bibnamefont
  {Venturelli}}, \bibinfo {author} {\bibfnamefont {S.}~\bibnamefont {Das}},\
  and\ \bibinfo {author} {\bibfnamefont {F.}~\bibnamefont {Caruso}},\
  }\bibfield  {title} {\bibinfo {title} {Investigating layer-selective transfer
  learning of quantum approximate optimization algorithm parameters for the
  {Max-Cut} problem},\ }\href {https://doi.org/10.1103/cjjm-87gl} {\bibfield
  {journal} {\bibinfo  {journal} {Phys. Rev. A}\ }\textbf {\bibinfo {volume}
  {112}},\ \bibinfo {pages} {042428} (\bibinfo {year} {2025})}\BibitemShut
  {NoStop}%
\bibitem [{\citenamefont {Abbas}\ \emph {et~al.}(2024)\citenamefont {Abbas}
  \emph {et~al.}}]{Abbas}%
  \BibitemOpen
  \bibfield  {author} {\bibinfo {author} {\bibfnamefont {A.}~\bibnamefont
  {Abbas}} \emph {et~al.},\ }\bibfield  {title} {\bibinfo {title} {Challenges
  and opportunities in quantum optimization},\ }\href
  {https://doi.org/10.1038/s42254-024-00770-9} {\bibfield  {journal} {\bibinfo
  {journal} {Nat. Rev. Phys.}\ }\textbf {\bibinfo {volume} {6}},\ \bibinfo
  {pages} {718} (\bibinfo {year} {2024})}\BibitemShut {NoStop}%
\bibitem [{\citenamefont {Braida}\ \emph {et~al.}(2024)\citenamefont {Braida},
  \citenamefont {Martiel},\ and\ \citenamefont {Todinca}}]{Braida}%
  \BibitemOpen
  \bibfield  {author} {\bibinfo {author} {\bibfnamefont {A.}~\bibnamefont
  {Braida}}, \bibinfo {author} {\bibfnamefont {S.}~\bibnamefont {Martiel}},\
  and\ \bibinfo {author} {\bibfnamefont {I.}~\bibnamefont {Todinca}},\
  }\bibfield  {title} {\bibinfo {title} {Tight {Lieb--Robinson} bound for
  approximation ratio in quantum annealing},\ }\href
  {https://doi.org/10.1038/s41534-024-00832-x} {\bibfield  {journal} {\bibinfo
  {journal} {npj Quantum Inf.}\ }\textbf {\bibinfo {volume} {10}},\ \bibinfo
  {pages} {40} (\bibinfo {year} {2024})}\BibitemShut {NoStop}%
\bibitem [{\citenamefont {Hadfield}\ \emph {et~al.}(2023)\citenamefont
  {Hadfield}, \citenamefont {Hogg},\ and\ \citenamefont {Rieffel}}]{Hadfield}%
  \BibitemOpen
  \bibfield  {author} {\bibinfo {author} {\bibfnamefont {S.}~\bibnamefont
  {Hadfield}}, \bibinfo {author} {\bibfnamefont {T.}~\bibnamefont {Hogg}},\
  and\ \bibinfo {author} {\bibfnamefont {E.~G.}\ \bibnamefont {Rieffel}},\
  }\bibfield  {title} {\bibinfo {title} {Analytical framework for quantum
  alternating operator ans{\"a}tze},\ }\href
  {https://doi.org/10.1088/2058-9565/aca3ce} {\bibfield  {journal} {\bibinfo
  {journal} {Quantum Sci. Technol.}\ }\textbf {\bibinfo {volume} {8}},\
  \bibinfo {pages} {015017} (\bibinfo {year} {2023})}\BibitemShut {NoStop}%
\bibitem [{\citenamefont {Benchasattabuse}\ \emph {et~al.}(2025)\citenamefont
  {Benchasattabuse}, \citenamefont {B{\"a}rtschi}, \citenamefont
  {Garc{\'i}a-Pintos}, \citenamefont {Golden}, \citenamefont {Lemons},\ and\
  \citenamefont {Eidenbenz}}]{Bench}%
  \BibitemOpen
  \bibfield  {author} {\bibinfo {author} {\bibfnamefont {N.}~\bibnamefont
  {Benchasattabuse}}, \bibinfo {author} {\bibfnamefont {A.}~\bibnamefont
  {B{\"a}rtschi}}, \bibinfo {author} {\bibfnamefont {L.~P.}\ \bibnamefont
  {Garc{\'i}a-Pintos}}, \bibinfo {author} {\bibfnamefont {J.}~\bibnamefont
  {Golden}}, \bibinfo {author} {\bibfnamefont {N.}~\bibnamefont {Lemons}},\
  and\ \bibinfo {author} {\bibfnamefont {S.}~\bibnamefont {Eidenbenz}},\
  }\bibfield  {title} {\bibinfo {title} {Lower bounds on the number of rounds
  of the quantum approximate optimization algorithm required for guaranteed
  approximation ratios},\ }\href {https://doi.org/10.1103/PhysRevA.111.062411}
  {\bibfield  {journal} {\bibinfo  {journal} {Phys. Rev. A}\ }\textbf {\bibinfo
  {volume} {111}},\ \bibinfo {pages} {062411} (\bibinfo {year}
  {2025})}\BibitemShut {NoStop}%
\bibitem [{\citenamefont {Hao}\ \emph {et~al.}(2025)\citenamefont {Hao},
  \citenamefont {He}, \citenamefont {Shaydulin}, \citenamefont {Larson},\ and\
  \citenamefont {Pistoia}}]{Hao}%
  \BibitemOpen
  \bibfield  {author} {\bibinfo {author} {\bibfnamefont {T.}~\bibnamefont
  {Hao}}, \bibinfo {author} {\bibfnamefont {Z.}~\bibnamefont {He}}, \bibinfo
  {author} {\bibfnamefont {R.}~\bibnamefont {Shaydulin}}, \bibinfo {author}
  {\bibfnamefont {J.}~\bibnamefont {Larson}},\ and\ \bibinfo {author}
  {\bibfnamefont {M.}~\bibnamefont {Pistoia}},\ }\bibfield  {title} {\bibinfo
  {title} {End-to-end protocol for high-quality quantum approximate
  optimization algorithm parameters with few shots},\ }\href
  {https://doi.org/10.1103/24gg-7p8z} {\bibfield  {journal} {\bibinfo
  {journal} {Phys. Rev. Res.}\ }\textbf {\bibinfo {volume} {7}},\ \bibinfo
  {pages} {033179} (\bibinfo {year} {2025})}\BibitemShut {NoStop}%
\bibitem [{\citenamefont {Qian}\ and\ \citenamefont {Yu}(2026)}]{QianYu}%
  \BibitemOpen
  \bibfield  {author} {\bibinfo {author} {\bibfnamefont {Q.}~\bibnamefont
  {Qian}}\ and\ \bibinfo {author} {\bibfnamefont {H.-M.}\ \bibnamefont {Yu}},\
  }\href@noop {} {\bibinfo {title} {One tree-optimal depth-three {QAOA} angle
  vector achieves the sharp {MaxCut} guarantee on every cubic graph}},\
  \bibinfo {howpublished} {OpenRSI Physics Commons, PC-90470, issue \#4212,
  \url{https://github.com/OpenRSI-Foundation/physics-commons/issues/4212}}
  (\bibinfo {year} {2026})\BibitemShut {NoStop}%
\bibitem [{\citenamefont {Lotshaw}\ \emph {et~al.}(2021)\citenamefont
  {Lotshaw}, \citenamefont {Humble}, \citenamefont {Herrman}, \citenamefont
  {Ostrowski},\ and\ \citenamefont {Siopsis}}]{Lotshaw}%
  \BibitemOpen
  \bibfield  {author} {\bibinfo {author} {\bibfnamefont {P.~C.}\ \bibnamefont
  {Lotshaw}}, \bibinfo {author} {\bibfnamefont {T.~S.}\ \bibnamefont {Humble}},
  \bibinfo {author} {\bibfnamefont {R.}~\bibnamefont {Herrman}}, \bibinfo
  {author} {\bibfnamefont {J.}~\bibnamefont {Ostrowski}},\ and\ \bibinfo
  {author} {\bibfnamefont {G.}~\bibnamefont {Siopsis}},\ }\bibfield  {title}
  {\bibinfo {title} {Empirical performance bounds for quantum approximate
  optimization},\ }\href {https://doi.org/10.1007/s11128-021-03342-3}
  {\bibfield  {journal} {\bibinfo  {journal} {Quantum Inf. Process.}\ }\textbf
  {\bibinfo {volume} {20}},\ \bibinfo {pages} {403} (\bibinfo {year}
  {2021})}\BibitemShut {NoStop}%
\bibitem [{\citenamefont {Narkawicz}\ \emph {et~al.}(2012)\citenamefont
  {Narkawicz}, \citenamefont {Garloff}, \citenamefont {Smith},\ and\
  \citenamefont {Mu{\~n}oz}}]{Narkawicz}%
  \BibitemOpen
  \bibfield  {author} {\bibinfo {author} {\bibfnamefont {A.}~\bibnamefont
  {Narkawicz}}, \bibinfo {author} {\bibfnamefont {J.}~\bibnamefont {Garloff}},
  \bibinfo {author} {\bibfnamefont {A.~P.}\ \bibnamefont {Smith}},\ and\
  \bibinfo {author} {\bibfnamefont {C.~A.}\ \bibnamefont {Mu{\~n}oz}},\
  }\bibfield  {title} {\bibinfo {title} {Bounding the range of a rational
  function over a box},\ }\href@noop {} {\bibfield  {journal} {\bibinfo
  {journal} {Reliab. Comput.}\ }\textbf {\bibinfo {volume} {17}},\ \bibinfo
  {pages} {34} (\bibinfo {year} {2012})}\BibitemShut {NoStop}%
\bibitem [{\citenamefont {Garloff}\ and\ \citenamefont
  {Hamadneh}(2016)}]{Garloff}%
  \BibitemOpen
  \bibfield  {author} {\bibinfo {author} {\bibfnamefont {J.}~\bibnamefont
  {Garloff}}\ and\ \bibinfo {author} {\bibfnamefont {T.}~\bibnamefont
  {Hamadneh}},\ }\bibfield  {title} {\bibinfo {title} {Convergence and
  inclusion isotonicity of the tensorial rational {Bernstein} form},\ }in\
  \href {https://doi.org/10.1007/978-3-319-31769-4_14} {\emph {\bibinfo
  {booktitle} {Scientific Computing, Computer Arithmetic, and Validated
  Numerics ({SCAN} 2014)}}},\ \bibinfo {series} {Lecture Notes in Computer
  Science}, Vol.\ \bibinfo {volume} {9553},\ \bibinfo {editor} {edited by\
  \bibinfo {editor} {\bibfnamefont {M.}~\bibnamefont {Nehmeier}}, \bibinfo
  {editor} {\bibfnamefont {J.}~\bibnamefont {Wolff~von Gudenberg}},\ and\
  \bibinfo {editor} {\bibfnamefont {W.}~\bibnamefont {Tucker}}}\ (\bibinfo
  {publisher} {Springer},\ \bibinfo {address} {Cham},\ \bibinfo {year} {2016})\
  pp.\ \bibinfo {pages} {171--179}\BibitemShut {NoStop}%
\bibitem [{\citenamefont {Shaydulin}\ \emph {et~al.}(2021)\citenamefont
  {Shaydulin}, \citenamefont {Hadfield}, \citenamefont {Hogg},\ and\
  \citenamefont {Safro}}]{ShaydulinSym}%
  \BibitemOpen
  \bibfield  {author} {\bibinfo {author} {\bibfnamefont {R.}~\bibnamefont
  {Shaydulin}}, \bibinfo {author} {\bibfnamefont {S.}~\bibnamefont {Hadfield}},
  \bibinfo {author} {\bibfnamefont {T.}~\bibnamefont {Hogg}},\ and\ \bibinfo
  {author} {\bibfnamefont {I.}~\bibnamefont {Safro}},\ }\bibfield  {title}
  {\bibinfo {title} {Classical symmetries and the {Quantum Approximate
  Optimization Algorithm}},\ }\href
  {https://doi.org/10.1007/s11128-021-03298-4} {\bibfield  {journal} {\bibinfo
  {journal} {Quantum Inf. Process.}\ }\textbf {\bibinfo {volume} {20}},\
  \bibinfo {pages} {359} (\bibinfo {year} {2021})}\BibitemShut {NoStop}%
\bibitem [{\citenamefont {Brinkmann}\ \emph {et~al.}(2011)\citenamefont
  {Brinkmann}, \citenamefont {Goedgebeur},\ and\ \citenamefont
  {McKay}}]{BrinkmannCubic}%
  \BibitemOpen
  \bibfield  {author} {\bibinfo {author} {\bibfnamefont {G.}~\bibnamefont
  {Brinkmann}}, \bibinfo {author} {\bibfnamefont {J.}~\bibnamefont
  {Goedgebeur}},\ and\ \bibinfo {author} {\bibfnamefont {B.~D.}\ \bibnamefont
  {McKay}},\ }\bibfield  {title} {\bibinfo {title} {Generation of cubic
  graphs},\ }\href {https://doi.org/10.46298/dmtcs.551} {\bibfield  {journal}
  {\bibinfo  {journal} {Discrete Math. Theor. Comput. Sci.}\ }\textbf {\bibinfo
  {volume} {13}},\ \bibinfo {pages} {69} (\bibinfo {year} {2011})}\BibitemShut
  {NoStop}%
\bibitem [{\citenamefont {Ba{\v s}i{\'c}}\ \emph {et~al.}(2019)\citenamefont
  {Ba{\v s}i{\'c}}, \citenamefont {Gro{\v s}elj}, \citenamefont
  {Gr{\"u}nbaum},\ and\ \citenamefont {Pisanski}}]{Basic}%
  \BibitemOpen
  \bibfield  {author} {\bibinfo {author} {\bibfnamefont {N.}~\bibnamefont
  {Ba{\v s}i{\'c}}}, \bibinfo {author} {\bibfnamefont {J.}~\bibnamefont {Gro{\v
  s}elj}}, \bibinfo {author} {\bibfnamefont {B.}~\bibnamefont {Gr{\"u}nbaum}},\
  and\ \bibinfo {author} {\bibfnamefont {T.}~\bibnamefont {Pisanski}},\
  }\bibfield  {title} {\bibinfo {title} {Splittable and unsplittable graphs and
  configurations},\ }\href {https://doi.org/10.26493/1855-3974.1467.04b}
  {\bibfield  {journal} {\bibinfo  {journal} {Ars Math. Contemp.}\ }\textbf
  {\bibinfo {volume} {16}},\ \bibinfo {pages} {1} (\bibinfo {year}
  {2019})}\BibitemShut {NoStop}%
\bibitem [{\citenamefont {Hoeffding}(1963)}]{Hoeffding}%
  \BibitemOpen
  \bibfield  {author} {\bibinfo {author} {\bibfnamefont {W.}~\bibnamefont
  {Hoeffding}},\ }\bibfield  {title} {\bibinfo {title} {Probability
  inequalities for sums of bounded random variables},\ }\href
  {https://doi.org/10.1080/01621459.1963.10500830} {\bibfield  {journal}
  {\bibinfo  {journal} {J. Am. Stat. Assoc.}\ }\textbf {\bibinfo {volume}
  {58}},\ \bibinfo {pages} {13} (\bibinfo {year} {1963})}\BibitemShut {NoStop}%
\bibitem [{\citenamefont {Janson}(2004)}]{Janson}%
  \BibitemOpen
  \bibfield  {author} {\bibinfo {author} {\bibfnamefont {S.}~\bibnamefont
  {Janson}},\ }\bibfield  {title} {\bibinfo {title} {Large deviations for sums
  of partly dependent random variables},\ }\href
  {https://doi.org/10.1002/rsa.20008} {\bibfield  {journal} {\bibinfo
  {journal} {Random Struct. Algorithms}\ }\textbf {\bibinfo {volume} {24}},\
  \bibinfo {pages} {234} (\bibinfo {year} {2004})}\BibitemShut {NoStop}%
\bibitem [{\citenamefont {Wierichs}\ \emph {et~al.}(2022)\citenamefont
  {Wierichs}, \citenamefont {Izaac}, \citenamefont {Wang},\ and\ \citenamefont
  {Lin}}]{Wierichs}%
  \BibitemOpen
  \bibfield  {author} {\bibinfo {author} {\bibfnamefont {D.}~\bibnamefont
  {Wierichs}}, \bibinfo {author} {\bibfnamefont {J.}~\bibnamefont {Izaac}},
  \bibinfo {author} {\bibfnamefont {C.}~\bibnamefont {Wang}},\ and\ \bibinfo
  {author} {\bibfnamefont {C.~Y.-Y.}\ \bibnamefont {Lin}},\ }\bibfield  {title}
  {\bibinfo {title} {General parameter-shift rules for quantum gradients},\
  }\href {https://doi.org/10.22331/q-2022-03-30-677} {\bibfield  {journal}
  {\bibinfo  {journal} {Quantum}\ }\textbf {\bibinfo {volume} {6}},\ \bibinfo
  {pages} {677} (\bibinfo {year} {2022})}\BibitemShut {NoStop}%
\bibitem [{\citenamefont {Lai}\ \emph {et~al.}(2026)\citenamefont {Lai},
  \citenamefont {Hu}, \citenamefont {Ko}, \citenamefont {Wu},\ and\
  \citenamefont {An}}]{LaiICD}%
  \BibitemOpen
  \bibfield  {author} {\bibinfo {author} {\bibfnamefont {Z.}~\bibnamefont
  {Lai}}, \bibinfo {author} {\bibfnamefont {J.}~\bibnamefont {Hu}}, \bibinfo
  {author} {\bibfnamefont {T.}~\bibnamefont {Ko}}, \bibinfo {author}
  {\bibfnamefont {J.}~\bibnamefont {Wu}},\ and\ \bibinfo {author}
  {\bibfnamefont {D.}~\bibnamefont {An}},\ }\bibfield  {title} {\bibinfo
  {title} {Interpolation-based coordinate descent method for parameterized
  quantum circuits},\ }\href {https://doi.org/10.1038/s42005-025-02473-8}
  {\bibfield  {journal} {\bibinfo  {journal} {Commun. Phys.}\ }\textbf
  {\bibinfo {volume} {9}},\ \bibinfo {pages} {41} (\bibinfo {year}
  {2026})}\BibitemShut {NoStop}%
\end{thebibliography}
\end{document}